\documentclass[11pt]{article}
\usepackage[T1]{fontenc}
\usepackage[utf8]{inputenc}
\usepackage{lmodern}
\usepackage[margin=1in]{geometry}
\usepackage{amsmath,amssymb,amsthm,bm}
\usepackage{booktabs}
\usepackage{array}
\usepackage{graphicx}
\usepackage{rotating}
\usepackage[section]{placeins}
\usepackage{enumitem}
\usepackage[round]{natbib}
\usepackage{authblk}
\usepackage[hidelinks]{hyperref}
\graphicspath{{figures/}}
\makeatletter
\newcommand{\resdef}[2]{\expandafter\gdef\csname res@#1\endcsname{#2}}
\newcommand{\res}[1]{\ifcsname res@#1\endcsname\csname res@#1\endcsname
  \else\textbf{??#1}\PackageWarning{results}{Result `#1' undefined -- run make tables}\fi}
\makeatother
\newcommand{\genfile}[1]{\IfFileExists{#1}{\input{#1}}{%
  \fbox{\texttt{\detokenize{#1}} not generated -- run make tables}}}
\resdef{NSimMain}{10,000}
\resdef{NSimCalib}{50,000}
\resdef{MCSETen}{0.30}
\resdef{BKMTIEminEFtwo}{8.9}
\resdef{BKMTIEmaxEFtwo}{10.7}
\resdef{BKMTIEminEFone}{9.0}
\resdef{BKMTIEmaxEFone}{10.3}
\resdef{ZhouTIEmaxEFtwo}{45.2}
\resdef{LiWuTIEmaxEFtwo}{40.2}
\resdef{WCRTIEmaxEFtwo}{66.7}
\resdef{LiWuTIEmaxD}{55.6}
\resdef{BKMPowerEFone}{76.6}
\resdef{ZhouPowerEFone}{76.3}
\resdef{LiWuPowerEFone}{81.0}
\resdef{BKMPowerEFtwo}{71.2}
\resdef{ZhouPowerEFtwo}{74.3}
\resdef{AccBetaMax}{0.1019}
\resdef{AccBetaMean}{0.0115}
\resdef{AccBetaDiscord}{0.56}
\resdef{BKMTIEexpEFone}{10.3}
\resdef{BKMPowExpEFone}{76.6}
\resdef{BKMPowMinEFone}{75.9}
\resdef{BKMPowMaxEFone}{77.7}
\resdef{BKMPETzeroEFone}{23.5}
\resdef{BKMENzeroEFone}{36.3}
\resdef{BKMDurzeroEFone}{13.7}
\resdef{BKMLamEFone}{0.845}
\resdef{BKMGamEFone}{1.00}
\resdef{BKMTIEexpEFtwo}{9.7}
\resdef{BKMPowExpEFtwo}{71.2}
\resdef{BKMPowMinEFtwo}{70.5}
\resdef{BKMPowMaxEFtwo}{72.1}
\resdef{BKMPETzeroEFtwo}{28.0}
\resdef{BKMENzeroEFtwo}{35.6}
\resdef{BKMDurzeroEFtwo}{11.0}
\resdef{BKMLamEFtwo}{0.885}
\resdef{BKMGamEFtwo}{0.90}
\resdef{BKMTIEminIFone}{9.2}
\resdef{BKMTIEmaxIFone}{10.3}
\resdef{BKMTIEexpIFone}{10.3}
\resdef{BKMPowExpIFone}{77.0}
\resdef{BKMPowMinIFone}{76.6}
\resdef{BKMPowMaxIFone}{77.6}
\resdef{BKMPETzeroIFone}{61.7}
\resdef{BKMENzeroIFone}{37.1}
\resdef{BKMDurzeroIFone}{11.9}
\resdef{BKMLamIFone}{0.845}
\resdef{BKMGamIFone}{1.00}
\resdef{BKMTIEminIFtwo}{9.1}
\resdef{BKMTIEmaxIFtwo}{10.6}
\resdef{BKMTIEexpIFtwo}{9.9}
\resdef{BKMPowExpIFtwo}{71.7}
\resdef{BKMPowMinIFtwo}{71.1}
\resdef{BKMPowMaxIFtwo}{73.5}
\resdef{BKMPETzeroIFtwo}{68.3}
\resdef{BKMENzeroIFtwo}{36.4}
\resdef{BKMDurzeroIFtwo}{10.3}
\resdef{BKMLamIFtwo}{0.885}
\resdef{BKMGamIFtwo}{0.80}
\resdef{BKMtnTIEminEFone}{8.0}
\resdef{BKMtnTIEmaxEFone}{11.5}
\resdef{BKMtnTIEexpEFone}{10.1}
\resdef{BKMtnPowExpEFone}{62.1}
\resdef{BKMtnPowMinEFone}{55.1}
\resdef{BKMtnPowMaxEFone}{66.2}
\resdef{BKMtnPETzeroEFone}{68.6}
\resdef{BKMtnENzeroEFone}{27.1}
\resdef{BKMtnDurzeroEFone}{8.6}
\resdef{BKMtnLamEFone}{0.775}
\resdef{BKMtnGamEFone}{0.85}
\resdef{BKMtnTIEminEFtwo}{8.1}
\resdef{BKMtnTIEmaxEFtwo}{11.2}
\resdef{BKMtnTIEexpEFtwo}{9.6}
\resdef{BKMtnPowExpEFtwo}{61.0}
\resdef{BKMtnPowMinEFtwo}{56.0}
\resdef{BKMtnPowMaxEFtwo}{62.9}
\resdef{BKMtnPETzeroEFtwo}{66.8}
\resdef{BKMtnENzeroEFtwo}{28.0}
\resdef{BKMtnDurzeroEFtwo}{8.0}
\resdef{BKMtnLamEFtwo}{0.820}
\resdef{BKMtnGamEFtwo}{1.00}
\resdef{BKMtnTIEminIFone}{9.3}
\resdef{BKMtnTIEmaxIFone}{10.7}
\resdef{BKMtnTIEexpIFone}{10.0}
\resdef{BKMtnPowExpIFone}{68.4}
\resdef{BKMtnPowMinIFone}{65.7}
\resdef{BKMtnPowMaxIFone}{70.7}
\resdef{BKMtnPETzeroIFone}{84.0}
\resdef{BKMtnENzeroIFone}{34.6}
\resdef{BKMtnDurzeroIFone}{9.8}
\resdef{BKMtnLamIFone}{0.825}
\resdef{BKMtnGamIFone}{0.90}
\resdef{BKMtnTIEminIFtwo}{9.2}
\resdef{BKMtnTIEmaxIFtwo}{10.7}
\resdef{BKMtnTIEexpIFtwo}{9.9}
\resdef{BKMtnPowExpIFtwo}{67.4}
\resdef{BKMtnPowMinIFtwo}{64.9}
\resdef{BKMtnPowMaxIFtwo}{69.3}
\resdef{BKMtnPETzeroIFtwo}{83.8}
\resdef{BKMtnENzeroIFtwo}{34.6}
\resdef{BKMtnDurzeroIFtwo}{9.3}
\resdef{BKMtnLamIFtwo}{0.825}
\resdef{BKMtnGamIFtwo}{0.90}
\resdef{ZhouTIEminEFone}{2.0}
\resdef{ZhouTIEmaxEFone}{24.2}
\resdef{ZhouTIEexpEFone}{10.1}
\resdef{ZhouPowExpEFone}{76.3}
\resdef{ZhouPowMinEFone}{29.6}
\resdef{ZhouPowMaxEFone}{94.6}
\resdef{ZhouPETzeroEFone}{65.8}
\resdef{ZhouENzeroEFone}{26.7}
\resdef{ZhouDurzeroEFone}{8.7}
\resdef{ZhouLamEFone}{0.810}
\resdef{ZhouGamEFone}{1.00}
\resdef{ZhouTIEminEFtwo}{1.2}
\resdef{ZhouTIEexpEFtwo}{9.7}
\resdef{ZhouPowExpEFtwo}{74.3}
\resdef{ZhouPowMinEFtwo}{28.4}
\resdef{ZhouPowMaxEFtwo}{97.6}
\resdef{ZhouPETzeroEFtwo}{66.4}
\resdef{ZhouENzeroEFtwo}{26.6}
\resdef{ZhouDurzeroEFtwo}{7.6}
\resdef{ZhouLamEFtwo}{0.820}
\resdef{ZhouGamEFtwo}{1.00}
\resdef{ZhouTIEminIFone}{1.6}
\resdef{ZhouTIEmaxIFone}{26.6}
\resdef{ZhouTIEexpIFone}{10.0}
\resdef{ZhouPowExpIFone}{79.9}
\resdef{ZhouPowMinIFone}{37.7}
\resdef{ZhouPowMaxIFone}{95.9}
\resdef{ZhouPETzeroIFone}{85.5}
\resdef{ZhouENzeroIFone}{33.6}
\resdef{ZhouDurzeroIFone}{9.4}
\resdef{ZhouLamIFone}{0.785}
\resdef{ZhouGamIFone}{1.00}
\resdef{ZhouTIEminIFtwo}{1.3}
\resdef{ZhouTIEmaxIFtwo}{46.5}
\resdef{ZhouTIEexpIFtwo}{9.8}
\resdef{ZhouPowExpIFtwo}{77.9}
\resdef{ZhouPowMinIFtwo}{36.0}
\resdef{ZhouPowMaxIFtwo}{97.5}
\resdef{ZhouPETzeroIFtwo}{86.7}
\resdef{ZhouENzeroIFtwo}{33.5}
\resdef{ZhouDurzeroIFtwo}{8.9}
\resdef{ZhouLamIFtwo}{0.805}
\resdef{ZhouGamIFtwo}{1.00}
\resdef{LiWuTIEminEFone}{2.9}
\resdef{LiWuTIEmaxEFone}{20.2}
\resdef{LiWuTIEexpEFone}{10.0}
\resdef{LiWuPowExpEFone}{81.0}
\resdef{LiWuPowMinEFone}{39.1}
\resdef{LiWuPowMaxEFone}{94.3}
\resdef{LiWuPETzeroEFone}{56.7}
\resdef{LiWuENzeroEFone}{29.7}
\resdef{LiWuDurzeroEFone}{10.0}
\resdef{LiWuLamEFone}{0.875}
\resdef{LiWuGamEFone}{1.00}
\resdef{LiWuTIEminEFtwo}{1.7}
\resdef{LiWuTIEexpEFtwo}{9.9}
\resdef{LiWuPowExpEFtwo}{78.8}
\resdef{LiWuPowMinEFtwo}{36.9}
\resdef{LiWuPowMaxEFtwo}{96.9}
\resdef{LiWuPETzeroEFtwo}{57.0}
\resdef{LiWuENzeroEFtwo}{29.7}
\resdef{LiWuDurzeroEFtwo}{8.7}
\resdef{LiWuLamEFtwo}{0.880}
\resdef{LiWuGamEFtwo}{1.00}
\resdef{LiWuTIEminIFone}{1.9}
\resdef{LiWuTIEmaxIFone}{25.2}
\resdef{LiWuTIEexpIFone}{10.2}
\resdef{LiWuPowExpIFone}{81.2}
\resdef{LiWuPowMinIFone}{41.0}
\resdef{LiWuPowMaxIFone}{95.8}
\resdef{LiWuPETzeroIFone}{84.6}
\resdef{LiWuENzeroIFone}{34.2}
\resdef{LiWuDurzeroIFone}{9.6}
\resdef{LiWuLamIFone}{0.840}
\resdef{LiWuGamIFone}{1.00}
\resdef{LiWuTIEminIFtwo}{1.4}
\resdef{LiWuTIEmaxIFtwo}{44.9}
\resdef{LiWuTIEexpIFtwo}{9.8}
\resdef{LiWuPowExpIFtwo}{79.2}
\resdef{LiWuPowMinIFtwo}{39.0}
\resdef{LiWuPowMaxIFtwo}{97.4}
\resdef{LiWuPETzeroIFtwo}{85.9}
\resdef{LiWuENzeroIFtwo}{34.0}
\resdef{LiWuDurzeroIFtwo}{9.1}
\resdef{LiWuLamIFtwo}{0.855}
\resdef{LiWuGamIFtwo}{0.95}
\resdef{LiWuTIEminD}{1.5}
\resdef{LiWuTIEexpD}{9.7}
\resdef{LiWuPowExpD}{78.8}
\resdef{LiWuPowMinD}{43.2}
\resdef{LiWuPowMaxD}{97.9}
\resdef{LiWuPETzeroD}{62.7}
\resdef{LiWuENzeroD}{30.7}
\resdef{LiWuDurzeroD}{8.2}
\resdef{LiWuLamD}{0.885}
\resdef{LiWuGamD}{1.00}
\resdef{WCRTIEminEFone}{0.6}
\resdef{WCRTIEmaxEFone}{56.5}
\resdef{WCRTIEexpEFone}{9.6}
\resdef{WCRPowExpEFone}{76.0}
\resdef{WCRPowMinEFone}{29.2}
\resdef{WCRPowMaxEFone}{98.9}
\resdef{WCRPETzeroEFone}{58.0}
\resdef{WCRENzeroEFone}{28.9}
\resdef{WCRDurzeroEFone}{9.7}
\resdef{WCRLamEFone}{0.890}
\resdef{WCRGamEFone}{1.00}
\resdef{WCRTIEminEFtwo}{0.5}
\resdef{WCRTIEexpEFtwo}{9.4}
\resdef{WCRPowExpEFtwo}{74.5}
\resdef{WCRPowMinEFtwo}{26.5}
\resdef{WCRPowMaxEFtwo}{99.1}
\resdef{WCRPETzeroEFtwo}{58.2}
\resdef{WCRENzeroEFtwo}{28.9}
\resdef{WCRDurzeroEFtwo}{8.5}
\resdef{WCRLamEFtwo}{0.895}
\resdef{WCRGamEFtwo}{1.00}
\resdef{WCRTIEminIFone}{0.6}
\resdef{WCRTIEmaxIFone}{59.9}
\resdef{WCRTIEexpIFone}{9.8}
\resdef{WCRPowExpIFone}{76.9}
\resdef{WCRPowMinIFone}{32.1}
\resdef{WCRPowMaxIFone}{99.0}
\resdef{WCRPETzeroIFone}{85.8}
\resdef{WCRENzeroIFone}{34.1}
\resdef{WCRDurzeroIFone}{9.5}
\resdef{WCRLamIFone}{0.870}
\resdef{WCRGamIFone}{1.00}
\resdef{WCRTIEminIFtwo}{0.5}
\resdef{WCRTIEmaxIFtwo}{69.0}
\resdef{WCRTIEexpIFtwo}{9.8}
\resdef{WCRPowExpIFtwo}{75.6}
\resdef{WCRPowMinIFtwo}{30.1}
\resdef{WCRPowMaxIFtwo}{99.2}
\resdef{WCRPETzeroIFtwo}{86.5}
\resdef{WCRENzeroIFtwo}{33.8}
\resdef{WCRDurzeroIFtwo}{9.0}
\resdef{WCRLamIFtwo}{0.875}
\resdef{WCRGamIFtwo}{0.90}
\resdef{TOPTIEminEFone}{6.1}
\resdef{TOPTIEmaxEFone}{10.5}
\resdef{TOPTIEexpEFone}{9.7}
\resdef{TOPPowExpEFone}{76.3}
\resdef{TOPPowMinEFone}{64.1}
\resdef{TOPPowMaxEFone}{79.3}
\resdef{TOPPETzeroEFone}{38.0}
\resdef{TOPENzeroEFone}{33.7}
\resdef{TOPDurzeroEFone}{12.1}
\resdef{TOPLamEFone}{0.845}
\resdef{TOPGamEFone}{1.00}
\resdef{TOPTIEminEFtwo}{4.4}
\resdef{TOPTIEmaxEFtwo}{21.0}
\resdef{TOPTIEexpEFtwo}{9.7}
\resdef{TOPPowExpEFtwo}{74.7}
\resdef{TOPPowMinEFtwo}{55.9}
\resdef{TOPPowMaxEFtwo}{86.8}
\resdef{TOPPETzeroEFtwo}{45.3}
\resdef{TOPENzeroEFtwo}{32.3}
\resdef{TOPDurzeroEFtwo}{9.7}
\resdef{TOPLamEFtwo}{0.900}
\resdef{TOPGamEFtwo}{0.90}
\resdef{TOPTIEminIFone}{5.6}
\resdef{TOPTIEmaxIFone}{10.3}
\resdef{TOPTIEexpIFone}{9.0}
\resdef{TOPPowExpIFone}{74.9}
\resdef{TOPPowMinIFone}{65.6}
\resdef{TOPPowMaxIFone}{78.8}
\resdef{TOPPETzeroIFone}{77.8}
\resdef{TOPENzeroIFone}{35.6}
\resdef{TOPDurzeroIFone}{10.5}
\resdef{TOPLamIFone}{0.845}
\resdef{TOPGamIFone}{1.00}
\resdef{TOPTIEminIFtwo}{4.8}
\resdef{TOPTIEmaxIFtwo}{21.7}
\resdef{TOPTIEexpIFtwo}{10.0}
\resdef{TOPPowExpIFtwo}{74.9}
\resdef{TOPPowMinIFtwo}{60.7}
\resdef{TOPPowMaxIFtwo}{86.5}
\resdef{TOPPETzeroIFtwo}{82.1}
\resdef{TOPENzeroIFtwo}{35.3}
\resdef{TOPDurzeroIFtwo}{9.6}
\resdef{TOPLamIFtwo}{0.885}
\resdef{TOPGamIFtwo}{1.00}
\resdef{CCTIEminEFone}{0.9}
\resdef{CCTIEmaxEFone}{13.3}
\resdef{CCTIEexpEFone}{3.8}
\resdef{CCPowExpEFone}{23.9}
\resdef{CCPowMinEFone}{9.0}
\resdef{CCPowMaxEFone}{47.3}
\resdef{CCPETzeroEFone}{94.7}
\resdef{CCENzeroEFone}{20.6}
\resdef{CCDurzeroEFone}{5.5}
\resdef{CCLamEFone}{0.500}
\resdef{CCGamEFone}{1.00}
\resdef{CCTIEminEFtwo}{0.6}
\resdef{CCTIEmaxEFtwo}{8.2}
\resdef{CCTIEexpEFtwo}{2.5}
\resdef{CCPowExpEFtwo}{22.3}
\resdef{CCPowMinEFtwo}{8.7}
\resdef{CCPowMaxEFtwo}{43.6}
\resdef{CCPETzeroEFtwo}{94.7}
\resdef{CCENzeroEFtwo}{20.6}
\resdef{CCDurzeroEFtwo}{5.3}
\resdef{CCLamEFtwo}{0.500}
\resdef{CCGamEFtwo}{1.00}
\resdef{CCTIEminIFone}{0.9}
\resdef{CCTIEmaxIFone}{13.4}
\resdef{CCTIEexpIFone}{3.9}
\resdef{CCPowExpIFone}{35.4}
\resdef{CCPowMinIFone}{15.2}
\resdef{CCPowMaxIFone}{64.4}
\resdef{CCPETzeroIFone}{95.8}
\resdef{CCENzeroIFone}{31.1}
\resdef{CCDurzeroIFone}{8.1}
\resdef{CCLamIFone}{0.500}
\resdef{CCGamIFone}{1.00}
\resdef{CCTIEminIFtwo}{0.8}
\resdef{CCTIEmaxIFtwo}{11.1}
\resdef{CCTIEexpIFtwo}{3.4}
\resdef{CCPowExpIFtwo}{34.4}
\resdef{CCPowMinIFtwo}{15.1}
\resdef{CCPowMaxIFtwo}{62.1}
\resdef{CCPETzeroIFtwo}{95.7}
\resdef{CCENzeroIFtwo}{31.1}
\resdef{CCDurzeroIFtwo}{7.9}
\resdef{CCLamIFtwo}{0.500}
\resdef{CCGamIFtwo}{1.00}
\resdef{KMWTIEminEFone}{8.6}
\resdef{KMWTIEmaxEFone}{9.7}
\resdef{KMWTIEexpEFone}{9.7}
\resdef{KMWPowExpEFone}{72.0}
\resdef{KMWPowMinEFone}{71.2}
\resdef{KMWPowMaxEFone}{73.3}
\resdef{KMWPETzeroEFone}{27.9}
\resdef{KMWENzeroEFone}{34.9}
\resdef{KMWDurzeroEFone}{13.0}
\resdef{KMWLamEFone}{0.850}
\resdef{KMWGamEFone}{1.00}
\resdef{KMWTIEminEFtwo}{9.3}
\resdef{KMWTIEmaxEFtwo}{10.5}
\resdef{KMWTIEexpEFtwo}{10.0}
\resdef{KMWPowExpEFtwo}{68.4}
\resdef{KMWPowMinEFtwo}{66.7}
\resdef{KMWPowMaxEFtwo}{71.1}
\resdef{KMWPETzeroEFtwo}{30.9}
\resdef{KMWENzeroEFtwo}{34.5}
\resdef{KMWDurzeroEFtwo}{10.7}
\resdef{KMWLamEFtwo}{0.880}
\resdef{KMWGamEFtwo}{0.85}
\resdef{KMWTIEminIFone}{9.3}
\resdef{KMWTIEmaxIFone}{10.4}
\resdef{KMWTIEexpIFone}{10.4}
\resdef{KMWPowExpIFone}{77.4}
\resdef{KMWPowMinIFone}{77.0}
\resdef{KMWPowMaxIFone}{77.8}
\resdef{KMWPETzeroIFone}{59.7}
\resdef{KMWENzeroIFone}{37.4}
\resdef{KMWDurzeroIFone}{12.1}
\resdef{KMWLamIFone}{0.870}
\resdef{KMWGamIFone}{1.00}
\resdef{KMWTIEminIFtwo}{9.2}
\resdef{KMWTIEmaxIFtwo}{10.5}
\resdef{KMWTIEexpIFtwo}{10.0}
\resdef{KMWPowExpIFtwo}{71.9}
\resdef{KMWPowMinIFtwo}{70.8}
\resdef{KMWPowMaxIFtwo}{73.8}
\resdef{KMWPETzeroIFtwo}{65.2}
\resdef{KMWENzeroIFtwo}{36.8}
\resdef{KMWDurzeroIFtwo}{10.5}
\resdef{KMWLamIFtwo}{0.890}
\resdef{KMWGamIFtwo}{0.80}
\resdef{BKMTIEmaxCfgEFone}{10.6}
\resdef{BKMTIEminCfgEFone}{6.9}
\resdef{BKMPowMinCfgEFone}{67.3}
\resdef{BKMPowMaxCfgEFone}{86.4}
\resdef{BKMTIEmaxCfgEFoneGuThree}{10.6}
\resdef{BKMTIEminCfgEFoneGuThree}{7.1}
\resdef{BKMPowMinCfgEFoneGuThree}{68.1}
\resdef{BKMPowMaxCfgEFoneGuThree}{88.4}
\resdef{BKMTIEmaxCfgEFtwo}{11.0}
\resdef{BKMTIEminCfgEFtwo}{8.6}
\resdef{BKMPowMinCfgEFtwo}{60.9}
\resdef{BKMPowMaxCfgEFtwo}{85.3}
\resdef{BKMTIEmaxCfgEFtwoGuThree}{11.0}
\resdef{BKMTIEminCfgEFtwoGuThree}{8.6}
\resdef{BKMPowMinCfgEFtwoGuThree}{61.2}
\resdef{BKMPowMaxCfgEFtwoGuThree}{86.3}
\resdef{BKMTIEmaxCfgIFone}{10.6}
\resdef{BKMTIEminCfgIFone}{8.1}
\resdef{BKMPowMinCfgIFone}{68.7}
\resdef{BKMPowMaxCfgIFone}{87.0}
\resdef{BKMTIEmaxCfgIFoneGuThree}{10.7}
\resdef{BKMTIEminCfgIFoneGuThree}{8.5}
\resdef{BKMPowMinCfgIFoneGuThree}{68.7}
\resdef{BKMPowMaxCfgIFoneGuThree}{88.4}
\resdef{BKMTIEmaxCfgIFtwo}{10.9}
\resdef{BKMTIEminCfgIFtwo}{9.1}
\resdef{BKMPowMinCfgIFtwo}{61.3}
\resdef{BKMPowMaxCfgIFtwo}{86.0}
\resdef{BKMTIEmaxCfgIFtwoGuThree}{10.9}
\resdef{BKMTIEminCfgIFtwoGuThree}{9.0}
\resdef{BKMPowMinCfgIFtwoGuThree}{61.3}
\resdef{BKMPowMaxCfgIFtwoGuThree}{86.4}
\resdef{KMWTIEmaxCfgEFone}{10.4}
\resdef{KMWTIEminCfgEFone}{7.2}
\resdef{KMWPowMinCfgEFone}{64.7}
\resdef{KMWPowMaxCfgEFone}{82.7}
\resdef{KMWTIEmaxCfgEFoneGuThree}{10.4}
\resdef{KMWTIEminCfgEFoneGuThree}{7.3}
\resdef{KMWPowMinCfgEFoneGuThree}{65.0}
\resdef{KMWPowMaxCfgEFoneGuThree}{83.4}
\resdef{KMWTIEmaxCfgEFtwo}{10.6}
\resdef{KMWTIEminCfgEFtwo}{8.9}
\resdef{KMWPowMinCfgEFtwo}{58.3}
\resdef{KMWPowMaxCfgEFtwo}{82.3}
\resdef{KMWTIEmaxCfgEFtwoGuThree}{10.6}
\resdef{KMWTIEminCfgEFtwoGuThree}{8.9}
\resdef{KMWPowMinCfgEFtwoGuThree}{58.4}
\resdef{KMWPowMaxCfgEFtwoGuThree}{82.4}
\resdef{KMWTIEmaxCfgIFone}{10.7}
\resdef{KMWTIEminCfgIFone}{8.3}
\resdef{KMWPowMinCfgIFone}{68.7}
\resdef{KMWPowMaxCfgIFone}{87.3}
\resdef{KMWTIEmaxCfgIFoneGuThree}{10.7}
\resdef{KMWTIEminCfgIFoneGuThree}{8.5}
\resdef{KMWPowMinCfgIFoneGuThree}{68.7}
\resdef{KMWPowMaxCfgIFoneGuThree}{88.4}
\resdef{KMWTIEmaxCfgIFtwo}{10.7}
\resdef{KMWTIEminCfgIFtwo}{9.2}
\resdef{KMWPowMinCfgIFtwo}{61.2}
\resdef{KMWPowMaxCfgIFtwo}{86.0}
\resdef{KMWTIEmaxCfgIFtwoGuThree}{10.6}
\resdef{KMWTIEminCfgIFtwoGuThree}{9.0}
\resdef{KMWPowMinCfgIFtwoGuThree}{61.2}
\resdef{KMWPowMaxCfgIFtwoGuThree}{86.3}
\resdef{ZhouTIEmaxCfgEFone}{41.2}
\resdef{ZhouTIEminCfgEFone}{0.5}
\resdef{ZhouPowMinCfgEFone}{64.7}
\resdef{ZhouPowMaxCfgEFone}{88.0}
\resdef{ZhouTIEmaxCfgEFoneGuThree}{44.5}
\resdef{ZhouTIEminCfgEFoneGuThree}{0.4}
\resdef{ZhouPowMinCfgEFoneGuThree}{77.2}
\resdef{ZhouPowMaxCfgEFoneGuThree}{95.3}
\resdef{ZhouTIEmaxCfgEFtwo}{76.6}
\resdef{ZhouTIEminCfgEFtwo}{0.2}
\resdef{ZhouPowMinCfgEFtwo}{61.9}
\resdef{ZhouPowMaxCfgEFtwo}{87.3}
\resdef{ZhouTIEmaxCfgEFtwoGuThree}{67.5}
\resdef{ZhouTIEminCfgEFtwoGuThree}{0.7}
\resdef{ZhouPowMinCfgEFtwoGuThree}{70.9}
\resdef{ZhouPowMaxCfgEFtwoGuThree}{93.7}
\resdef{ZhouTIEmaxCfgIFone}{45.7}
\resdef{ZhouTIEminCfgIFone}{0.5}
\resdef{ZhouPowMinCfgIFone}{69.7}
\resdef{ZhouPowMaxCfgIFone}{91.0}
\resdef{ZhouTIEmaxCfgIFoneGuThree}{40.9}
\resdef{ZhouTIEminCfgIFoneGuThree}{0.5}
\resdef{ZhouPowMinCfgIFoneGuThree}{71.4}
\resdef{ZhouPowMaxCfgIFoneGuThree}{94.0}
\resdef{ZhouTIEmaxCfgIFtwo}{75.0}
\resdef{ZhouTIEminCfgIFtwo}{0.3}
\resdef{ZhouPowMinCfgIFtwo}{66.9}
\resdef{ZhouPowMaxCfgIFtwo}{90.3}
\resdef{ZhouTIEmaxCfgIFtwoGuThree}{75.1}
\resdef{ZhouTIEminCfgIFtwoGuThree}{0.3}
\resdef{ZhouPowMinCfgIFtwoGuThree}{68.4}
\resdef{ZhouPowMaxCfgIFtwoGuThree}{93.2}
\resdef{LiWuTIEmaxCfgEFone}{34.7}
\resdef{LiWuTIEminCfgEFone}{0.6}
\resdef{LiWuPowMinCfgEFone}{70.6}
\resdef{LiWuPowMaxCfgEFone}{91.1}
\resdef{LiWuTIEmaxCfgEFoneGuThree}{44.5}
\resdef{LiWuTIEminCfgEFoneGuThree}{0.3}
\resdef{LiWuPowMinCfgEFoneGuThree}{77.6}
\resdef{LiWuPowMaxCfgEFoneGuThree}{95.5}
\resdef{LiWuTIEmaxCfgEFtwo}{72.3}
\resdef{LiWuTIEminCfgEFtwo}{0.3}
\resdef{LiWuPowMinCfgEFtwo}{67.1}
\resdef{LiWuPowMaxCfgEFtwo}{90.3}
\resdef{LiWuTIEmaxCfgEFtwoGuThree}{66.5}
\resdef{LiWuTIEminCfgEFtwoGuThree}{0.8}
\resdef{LiWuPowMinCfgEFtwoGuThree}{71.6}
\resdef{LiWuPowMaxCfgEFtwoGuThree}{94.1}
\resdef{LiWuTIEmaxCfgIFone}{43.3}
\resdef{LiWuTIEminCfgIFone}{0.5}
\resdef{LiWuPowMinCfgIFone}{70.8}
\resdef{LiWuPowMaxCfgIFone}{92.0}
\resdef{LiWuTIEmaxCfgIFoneGuThree}{42.2}
\resdef{LiWuTIEminCfgIFoneGuThree}{0.6}
\resdef{LiWuPowMinCfgIFoneGuThree}{72.1}
\resdef{LiWuPowMaxCfgIFoneGuThree}{94.3}
\resdef{LiWuTIEmaxCfgIFtwo}{75.0}
\resdef{LiWuTIEminCfgIFtwo}{0.3}
\resdef{LiWuPowMinCfgIFtwo}{67.6}
\resdef{LiWuPowMaxCfgIFtwo}{91.3}
\resdef{LiWuTIEmaxCfgIFtwoGuThree}{75.0}
\resdef{LiWuTIEminCfgIFtwoGuThree}{0.3}
\resdef{LiWuPowMinCfgIFtwoGuThree}{68.9}
\resdef{LiWuPowMaxCfgIFtwoGuThree}{93.3}
\resdef{WCRTIEmaxCfgEFone}{69.6}
\resdef{WCRTIEminCfgEFone}{0.3}
\resdef{WCRPowMinCfgEFone}{65.8}
\resdef{WCRPowMaxCfgEFone}{87.5}
\resdef{WCRTIEmaxCfgEFoneGuThree}{65.0}
\resdef{WCRTIEminCfgEFoneGuThree}{0.5}
\resdef{WCRPowMinCfgEFoneGuThree}{72.0}
\resdef{WCRPowMaxCfgEFoneGuThree}{90.8}
\resdef{WCRTIEmaxCfgEFtwo}{78.6}
\resdef{WCRTIEminCfgEFtwo}{0.2}
\resdef{WCRPowMinCfgEFtwo}{64.1}
\resdef{WCRPowMaxCfgEFtwo}{87.1}
\resdef{WCRTIEmaxCfgEFtwoGuThree}{74.8}
\resdef{WCRTIEminCfgEFtwoGuThree}{0.4}
\resdef{WCRPowMinCfgEFtwoGuThree}{69.0}
\resdef{WCRPowMaxCfgEFtwoGuThree}{90.1}
\resdef{WCRTIEmaxCfgIFone}{73.0}
\resdef{WCRTIEminCfgIFone}{0.4}
\resdef{WCRPowMinCfgIFone}{67.2}
\resdef{WCRPowMaxCfgIFone}{88.7}
\resdef{WCRTIEmaxCfgIFoneGuThree}{71.3}
\resdef{WCRTIEminCfgIFoneGuThree}{0.4}
\resdef{WCRPowMinCfgIFoneGuThree}{68.3}
\resdef{WCRPowMaxCfgIFoneGuThree}{90.3}
\resdef{WCRTIEmaxCfgIFtwo}{79.6}
\resdef{WCRTIEminCfgIFtwo}{0.3}
\resdef{WCRPowMinCfgIFtwo}{65.9}
\resdef{WCRPowMaxCfgIFtwo}{88.4}
\resdef{WCRTIEmaxCfgIFtwoGuThree}{79.3}
\resdef{WCRTIEminCfgIFtwoGuThree}{0.3}
\resdef{WCRPowMinCfgIFtwoGuThree}{66.7}
\resdef{WCRPowMaxCfgIFtwoGuThree}{89.8}
\resdef{TOPTIEmaxCfgEFone}{12.8}
\resdef{TOPTIEminCfgEFone}{4.0}
\resdef{TOPPowMinCfgEFone}{67.4}
\resdef{TOPPowMaxCfgEFone}{86.7}
\resdef{TOPTIEmaxCfgEFoneGuThree}{12.8}
\resdef{TOPTIEminCfgEFoneGuThree}{6.0}
\resdef{TOPPowMinCfgEFoneGuThree}{69.2}
\resdef{TOPPowMaxCfgEFoneGuThree}{88.3}
\resdef{TOPTIEmaxCfgEFtwo}{34.3}
\resdef{TOPTIEminCfgEFtwo}{1.9}
\resdef{TOPPowMinCfgEFtwo}{65.2}
\resdef{TOPPowMaxCfgEFtwo}{87.1}
\resdef{TOPTIEmaxCfgEFtwoGuThree}{31.9}
\resdef{TOPTIEminCfgEFtwoGuThree}{3.6}
\resdef{TOPPowMinCfgEFtwoGuThree}{66.5}
\resdef{TOPPowMaxCfgEFtwoGuThree}{88.2}
\resdef{TOPTIEmaxCfgIFone}{14.8}
\resdef{TOPTIEminCfgIFone}{4.2}
\resdef{TOPPowMinCfgIFone}{65.8}
\resdef{TOPPowMaxCfgIFone}{86.2}
\resdef{TOPTIEmaxCfgIFoneGuThree}{14.8}
\resdef{TOPTIEminCfgIFoneGuThree}{4.3}
\resdef{TOPPowMinCfgIFoneGuThree}{67.1}
\resdef{TOPPowMaxCfgIFoneGuThree}{87.7}
\resdef{TOPTIEmaxCfgIFtwo}{36.4}
\resdef{TOPTIEminCfgIFtwo}{2.5}
\resdef{TOPPowMinCfgIFtwo}{65.5}
\resdef{TOPPowMaxCfgIFtwo}{86.8}
\resdef{TOPTIEmaxCfgIFtwoGuThree}{36.4}
\resdef{TOPTIEminCfgIFtwoGuThree}{2.6}
\resdef{TOPPowMinCfgIFtwoGuThree}{66.2}
\resdef{TOPPowMaxCfgIFtwoGuThree}{87.8}
\resdef{BKMTIEmaxAccSlowEFone}{9.8}
\resdef{BKMTIEminAccSlowEFone}{9.0}
\resdef{BKMPowExpAccSlowEFone}{74.8}
\resdef{BKMTIEmaxAccFastEFone}{10.9}
\resdef{BKMTIEminAccFastEFone}{9.9}
\resdef{BKMPowExpAccFastEFone}{78.9}
\resdef{BKMTIEmaxDropTenEFone}{13.1}
\resdef{BKMTIEminDropTenEFone}{12.3}
\resdef{BKMPowExpDropTenEFone}{79.0}
\resdef{BKMTIEmaxDropTwentyEFone}{13.6}
\resdef{BKMTIEminDropTwentyEFone}{12.3}
\resdef{BKMPowExpDropTwentyEFone}{78.1}
\resdef{BKMTIEmaxAccSlowEFtwo}{9.6}
\resdef{BKMTIEminAccSlowEFtwo}{8.5}
\resdef{BKMPowExpAccSlowEFtwo}{71.2}
\resdef{BKMTIEmaxAccFastEFtwo}{11.9}
\resdef{BKMTIEminAccFastEFtwo}{10.0}
\resdef{BKMPowExpAccFastEFtwo}{67.5}
\resdef{BKMTIEmaxDropTenEFtwo}{10.8}
\resdef{BKMTIEminDropTenEFtwo}{9.4}
\resdef{BKMPowExpDropTenEFtwo}{69.7}
\resdef{BKMTIEmaxDropTwentyEFtwo}{10.6}
\resdef{BKMTIEminDropTwentyEFtwo}{9.5}
\resdef{BKMPowExpDropTwentyEFtwo}{67.4}
\resdef{BKMTIEmaxAccSlowIFone}{10.1}
\resdef{BKMTIEminAccSlowIFone}{9.1}
\resdef{BKMPowExpAccSlowIFone}{76.0}
\resdef{BKMTIEmaxAccFastIFone}{10.6}
\resdef{BKMTIEminAccFastIFone}{9.9}
\resdef{BKMPowExpAccFastIFone}{78.1}
\resdef{BKMTIEmaxDropTenIFone}{13.0}
\resdef{BKMTIEminDropTenIFone}{12.3}
\resdef{BKMPowExpDropTenIFone}{79.5}
\resdef{BKMTIEmaxDropTwentyIFone}{13.6}
\resdef{BKMTIEminDropTwentyIFone}{12.8}
\resdef{BKMPowExpDropTwentyIFone}{78.9}
\resdef{BKMTIEmaxAccSlowIFtwo}{9.8}
\resdef{BKMTIEminAccSlowIFtwo}{8.6}
\resdef{BKMPowExpAccSlowIFtwo}{72.5}
\resdef{BKMTIEmaxAccFastIFtwo}{11.8}
\resdef{BKMTIEminAccFastIFtwo}{10.2}
\resdef{BKMPowExpAccFastIFtwo}{67.6}
\resdef{BKMTIEmaxDropTenIFtwo}{11.0}
\resdef{BKMTIEminDropTenIFtwo}{9.7}
\resdef{BKMPowExpDropTenIFtwo}{70.7}
\resdef{BKMTIEmaxDropTwentyIFtwo}{10.9}
\resdef{BKMTIEminDropTwentyIFtwo}{9.9}
\resdef{BKMPowExpDropTwentyIFtwo}{68.5}
\resdef{KMWTIEmaxAccSlowEFone}{9.7}
\resdef{KMWTIEminAccSlowEFone}{8.8}
\resdef{KMWPowExpAccSlowEFone}{71.1}
\resdef{KMWTIEmaxAccFastEFone}{10.4}
\resdef{KMWTIEminAccFastEFone}{9.5}
\resdef{KMWPowExpAccFastEFone}{75.8}
\resdef{KMWTIEmaxDropTenEFone}{12.2}
\resdef{KMWTIEminDropTenEFone}{11.5}
\resdef{KMWPowExpDropTenEFone}{73.8}
\resdef{KMWTIEmaxDropTwentyEFone}{12.6}
\resdef{KMWTIEminDropTwentyEFone}{11.9}
\resdef{KMWPowExpDropTwentyEFone}{72.8}
\resdef{KMWTIEmaxAccSlowEFtwo}{10.3}
\resdef{KMWTIEminAccSlowEFtwo}{9.1}
\resdef{KMWPowExpAccSlowEFtwo}{69.4}
\resdef{KMWTIEmaxAccFastEFtwo}{12.0}
\resdef{KMWTIEminAccFastEFtwo}{11.0}
\resdef{KMWPowExpAccFastEFtwo}{66.6}
\resdef{KMWTIEmaxDropTenEFtwo}{10.6}
\resdef{KMWTIEminDropTenEFtwo}{9.3}
\resdef{KMWPowExpDropTenEFtwo}{66.5}
\resdef{KMWTIEmaxDropTwentyEFtwo}{10.3}
\resdef{KMWTIEminDropTwentyEFtwo}{9.8}
\resdef{KMWPowExpDropTwentyEFtwo}{64.2}
\resdef{KMWTIEmaxAccSlowIFone}{10.3}
\resdef{KMWTIEminAccSlowIFone}{9.2}
\resdef{KMWPowExpAccSlowIFone}{76.3}
\resdef{KMWTIEmaxAccFastIFone}{10.7}
\resdef{KMWTIEminAccFastIFone}{10.0}
\resdef{KMWPowExpAccFastIFone}{78.4}
\resdef{KMWTIEmaxDropTenIFone}{11.9}
\resdef{KMWTIEminDropTenIFone}{11.2}
\resdef{KMWPowExpDropTenIFone}{78.2}
\resdef{KMWTIEmaxDropTwentyIFone}{12.0}
\resdef{KMWTIEminDropTwentyIFone}{11.3}
\resdef{KMWPowExpDropTwentyIFone}{77.2}
\resdef{KMWTIEmaxAccSlowIFtwo}{9.9}
\resdef{KMWTIEminAccSlowIFtwo}{8.6}
\resdef{KMWPowExpAccSlowIFtwo}{72.7}
\resdef{KMWTIEmaxAccFastIFtwo}{11.8}
\resdef{KMWTIEminAccFastIFtwo}{10.9}
\resdef{KMWPowExpAccFastIFtwo}{67.2}
\resdef{KMWTIEmaxDropTenIFtwo}{10.8}
\resdef{KMWTIEminDropTenIFtwo}{9.5}
\resdef{KMWPowExpDropTenIFtwo}{70.6}
\resdef{KMWTIEmaxDropTwentyIFtwo}{10.7}
\resdef{KMWTIEminDropTwentyIFtwo}{10.1}
\resdef{KMWPowExpDropTwentyIFtwo}{68.2}
\resdef{ZhouTIEmaxAccSlowEFone}{28.0}
\resdef{ZhouTIEminAccSlowEFone}{8.7}
\resdef{ZhouPowExpAccSlowEFone}{81.8}
\resdef{ZhouTIEmaxAccFastEFone}{29.9}
\resdef{ZhouTIEminAccFastEFone}{0.4}
\resdef{ZhouPowExpAccFastEFone}{66.8}
\resdef{ZhouTIEmaxDropTenEFone}{27.9}
\resdef{ZhouTIEminDropTenEFone}{1.6}
\resdef{ZhouPowExpDropTenEFone}{74.7}
\resdef{ZhouTIEmaxDropTwentyEFone}{34.4}
\resdef{ZhouTIEminDropTwentyEFone}{1.2}
\resdef{ZhouPowExpDropTwentyEFone}{73.4}
\resdef{ZhouTIEmaxAccSlowEFtwo}{26.9}
\resdef{ZhouTIEminAccSlowEFtwo}{7.3}
\resdef{ZhouPowExpAccSlowEFtwo}{80.5}
\resdef{ZhouTIEmaxAccFastEFtwo}{73.8}
\resdef{ZhouTIEminAccFastEFtwo}{0.2}
\resdef{ZhouPowExpAccFastEFtwo}{63.9}
\resdef{ZhouTIEmaxDropTenEFtwo}{51.3}
\resdef{ZhouTIEminDropTenEFtwo}{1.2}
\resdef{ZhouPowExpDropTenEFtwo}{72.4}
\resdef{ZhouTIEmaxDropTwentyEFtwo}{56.8}
\resdef{ZhouTIEminDropTwentyEFtwo}{0.7}
\resdef{ZhouPowExpDropTwentyEFtwo}{71.4}
\resdef{ZhouTIEmaxAccSlowIFone}{28.3}
\resdef{ZhouTIEminAccSlowIFone}{9.2}
\resdef{ZhouPowExpAccSlowIFone}{85.5}
\resdef{ZhouTIEmaxAccFastIFone}{34.7}
\resdef{ZhouTIEminAccFastIFone}{0.4}
\resdef{ZhouPowExpAccFastIFone}{77.9}
\resdef{ZhouTIEmaxDropTenIFone}{31.0}
\resdef{ZhouTIEminDropTenIFone}{1.4}
\resdef{ZhouPowExpDropTenIFone}{78.7}
\resdef{ZhouTIEmaxDropTwentyIFone}{39.0}
\resdef{ZhouTIEminDropTwentyIFone}{0.9}
\resdef{ZhouPowExpDropTwentyIFone}{78.4}
\resdef{ZhouTIEmaxAccSlowIFtwo}{27.9}
\resdef{ZhouTIEminAccSlowIFtwo}{8.1}
\resdef{ZhouPowExpAccSlowIFtwo}{84.1}
\resdef{ZhouTIEmaxAccFastIFtwo}{75.6}
\resdef{ZhouTIEminAccFastIFtwo}{0.3}
\resdef{ZhouPowExpAccFastIFtwo}{76.0}
\resdef{ZhouTIEmaxDropTenIFtwo}{52.8}
\resdef{ZhouTIEminDropTenIFtwo}{1.2}
\resdef{ZhouPowExpDropTenIFtwo}{77.0}
\resdef{ZhouTIEmaxDropTwentyIFtwo}{58.5}
\resdef{ZhouTIEminDropTwentyIFtwo}{0.8}
\resdef{ZhouPowExpDropTwentyIFtwo}{76.8}
\resdef{LiWuTIEmaxAccSlowEFone}{32.1}
\resdef{LiWuTIEminAccSlowEFone}{7.8}
\resdef{LiWuPowExpAccSlowEFone}{84.2}
\resdef{LiWuTIEmaxAccFastEFone}{26.5}
\resdef{LiWuTIEminAccFastEFone}{0.7}
\resdef{LiWuPowExpAccFastEFone}{75.0}
\resdef{LiWuTIEmaxDropTenEFone}{23.9}
\resdef{LiWuTIEminDropTenEFone}{2.2}
\resdef{LiWuPowExpDropTenEFone}{79.8}
\resdef{LiWuTIEmaxDropTwentyEFone}{28.9}
\resdef{LiWuTIEminDropTwentyEFone}{1.7}
\resdef{LiWuPowExpDropTwentyEFone}{78.3}
\resdef{LiWuTIEmaxAccSlowEFtwo}{28.1}
\resdef{LiWuTIEminAccSlowEFtwo}{8.8}
\resdef{LiWuPowExpAccSlowEFtwo}{82.8}
\resdef{LiWuTIEmaxAccFastEFtwo}{71.0}
\resdef{LiWuTIEminAccFastEFtwo}{0.3}
\resdef{LiWuPowExpAccFastEFtwo}{71.6}
\resdef{LiWuTIEmaxDropTenEFtwo}{46.6}
\resdef{LiWuTIEminDropTenEFtwo}{1.4}
\resdef{LiWuPowExpDropTenEFtwo}{77.2}
\resdef{LiWuTIEmaxDropTwentyEFtwo}{52.4}
\resdef{LiWuTIEminDropTwentyEFtwo}{1.0}
\resdef{LiWuPowExpDropTwentyEFtwo}{76.2}
\resdef{LiWuTIEmaxAccSlowIFone}{31.4}
\resdef{LiWuTIEminAccSlowIFone}{10.9}
\resdef{LiWuPowExpAccSlowIFone}{86.8}
\resdef{LiWuTIEmaxAccFastIFone}{32.8}
\resdef{LiWuTIEminAccFastIFone}{0.4}
\resdef{LiWuPowExpAccFastIFone}{77.7}
\resdef{LiWuTIEmaxDropTenIFone}{29.3}
\resdef{LiWuTIEminDropTenIFone}{1.7}
\resdef{LiWuPowExpDropTenIFone}{79.9}
\resdef{LiWuTIEmaxDropTwentyIFone}{36.6}
\resdef{LiWuTIEminDropTwentyIFone}{1.1}
\resdef{LiWuPowExpDropTwentyIFone}{79.7}
\resdef{LiWuTIEmaxAccSlowIFtwo}{28.2}
\resdef{LiWuTIEminAccSlowIFtwo}{9.1}
\resdef{LiWuPowExpAccSlowIFtwo}{85.1}
\resdef{LiWuTIEmaxAccFastIFtwo}{74.6}
\resdef{LiWuTIEminAccFastIFtwo}{0.3}
\resdef{LiWuPowExpAccFastIFtwo}{76.1}
\resdef{LiWuTIEmaxDropTenIFtwo}{51.4}
\resdef{LiWuTIEminDropTenIFtwo}{1.4}
\resdef{LiWuPowExpDropTenIFtwo}{78.1}
\resdef{LiWuTIEmaxDropTwentyIFtwo}{57.5}
\resdef{LiWuTIEminDropTwentyIFtwo}{0.9}
\resdef{LiWuPowExpDropTwentyIFtwo}{78.1}
\resdef{WCRTIEmaxAccSlowEFone}{56.8}
\resdef{WCRTIEminAccSlowEFone}{1.2}
\resdef{WCRPowExpAccSlowEFone}{78.3}
\resdef{WCRTIEmaxAccFastEFone}{55.9}
\resdef{WCRTIEminAccFastEFone}{0.3}
\resdef{WCRPowExpAccFastEFone}{71.0}
\resdef{WCRTIEmaxDropTenEFone}{60.3}
\resdef{WCRTIEminDropTenEFone}{0.7}
\resdef{WCRPowExpDropTenEFone}{75.0}
\resdef{WCRTIEmaxDropTwentyEFone}{63.6}
\resdef{WCRTIEminDropTwentyEFone}{0.3}
\resdef{WCRPowExpDropTwentyEFone}{74.4}
\resdef{WCRTIEmaxAccSlowEFtwo}{62.1}
\resdef{WCRTIEminAccSlowEFtwo}{1.0}
\resdef{WCRPowExpAccSlowEFtwo}{77.0}
\resdef{WCRTIEmaxAccFastEFtwo}{75.6}
\resdef{WCRTIEminAccFastEFtwo}{0.2}
\resdef{WCRPowExpAccFastEFtwo}{68.5}
\resdef{WCRTIEmaxDropTenEFtwo}{69.2}
\resdef{WCRTIEminDropTenEFtwo}{0.5}
\resdef{WCRPowExpDropTenEFtwo}{73.4}
\resdef{WCRTIEmaxDropTwentyEFtwo}{71.4}
\resdef{WCRTIEminDropTwentyEFtwo}{0.3}
\resdef{WCRPowExpDropTwentyEFtwo}{72.7}
\resdef{WCRTIEmaxAccSlowIFone}{61.1}
\resdef{WCRTIEminAccSlowIFone}{1.5}
\resdef{WCRPowExpAccSlowIFone}{80.7}
\resdef{WCRTIEmaxAccFastIFone}{59.8}
\resdef{WCRTIEminAccFastIFone}{0.3}
\resdef{WCRPowExpAccFastIFone}{75.0}
\resdef{WCRTIEmaxDropTenIFone}{63.6}
\resdef{WCRTIEminDropTenIFone}{0.6}
\resdef{WCRPowExpDropTenIFone}{75.9}
\resdef{WCRTIEmaxDropTwentyIFone}{66.5}
\resdef{WCRTIEminDropTwentyIFone}{0.4}
\resdef{WCRPowExpDropTwentyIFone}{76.2}
\resdef{WCRTIEmaxAccSlowIFtwo}{65.1}
\resdef{WCRTIEminAccSlowIFtwo}{1.1}
\resdef{WCRPowExpAccSlowIFtwo}{79.4}
\resdef{WCRTIEmaxAccFastIFtwo}{78.0}
\resdef{WCRTIEminAccFastIFtwo}{0.2}
\resdef{WCRPowExpAccFastIFtwo}{74.6}
\resdef{WCRTIEmaxDropTenIFtwo}{71.4}
\resdef{WCRTIEminDropTenIFtwo}{0.5}
\resdef{WCRPowExpDropTenIFtwo}{74.9}
\resdef{WCRTIEmaxDropTwentyIFtwo}{73.9}
\resdef{WCRTIEminDropTwentyIFtwo}{0.3}
\resdef{WCRPowExpDropTwentyIFtwo}{75.4}
\resdef{TOPTIEmaxAccSlowEFone}{10.2}
\resdef{TOPTIEminAccSlowEFone}{8.2}
\resdef{TOPPowExpAccSlowEFone}{74.7}
\resdef{TOPTIEmaxAccFastEFone}{10.8}
\resdef{TOPTIEminAccFastEFone}{3.9}
\resdef{TOPPowExpAccFastEFone}{77.0}
\resdef{TOPTIEmaxDropTenEFone}{17.8}
\resdef{TOPTIEminDropTenEFone}{7.5}
\resdef{TOPPowExpDropTenEFone}{80.2}
\resdef{TOPTIEmaxDropTwentyEFone}{23.1}
\resdef{TOPTIEminDropTwentyEFone}{6.9}
\resdef{TOPPowExpDropTwentyEFone}{80.8}
\resdef{TOPTIEmaxAccSlowEFtwo}{13.8}
\resdef{TOPTIEminAccSlowEFtwo}{6.0}
\resdef{TOPPowExpAccSlowEFtwo}{72.0}
\resdef{TOPTIEmaxAccFastEFtwo}{39.0}
\resdef{TOPTIEminAccFastEFtwo}{2.3}
\resdef{TOPPowExpAccFastEFtwo}{77.4}
\resdef{TOPTIEmaxDropTenEFtwo}{25.4}
\resdef{TOPTIEminDropTenEFtwo}{4.4}
\resdef{TOPPowExpDropTenEFtwo}{75.0}
\resdef{TOPTIEmaxDropTwentyEFtwo}{30.2}
\resdef{TOPTIEminDropTwentyEFtwo}{3.9}
\resdef{TOPPowExpDropTwentyEFtwo}{74.7}
\resdef{TOPTIEmaxAccSlowIFone}{10.0}
\resdef{TOPTIEminAccSlowIFone}{8.3}
\resdef{TOPPowExpAccSlowIFone}{75.1}
\resdef{TOPTIEmaxAccFastIFone}{10.7}
\resdef{TOPTIEminAccFastIFone}{4.0}
\resdef{TOPPowExpAccFastIFone}{75.9}
\resdef{TOPTIEmaxDropTenIFone}{17.1}
\resdef{TOPTIEminDropTenIFone}{6.6}
\resdef{TOPPowExpDropTenIFone}{78.2}
\resdef{TOPTIEmaxDropTwentyIFone}{22.1}
\resdef{TOPTIEminDropTwentyIFone}{6.1}
\resdef{TOPPowExpDropTwentyIFone}{79.1}
\resdef{TOPTIEmaxAccSlowIFtwo}{14.8}
\resdef{TOPTIEminAccSlowIFtwo}{7.5}
\resdef{TOPPowExpAccSlowIFtwo}{74.9}
\resdef{TOPTIEmaxAccFastIFtwo}{40.7}
\resdef{TOPTIEminAccFastIFtwo}{3.1}
\resdef{TOPPowExpAccFastIFtwo}{78.5}
\resdef{TOPTIEmaxDropTenIFtwo}{26.2}
\resdef{TOPTIEminDropTenIFtwo}{4.7}
\resdef{TOPPowExpDropTenIFtwo}{75.8}
\resdef{TOPTIEmaxDropTwentyIFtwo}{31.5}
\resdef{TOPTIEminDropTwentyIFtwo}{4.3}
\resdef{TOPPowExpDropTwentyIFtwo}{76.3}
\resdef{BKMRobustTIEmaxAccSlowEFone}{5.7}
\resdef{BKMRobustPowExpAccSlowEFone}{64.9}
\resdef{BKMRobustTIEmaxAccFastEFone}{6.1}
\resdef{BKMRobustPowExpAccFastEFone}{68.4}
\resdef{BKMRobustTIEmaxDropTenEFone}{7.2}
\resdef{BKMRobustPowExpDropTenEFone}{69.1}
\resdef{BKMRobustTIEmaxDropTwentyEFone}{7.3}
\resdef{BKMRobustPowExpDropTwentyEFone}{67.3}
\resdef{BKMRobustTIEmaxAccSlowIFone}{5.9}
\resdef{BKMRobustPowExpAccSlowIFone}{66.3}
\resdef{BKMRobustTIEmaxAccFastIFone}{6.0}
\resdef{BKMRobustPowExpAccFastIFone}{68.1}
\resdef{BKMRobustTIEmaxDropTenIFone}{7.5}
\resdef{BKMRobustPowExpDropTenIFone}{69.8}
\resdef{BKMRobustTIEmaxDropTwentyIFone}{7.4}
\resdef{BKMRobustPowExpDropTwentyIFone}{68.2}
\resdef{MedStauWHalf}{0.375}
\resdef{BKMMedWHalf}{62.1}
\resdef{BKMtnMedWHalf}{48.9}
\resdef{ZhouMedWHalf}{22.2}
\resdef{LiWuMedWHalf}{28.7}
\resdef{WCRMedWHalf}{19.1}
\resdef{TOPMedWHalf}{45.3}
\resdef{CCMedWHalf}{6.9}
\resdef{KMWMedWHalf}{62.0}
\resdef{MedStauWOneHalf}{0.141}
\resdef{BKMMedWOneHalf}{0.1}
\resdef{BKMtnMedWOneHalf}{0.1}
\resdef{ZhouMedWOneHalf}{0.3}
\resdef{LiWuMedWOneHalf}{0.2}
\resdef{WCRMedWOneHalf}{1.1}
\resdef{TOPMedWOneHalf}{0.2}
\resdef{CCMedWOneHalf}{0.1}
\resdef{KMWMedWOneHalf}{0.1}
\resdef{MedStauWTwo}{0.062}
\resdef{BKMMedWTwo}{0.0}
\resdef{BKMtnMedWTwo}{0.0}
\resdef{ZhouMedWTwo}{0.0}
\resdef{LiWuMedWTwo}{0.0}
\resdef{WCRMedWTwo}{0.0}
\resdef{TOPMedWTwo}{0.0}
\resdef{CCMedWTwo}{0.0}
\resdef{KMWMedWTwo}{0.0}
\resdef{BKMTIEmaxOracle}{10.8}
\resdef{BKMPowMinOracle}{70.2}
\resdef{BKMPowMaxOracle}{73.4}
\resdef{ZhouTIEmaxOracle}{9.9}
\resdef{ZhouPowMinOracle}{46.7}
\resdef{ZhouPowMaxOracle}{82.9}
\resdef{LiWuTIEmaxOracle}{10.4}
\resdef{LiWuPowMinOracle}{60.7}
\resdef{LiWuPowMaxOracle}{84.5}
\resdef{WCRTIEmaxOracle}{10.3}
\resdef{WCRPowMinOracle}{53.1}
\resdef{WCRPowMaxOracle}{84.6}
\resdef{KMWTIEmaxOracle}{10.9}
\resdef{KMWPowMinOracle}{66.9}
\resdef{KMWPowMaxOracle}{70.9}
\resdef{BKMBiasMaxFone}{0.5}
\resdef{BKMCovMinFone}{92.4}
\resdef{BKMCovMaxFone}{94.8}
\resdef{BKMRMSEminFone}{0.066}
\resdef{BKMRMSEmaxFone}{0.077}
\resdef{BKMBiasMaxFtwo}{0.5}
\resdef{BKMCovMinFtwo}{93.9}
\resdef{BKMCovMaxFtwo}{94.9}
\resdef{BKMRMSEminFtwo}{0.069}
\resdef{BKMRMSEmaxFtwo}{0.084}
\resdef{ZhouBiasMaxFone}{4.4}
\resdef{ZhouCovMinFone}{83.0}
\resdef{ZhouCovMaxFone}{99.6}
\resdef{ZhouRMSEminFone}{0.039}
\resdef{ZhouRMSEmaxFone}{0.081}
\resdef{ZhouBiasMaxFtwo}{5.4}
\resdef{ZhouCovMinFtwo}{75.3}
\resdef{ZhouCovMaxFtwo}{99.3}
\resdef{ZhouRMSEminFtwo}{0.048}
\resdef{ZhouRMSEmaxFtwo}{0.090}
\resdef{LiWuBiasMaxFone}{3.6}
\resdef{LiWuCovMinFone}{84.4}
\resdef{LiWuCovMaxFone}{99.2}
\resdef{LiWuRMSEminFone}{0.045}
\resdef{LiWuRMSEmaxFone}{0.083}
\resdef{LiWuBiasMaxFtwo}{6.5}
\resdef{LiWuCovMinFtwo}{79.3}
\resdef{LiWuCovMaxFtwo}{99.2}
\resdef{LiWuRMSEminFtwo}{0.049}
\resdef{LiWuRMSEmaxFtwo}{0.087}
\resdef{WCRBiasMaxFone}{9.0}
\resdef{WCRCovMinFone}{70.4}
\resdef{WCRCovMaxFone}{95.2}
\resdef{WCRRMSEminFone}{0.064}
\resdef{WCRRMSEmaxFone}{0.105}
\resdef{WCRBiasMaxFtwo}{11.2}
\resdef{WCRCovMinFtwo}{66.4}
\resdef{WCRCovMaxFtwo}{95.2}
\resdef{WCRRMSEminFtwo}{0.065}
\resdef{WCRRMSEmaxFtwo}{0.125}
\resdef{KMWBiasMaxFone}{0.2}
\resdef{KMWCovMinFone}{94.0}
\resdef{KMWCovMaxFone}{94.8}
\resdef{KMWRMSEminFone}{0.067}
\resdef{KMWRMSEmaxFone}{0.079}
\resdef{KMWBiasMaxFtwo}{0.2}
\resdef{KMWCovMinFtwo}{94.6}
\resdef{KMWCovMaxFtwo}{95.4}
\resdef{KMWRMSEminFtwo}{0.071}
\resdef{KMWRMSEmaxFtwo}{0.086}
\resdef{BKMvKMWdTIEEFone}{0.6}
\resdef{BKMvKMWdTIESEEFone}{0.09}
\resdef{BKMvKMWdPowEFone}{4.7}
\resdef{BKMvKMWdPowSEEFone}{0.22}
\resdef{BKMvKMWdTIEEFtwo}{$-$0.2}
\resdef{BKMvKMWdTIESEEFtwo}{0.11}
\resdef{BKMvKMWdPowEFtwo}{2.9}
\resdef{BKMvKMWdPowSEEFtwo}{0.23}
\resdef{BKMvKMWdTIEIFone}{$-$0.1}
\resdef{BKMvKMWdTIESEIFone}{0.04}
\resdef{BKMvKMWdPowIFone}{$-$0.4}
\resdef{BKMvKMWdPowSEIFone}{0.06}
\resdef{BKMvKMWdTIEIFtwo}{$-$0.1}
\resdef{BKMvKMWdTIESEIFtwo}{0.05}
\resdef{BKMvKMWdPowIFtwo}{$-$0.2}
\resdef{BKMvKMWdPowSEIFtwo}{0.10}
\resdef{BKMvZhoudTIEEFone}{0.2}
\resdef{BKMvZhoudTIESEEFone}{0.31}
\resdef{BKMvZhoudPowEFone}{0.4}
\resdef{BKMvZhoudPowSEEFone}{0.46}
\resdef{BKMvZhoudTIEEFtwo}{0.0}
\resdef{BKMvZhoudTIESEEFtwo}{0.31}
\resdef{BKMvZhoudPowEFtwo}{$-$3.0}
\resdef{BKMvZhoudPowSEEFtwo}{0.48}
\resdef{BKMvZhoudTIEIFone}{0.3}
\resdef{BKMvZhoudTIESEIFone}{0.29}
\resdef{BKMvZhoudPowIFone}{$-$3.0}
\resdef{BKMvZhoudPowSEIFone}{0.40}
\resdef{BKMvZhoudTIEIFtwo}{0.1}
\resdef{BKMvZhoudTIESEIFtwo}{0.30}
\resdef{BKMvZhoudPowIFtwo}{$-$6.2}
\resdef{BKMvZhoudPowSEIFtwo}{0.42}
\resdef{BKMvLiWudTIEEFone}{0.3}
\resdef{BKMvLiWudTIESEEFone}{0.29}
\resdef{BKMvLiWudPowEFone}{$-$4.4}
\resdef{BKMvLiWudPowSEEFone}{0.41}
\resdef{BKMvLiWudTIEEFtwo}{$-$0.2}
\resdef{BKMvLiWudTIESEEFtwo}{0.30}
\resdef{BKMvLiWudPowEFtwo}{$-$7.6}
\resdef{BKMvLiWudPowSEEFtwo}{0.44}
\resdef{BKMvLiWudTIEIFone}{0.1}
\resdef{BKMvLiWudTIESEIFone}{0.29}
\resdef{BKMvLiWudPowIFone}{$-$4.2}
\resdef{BKMvLiWudPowSEIFone}{0.39}
\resdef{BKMvLiWudTIEIFtwo}{0.1}
\resdef{BKMvLiWudTIESEIFtwo}{0.30}
\resdef{BKMvLiWudPowIFtwo}{$-$7.5}
\resdef{BKMvLiWudPowSEIFtwo}{0.42}
\resdef{BKMvTOPdTIEEFone}{0.6}
\resdef{BKMvTOPdTIESEEFone}{0.09}
\resdef{BKMvTOPdPowEFone}{0.3}
\resdef{BKMvTOPdPowSEEFone}{0.15}
\resdef{BKMvTOPdTIEEFtwo}{0.1}
\resdef{BKMvTOPdTIESEEFtwo}{0.18}
\resdef{BKMvTOPdPowEFtwo}{$-$3.5}
\resdef{BKMvTOPdPowSEEFtwo}{0.29}
\resdef{BKMvTOPdTIEIFone}{1.3}
\resdef{BKMvTOPdTIESEIFone}{0.11}
\resdef{BKMvTOPdPowIFone}{2.1}
\resdef{BKMvTOPdPowSEIFone}{0.16}
\resdef{BKMvTOPdTIEIFtwo}{$-$0.1}
\resdef{BKMvTOPdTIESEIFtwo}{0.19}
\resdef{BKMvTOPdPowIFtwo}{$-$3.2}
\resdef{BKMvTOPdPowSEIFtwo}{0.28}
\resdef{BKMBoundEFone}{10.3}
\resdef{BKMLamCalEFone}{0.845}
\resdef{BKMGamCalEFone}{1.00}
\resdef{BKMPowCalEFone}{76.9}
\resdef{BKMTIECalEFone}{9.93}
\resdef{BKMYstarEFone}{14}
\resdef{BKMTIEmaxEvalEFone}{10.3}
\resdef{BKMPowExpEvalEFone}{76.6}
\resdef{BKMBoundEFoneRobust}{5.4}
\resdef{BKMLamCalEFoneRobust}{0.915}
\resdef{BKMGamCalEFoneRobust}{1.00}
\resdef{BKMPowCalEFoneRobust}{66.5}
\resdef{BKMTIECalEFoneRobust}{5.41}
\resdef{BKMYstarEFoneRobust}{15}
\resdef{BKMTIEmaxEvalEFoneRobust}{5.6}
\resdef{BKMPowExpEvalEFoneRobust}{66.6}
\resdef{BKMBoundIFone}{10.3}
\resdef{BKMLamCalIFone}{0.845}
\resdef{BKMGamCalIFone}{1.00}
\resdef{BKMPowCalIFone}{77.2}
\resdef{BKMTIECalIFone}{9.89}
\resdef{BKMYstarIFone}{14}
\resdef{BKMTIEmaxEvalIFone}{10.3}
\resdef{BKMPowExpEvalIFone}{77.0}
\resdef{BKMBoundIFoneRobust}{5.4}
\resdef{BKMLamCalIFoneRobust}{0.915}
\resdef{BKMGamCalIFoneRobust}{1.00}
\resdef{BKMPowCalIFoneRobust}{67.0}
\resdef{BKMTIECalIFoneRobust}{5.42}
\resdef{BKMYstarIFoneRobust}{15}
\resdef{BKMTIEmaxEvalIFoneRobust}{5.6}
\resdef{BKMPowExpEvalIFoneRobust}{67.0}
\resdef{ConfigN}{40}
\resdef{ConfigNLow}{30}
\resdef{ConfigNHigh}{60}
\resdef{LiWuTIEmaxDminEN}{55.6}
\resdef{LiWuTIEminDminEN}{1.5}
\resdef{LiWuPowExpDminEN}{78.8}
\resdef{LiWuENzeroDminEN}{30.7}
\resdef{MCSEEighty}{0.40}
\resdef{MCSECalTen}{0.13}
\resdef{NumShapes}{9}
\resdef{NumConfigs}{7}
\resdef{NumScenMain}{201}
\resdef{PriorTIEminEFone}{8.6}
\resdef{PriorTIEmaxEFone}{10.5}
\resdef{PriorPowMinEFone}{72.2}
\resdef{PriorPowMaxEFone}{77.5}
\resdef{PanTIEminEFone}{9.1}
\resdef{PanTIEmaxEFone}{10.4}
\resdef{PanPowExpEFone}{77.2}
\resdef{LiWuSwTIEminEFone}{1.4}
\resdef{LiWuSwTIEmaxEFone}{27.7}
\resdef{PriorTIEminEFtwo}{8.5}
\resdef{PriorTIEmaxEFtwo}{11.1}
\resdef{PriorPowMinEFtwo}{68.8}
\resdef{PriorPowMaxEFtwo}{72.5}
\resdef{PanTIEminEFtwo}{8.6}
\resdef{PanTIEmaxEFtwo}{10.6}
\resdef{PanPowExpEFtwo}{71.8}
\resdef{LiWuSwTIEminEFtwo}{1.5}
\resdef{LiWuSwTIEmaxEFtwo}{39.4}
\resdef{PriorTIEminIFone}{9.1}
\resdef{PriorTIEmaxIFone}{10.4}
\resdef{PriorPowMinIFone}{76.9}
\resdef{PriorPowMaxIFone}{77.3}
\resdef{PanTIEminIFone}{9.3}
\resdef{PanTIEmaxIFone}{10.4}
\resdef{PanPowExpIFone}{77.4}
\resdef{LiWuSwTIEminIFone}{1.4}
\resdef{LiWuSwTIEmaxIFone}{33.0}
\resdef{PriorTIEminIFtwo}{8.5}
\resdef{PriorTIEmaxIFtwo}{11.0}
\resdef{PriorPowMinIFtwo}{71.8}
\resdef{PriorPowMaxIFtwo}{72.5}
\resdef{PanTIEminIFtwo}{8.9}
\resdef{PanTIEmaxIFtwo}{10.7}
\resdef{PanPowExpIFtwo}{72.1}
\resdef{LiWuSwTIEminIFtwo}{1.4}
\resdef{LiWuSwTIEmaxIFtwo}{41.6}
\resdef{AccNStates}{1,080}
\resdef{AccBetaMaxHigh}{0.0205}
\resdef{AccBetaMeanLow}{0.0289}
\resdef{AccBetaMaxLow}{0.0942}
\resdef{AccBetaDiscordN}{6}
\resdef{AccSpaMax}{0.71}
\resdef{AccLnormMax}{0.32}
\resdef{AccLnormDiscord}{3.52}
\resdef{AccMCMax}{0.0047}
\resdef{BKMTIEminEFoneGuThree}{9.2}
\resdef{BKMTIEmaxEFoneGuThree}{10.4}
\resdef{BKMPowExpEFoneGuThree}{77.0}
\resdef{BKMPETzeroEFoneGuThree}{20.9}
\resdef{BKMLamEFoneGuThree}{0.865}
\resdef{BKMGamEFoneGuThree}{1.10}
\resdef{BKMTIEminEFtwoGuThree}{9.1}
\resdef{BKMTIEmaxEFtwoGuThree}{10.8}
\resdef{BKMPowExpEFtwoGuThree}{72.2}
\resdef{BKMPETzeroEFtwoGuThree}{13.1}
\resdef{BKMLamEFtwoGuThree}{0.890}
\resdef{BKMGamEFtwoGuThree}{1.50}
\resdef{BKMTIEminIFoneGuThree}{9.3}
\resdef{BKMTIEmaxIFoneGuThree}{10.4}
\resdef{BKMPowExpIFoneGuThree}{77.4}
\resdef{BKMPETzeroIFoneGuThree}{60.2}
\resdef{BKMLamIFoneGuThree}{0.895}
\resdef{BKMGamIFoneGuThree}{1.20}
\resdef{BKMTIEminIFtwoGuThree}{9.0}
\resdef{BKMTIEmaxIFtwoGuThree}{10.7}
\resdef{BKMPowExpIFtwoGuThree}{72.2}
\resdef{BKMPETzeroIFtwoGuThree}{56.9}
\resdef{BKMLamIFtwoGuThree}{0.890}
\resdef{BKMGamIFtwoGuThree}{1.30}
\resdef{BKMtnTIEminEFoneGuThree}{8.9}
\resdef{BKMtnTIEmaxEFoneGuThree}{10.1}
\resdef{BKMtnPowExpEFoneGuThree}{74.5}
\resdef{BKMtnPETzeroEFoneGuThree}{27.4}
\resdef{BKMtnLamEFoneGuThree}{0.845}
\resdef{BKMtnGamEFoneGuThree}{3.00}
\resdef{BKMtnTIEminEFtwoGuThree}{9.0}
\resdef{BKMtnTIEmaxEFtwoGuThree}{10.3}
\resdef{BKMtnPowExpEFtwoGuThree}{69.8}
\resdef{BKMtnPETzeroEFtwoGuThree}{28.5}
\resdef{BKMtnLamEFtwoGuThree}{0.885}
\resdef{BKMtnGamEFtwoGuThree}{3.00}
\resdef{BKMtnTIEminIFoneGuThree}{9.1}
\resdef{BKMtnTIEmaxIFoneGuThree}{11.0}
\resdef{BKMtnPowExpIFoneGuThree}{68.5}
\resdef{BKMtnPETzeroIFoneGuThree}{83.9}
\resdef{BKMtnLamIFoneGuThree}{0.840}
\resdef{BKMtnGamIFoneGuThree}{1.20}
\resdef{BKMtnTIEminIFtwoGuThree}{9.3}
\resdef{BKMtnTIEmaxIFtwoGuThree}{10.5}
\resdef{BKMtnPowExpIFtwoGuThree}{69.2}
\resdef{BKMtnPETzeroIFtwoGuThree}{80.1}
\resdef{BKMtnLamIFtwoGuThree}{0.850}
\resdef{BKMtnGamIFtwoGuThree}{3.00}
\resdef{ZhouTIEminEFoneGuThree}{6.0}
\resdef{ZhouTIEmaxEFoneGuThree}{22.1}
\resdef{ZhouPowExpEFoneGuThree}{86.3}
\resdef{ZhouPETzeroEFoneGuThree}{30.4}
\resdef{ZhouLamEFoneGuThree}{0.860}
\resdef{ZhouGamEFoneGuThree}{2.85}
\resdef{ZhouTIEminEFtwoGuThree}{2.7}
\resdef{ZhouTIEmaxEFtwoGuThree}{35.2}
\resdef{ZhouPowExpEFtwoGuThree}{82.7}
\resdef{ZhouPETzeroEFtwoGuThree}{28.8}
\resdef{ZhouLamEFtwoGuThree}{0.865}
\resdef{ZhouGamEFtwoGuThree}{3.00}
\resdef{ZhouTIEminIFoneGuThree}{3.0}
\resdef{ZhouTIEmaxIFoneGuThree}{23.8}
\resdef{ZhouPowExpIFoneGuThree}{82.6}
\resdef{ZhouPETzeroIFoneGuThree}{82.8}
\resdef{ZhouLamIFoneGuThree}{0.810}
\resdef{ZhouGamIFoneGuThree}{2.75}
\resdef{ZhouTIEminIFtwoGuThree}{2.2}
\resdef{ZhouTIEmaxIFtwoGuThree}{41.6}
\resdef{ZhouPowExpIFtwoGuThree}{80.7}
\resdef{ZhouPETzeroIFtwoGuThree}{83.7}
\resdef{ZhouLamIFtwoGuThree}{0.830}
\resdef{ZhouGamIFtwoGuThree}{3.00}
\resdef{LiWuTIEminEFoneGuThree}{7.1}
\resdef{LiWuTIEmaxEFoneGuThree}{23.4}
\resdef{LiWuPowExpEFoneGuThree}{86.8}
\resdef{LiWuPETzeroEFoneGuThree}{23.4}
\resdef{LiWuLamEFoneGuThree}{0.895}
\resdef{LiWuGamEFoneGuThree}{2.75}
\resdef{LiWuTIEminEFtwoGuThree}{3.1}
\resdef{LiWuTIEmaxEFtwoGuThree}{34.6}
\resdef{LiWuPowExpEFtwoGuThree}{83.0}
\resdef{LiWuPETzeroEFtwoGuThree}{20.8}
\resdef{LiWuLamEFtwoGuThree}{0.900}
\resdef{LiWuGamEFtwoGuThree}{3.00}
\resdef{LiWuTIEminIFoneGuThree}{3.3}
\resdef{LiWuTIEmaxIFoneGuThree}{22.9}
\resdef{LiWuPowExpIFoneGuThree}{82.9}
\resdef{LiWuPETzeroIFoneGuThree}{82.0}
\resdef{LiWuLamIFoneGuThree}{0.855}
\resdef{LiWuGamIFoneGuThree}{2.45}
\resdef{LiWuTIEminIFtwoGuThree}{2.3}
\resdef{LiWuTIEmaxIFtwoGuThree}{41.4}
\resdef{LiWuPowExpIFtwoGuThree}{81.0}
\resdef{LiWuPETzeroIFtwoGuThree}{83.5}
\resdef{LiWuLamIFtwoGuThree}{0.870}
\resdef{LiWuGamIFtwoGuThree}{2.30}
\resdef{LiWuTIEminDGuThree}{2.9}
\resdef{LiWuTIEmaxDGuThree}{52.3}
\resdef{LiWuPowExpDGuThree}{81.0}
\resdef{LiWuPETzeroDGuThree}{25.4}
\resdef{LiWuLamDGuThree}{0.895}
\resdef{LiWuGamDGuThree}{3.00}
\resdef{WCRTIEminEFoneGuThree}{0.8}
\resdef{WCRTIEmaxEFoneGuThree}{52.5}
\resdef{WCRPowExpEFoneGuThree}{80.1}
\resdef{WCRPETzeroEFoneGuThree}{32.4}
\resdef{WCRLamEFoneGuThree}{0.905}
\resdef{WCRGamEFoneGuThree}{2.25}
\resdef{WCRTIEminEFtwoGuThree}{0.6}
\resdef{WCRTIEmaxEFtwoGuThree}{62.7}
\resdef{WCRPowExpEFtwoGuThree}{78.5}
\resdef{WCRPETzeroEFtwoGuThree}{22.9}
\resdef{WCRLamEFtwoGuThree}{0.910}
\resdef{WCRGamEFtwoGuThree}{3.00}
\resdef{WCRTIEminIFoneGuThree}{0.8}
\resdef{WCRTIEmaxIFoneGuThree}{58.1}
\resdef{WCRPowExpIFoneGuThree}{78.2}
\resdef{WCRPETzeroIFoneGuThree}{83.7}
\resdef{WCRLamIFoneGuThree}{0.880}
\resdef{WCRGamIFoneGuThree}{2.30}
\resdef{WCRTIEminIFtwoGuThree}{0.7}
\resdef{WCRTIEmaxIFtwoGuThree}{66.1}
\resdef{WCRPowExpIFtwoGuThree}{77.1}
\resdef{WCRPETzeroIFtwoGuThree}{83.0}
\resdef{WCRLamIFtwoGuThree}{0.890}
\resdef{WCRGamIFtwoGuThree}{3.00}
\resdef{TOPTIEminEFoneGuThree}{7.7}
\resdef{TOPTIEmaxEFoneGuThree}{10.6}
\resdef{TOPPowExpEFoneGuThree}{77.8}
\resdef{TOPPETzeroEFoneGuThree}{25.0}
\resdef{TOPLamEFoneGuThree}{0.900}
\resdef{TOPGamEFoneGuThree}{1.65}
\resdef{TOPTIEminEFtwoGuThree}{5.8}
\resdef{TOPTIEmaxEFtwoGuThree}{19.4}
\resdef{TOPPowExpEFtwoGuThree}{76.2}
\resdef{TOPPETzeroEFtwoGuThree}{22.8}
\resdef{TOPLamEFtwoGuThree}{0.910}
\resdef{TOPGamEFtwoGuThree}{1.80}
\resdef{TOPTIEminIFoneGuThree}{7.3}
\resdef{TOPTIEmaxIFoneGuThree}{10.3}
\resdef{TOPPowExpIFoneGuThree}{76.5}
\resdef{TOPPETzeroIFoneGuThree}{73.0}
\resdef{TOPLamIFoneGuThree}{0.845}
\resdef{TOPGamIFoneGuThree}{3.00}
\resdef{TOPTIEminIFtwoGuThree}{5.6}
\resdef{TOPTIEmaxIFtwoGuThree}{21.1}
\resdef{TOPPowExpIFtwoGuThree}{75.4}
\resdef{TOPPETzeroIFtwoGuThree}{79.9}
\resdef{TOPLamIFtwoGuThree}{0.890}
\resdef{TOPGamIFtwoGuThree}{1.75}
\resdef{CCTIEminEFoneGuThree}{3.3}
\resdef{CCTIEmaxEFoneGuThree}{9.5}
\resdef{CCPowExpEFoneGuThree}{61.1}
\resdef{CCPETzeroEFoneGuThree}{66.2}
\resdef{CCLamEFoneGuThree}{0.845}
\resdef{CCGamEFoneGuThree}{2.90}
\resdef{CCTIEminEFtwoGuThree}{5.2}
\resdef{CCTIEmaxEFtwoGuThree}{16.0}
\resdef{CCPowExpEFtwoGuThree}{65.2}
\resdef{CCPETzeroEFtwoGuThree}{56.2}
\resdef{CCLamEFtwoGuThree}{0.555}
\resdef{CCGamEFtwoGuThree}{2.95}
\resdef{CCTIEminIFoneGuThree}{3.7}
\resdef{CCTIEmaxIFoneGuThree}{18.5}
\resdef{CCPowExpIFoneGuThree}{62.5}
\resdef{CCPETzeroIFoneGuThree}{87.5}
\resdef{CCLamIFoneGuThree}{0.620}
\resdef{CCGamIFoneGuThree}{2.55}
\resdef{CCTIEminIFtwoGuThree}{4.0}
\resdef{CCTIEmaxIFtwoGuThree}{17.0}
\resdef{CCPowExpIFtwoGuThree}{63.2}
\resdef{CCPETzeroIFtwoGuThree}{81.1}
\resdef{CCLamIFtwoGuThree}{0.515}
\resdef{CCGamIFtwoGuThree}{2.90}
\resdef{KMWTIEminEFoneGuThree}{8.7}
\resdef{KMWTIEmaxEFoneGuThree}{9.8}
\resdef{KMWPowExpEFoneGuThree}{72.5}
\resdef{KMWPETzeroEFoneGuThree}{18.9}
\resdef{KMWLamEFoneGuThree}{0.850}
\resdef{KMWGamEFoneGuThree}{3.00}
\resdef{KMWTIEminEFtwoGuThree}{9.3}
\resdef{KMWTIEmaxEFtwoGuThree}{10.5}
\resdef{KMWPowExpEFtwoGuThree}{68.4}
\resdef{KMWPETzeroEFtwoGuThree}{30.9}
\resdef{KMWLamEFtwoGuThree}{0.880}
\resdef{KMWGamEFtwoGuThree}{0.85}
\resdef{KMWTIEminIFoneGuThree}{9.3}
\resdef{KMWTIEmaxIFoneGuThree}{10.4}
\resdef{KMWPowExpIFoneGuThree}{77.3}
\resdef{KMWPETzeroIFoneGuThree}{60.4}
\resdef{KMWLamIFoneGuThree}{0.900}
\resdef{KMWGamIFoneGuThree}{1.05}
\resdef{KMWTIEminIFtwoGuThree}{9.0}
\resdef{KMWTIEmaxIFtwoGuThree}{10.6}
\resdef{KMWPowExpIFtwoGuThree}{71.9}
\resdef{KMWPETzeroIFtwoGuThree}{27.0}
\resdef{KMWLamIFtwoGuThree}{0.895}
\resdef{KMWGamIFtwoGuThree}{2.95}
\resdef{BKMTIECalEFtwo}{9.90}
\resdef{BKMTIECalIFtwo}{9.98}
\resdef{BKMtnTIECalEFone}{10.00}
\resdef{BKMtnTIECalEFtwo}{9.82}
\resdef{BKMtnTIECalIFone}{9.99}
\resdef{BKMtnTIECalIFtwo}{9.96}
\resdef{ZhouTIECalEFone}{9.99}
\resdef{ZhouTIECalEFtwo}{9.91}
\resdef{ZhouTIECalIFone}{9.91}
\resdef{ZhouTIECalIFtwo}{9.80}
\resdef{LiWuTIECalEFone}{9.74}
\resdef{LiWuTIECalEFtwo}{9.87}
\resdef{LiWuTIECalIFone}{9.89}
\resdef{LiWuTIECalIFtwo}{9.93}
\resdef{LiWuTIECalD}{9.85}
\resdef{WCRTIECalEFone}{9.81}
\resdef{WCRTIECalEFtwo}{9.66}
\resdef{WCRTIECalIFone}{9.95}
\resdef{WCRTIECalIFtwo}{9.97}
\resdef{TOPTIECalEFone}{9.47}
\resdef{TOPTIECalEFtwo}{9.94}
\resdef{TOPTIECalIFone}{8.80}
\resdef{TOPTIECalIFtwo}{9.91}
\resdef{CCTIECalEFone}{4.12}
\resdef{CCTIECalEFtwo}{2.80}
\resdef{CCTIECalIFone}{4.17}
\resdef{CCTIECalIFtwo}{3.54}
\resdef{KMWTIECalEFone}{9.19}
\resdef{KMWTIECalEFtwo}{9.99}
\resdef{KMWTIECalIFone}{10.00}
\resdef{KMWTIECalIFtwo}{9.96}
\resdef{BKMGamEdgePct}{54}
\resdef{BKMNDesigns}{28}
\resdef{BKMLamFloorN}{0}
\resdef{ZhouGamEdgePct}{89}
\resdef{ZhouNDesigns}{28}
\resdef{ZhouLamFloorN}{0}
\resdef{LiWuGamEdgePct}{82}
\resdef{LiWuNDesigns}{28}
\resdef{LiWuLamFloorN}{0}
\resdef{WCRGamEdgePct}{75}
\resdef{WCRNDesigns}{28}
\resdef{WCRLamFloorN}{0}
\resdef{TOPGamEdgePct}{71}
\resdef{TOPNDesigns}{28}
\resdef{TOPLamFloorN}{0}
\resdef{KMWGamEdgePct}{61}
\resdef{KMWNDesigns}{28}
\resdef{KMWLamFloorN}{0}
\resdef{CCGamEdgePct}{86}
\resdef{CCNDesigns}{28}
\resdef{CCLamFloorN}{23}
\resdef{BKMBoundMaxCfg}{13.0}
\resdef{BKMBoundMaxCfgConfig}{2}
\resdef{BKMBoundMaxCfgTiming}{I-F1}
\resdef{BKMBoundOverAlphaN}{9}
\resdef{BKMBoundN}{14}
\resdef{PanPriorMean}{0.83}
\resdef{AccBetaOverPct}{99.5}
\resdef{AccBetaBigN}{201}
\resdef{AccBetaMaxNeff}{5.0}
\resdef{AccBetaMaxLook}{E2}
\resdef{AccNStatesFinal}{360}
\resdef{AccSpaMin}{$-$0.43}
\resdef{AccBetaMaxFone}{0.0016}
\resdef{AccBetaMaxFtwo}{0.0126}
\resdef{AccBetaMaxInterim}{0.1019}
\resdef{AccNeffLeNPct}{100}
\resdef{AccBetaDiscordStopN}{6}
\resdef{AccBetaDiscordInterimN}{6}
\resdef{BKMvKMWdPowCfgMinEFone}{0.8}
\resdef{BKMvKMWdPowCfgMaxEFone}{5.7}
\resdef{BKMvKMWdPowCfgMinEFtwo}{1.8}
\resdef{BKMvKMWdPowCfgMaxEFtwo}{4.7}
\resdef{BKMvKMWdPowCfgMinIFone}{$-$0.6}
\resdef{BKMvKMWdPowCfgMaxIFone}{0.3}
\resdef{BKMvKMWdPowCfgMinIFtwo}{$-$0.2}
\resdef{BKMvKMWdPowCfgMaxIFtwo}{0.9}
\resdef{BKMFinalCutEFone}{0.155}
\resdef{BKMFinalStatYmEFone}{0.157}
\resdef{BKMFinalStatYEFone}{0.089}
\resdef{BKMYstarMinusOneEFone}{13}
\resdef{BKMBinomYmEFone}{17.9}
\resdef{BKMFinalCutIFone}{0.155}
\resdef{BKMFinalStatYmIFone}{0.157}
\resdef{BKMFinalStatYIFone}{0.089}
\resdef{BKMYstarMinusOneIFone}{13}
\resdef{BKMBinomYmIFone}{17.9}
\resdef{BKMGamEdgePctGuThree}{25}
\resdef{ZhouGamEdgePctGuThree}{61}
\resdef{LiWuGamEdgePctGuThree}{29}
\resdef{WCRGamEdgePctGuThree}{57}
\resdef{TOPGamEdgePctGuThree}{36}
\resdef{KMWGamEdgePctGuThree}{14}
\resdef{CCGamEdgePctGuThree}{21}
\resdef{BKMTIEciAboveN}{1}
\resdef{BKMTIEcellsN}{36}
\resdef{BKMCalTenTIEmaxEFoneDropTen}{10.2}
\resdef{BKMCalTenPowEFoneDropTen}{75.0}
\resdef{BKMCalTwentyTIEmaxEFoneDropTen}{9.9}
\resdef{BKMCalTwentyPowEFoneDropTen}{74.3}
\resdef{BKMCalTenTIEmaxEFoneDropTwenty}{10.5}
\resdef{BKMCalTenPowEFoneDropTwenty}{73.7}
\resdef{BKMCalTwentyTIEmaxEFoneDropTwenty}{10.4}
\resdef{BKMCalTwentyPowEFoneDropTwenty}{73.0}
\resdef{BKMCalTenTIEmaxIFoneDropTen}{10.5}
\resdef{BKMCalTenPowIFoneDropTen}{75.6}
\resdef{BKMCalTwentyTIEmaxIFoneDropTen}{10.0}
\resdef{BKMCalTwentyPowIFoneDropTen}{75.1}
\resdef{BKMCalTenTIEmaxIFoneDropTwenty}{10.9}
\resdef{BKMCalTenPowIFoneDropTwenty}{74.5}
\resdef{BKMCalTwentyTIEmaxIFoneDropTwenty}{10.2}
\resdef{BKMCalTwentyPowIFoneDropTwenty}{73.9}
\resdef{BKMCalTenTIEmaxEFtwoDropTen}{10.9}
\resdef{BKMCalTenPowEFtwoDropTen}{70.4}
\resdef{BKMCalTwentyTIEmaxEFtwoDropTen}{10.8}
\resdef{BKMCalTwentyPowEFtwoDropTen}{69.7}
\resdef{BKMCalTenTIEmaxEFtwoDropTwenty}{10.7}
\resdef{BKMCalTenPowEFtwoDropTwenty}{67.9}
\resdef{BKMCalTwentyTIEmaxEFtwoDropTwenty}{10.6}
\resdef{BKMCalTwentyPowEFtwoDropTwenty}{67.4}
\resdef{BKMCalTenTIEmaxEFoneNoDrop}{10.2}
\resdef{BKMCalTenPowEFoneNoDrop}{76.6}
\resdef{BKMCalTwentyTIEmaxEFoneNoDrop}{10.1}
\resdef{BKMCalTwentyPowEFoneNoDrop}{76.0}
\resdef{BKMCalTenTIEmaxIFoneNoDrop}{10.0}
\resdef{BKMCalTenPowIFoneNoDrop}{75.9}
\resdef{BKMCalTwentyTIEmaxIFoneNoDrop}{10.2}
\resdef{BKMCalTwentyPowIFoneNoDrop}{76.6}
\resdef{BKMCalTenTIEmaxEFtwoNoDrop}{10.8}
\resdef{BKMCalTenPowEFtwoNoDrop}{71.7}
\resdef{BKMCalTwentyTIEmaxEFtwoNoDrop}{10.7}
\resdef{BKMCalTwentyPowEFtwoNoDrop}{71.2}
\resdef{BKMCalTenLamEFone}{0.880}
\resdef{BKMCalTenGamEFone}{1.00}
\resdef{BKMCalTwentyLamEFone}{0.880}
\resdef{BKMCalTwentyGamEFone}{0.90}
\resdef{BKMCalTenLamIFone}{0.875}
\resdef{BKMCalTenGamIFone}{0.85}
\resdef{BKMCalTwentyLamIFone}{0.885}
\resdef{BKMCalTwentyGamIFone}{1.00}
\resdef{BKMCalTenLamEFtwo}{0.885}
\resdef{BKMCalTenGamEFtwo}{1.00}
\resdef{BKMCalTwentyLamEFtwo}{0.885}
\resdef{BKMCalTwentyGamEFtwo}{0.90}
\resdef{BKMMidTIEmaxEFoneNoDrop}{10.3}
\resdef{BKMMidPowEFoneNoDrop}{76.6}
\resdef{BKMMidTIEmaxEFoneDropTen}{10.5}
\resdef{BKMMidPowEFoneDropTen}{75.6}
\resdef{BKMMidTIEmaxEFoneDropTwenty}{10.8}
\resdef{BKMMidPowEFoneDropTwenty}{74.1}
\resdef{BKMMidRobustTIEmaxEFoneNoDrop}{5.6}
\resdef{BKMMidRobustPowEFoneNoDrop}{66.6}
\resdef{BKMMidRobustTIEmaxEFoneDropTen}{5.9}
\resdef{BKMMidRobustPowEFoneDropTen}{65.7}
\resdef{BKMMidRobustTIEmaxEFoneDropTwenty}{5.9}
\resdef{BKMMidRobustPowEFoneDropTwenty}{63.2}
\resdef{BKMMidCutEFone}{0.123}
\resdef{BKMFinalOnlyTIEmaxEFoneNoDrop}{10.8}
\resdef{BKMFinalOnlyTIEmaxEFtwoNoDrop}{11.3}
\resdef{BKMFinalOnlyTIEmaxEFoneDropTen}{13.7}
\resdef{BKMFinalOnlyTIEmaxEFtwoDropTen}{11.3}
\resdef{BKMFinalOnlyTIEmaxEFoneDropTwenty}{14.1}
\resdef{BKMFinalOnlyTIEmaxEFtwoDropTwenty}{11.2}
\resdef{BKMIntTIEmaxEFoneTwenty}{2.0}
\resdef{BKMIntTIEmaxEFoneFifteen}{0.2}
\resdef{BKMIntTIEmaxEFoneTwentyDrop}{3.5}
\resdef{BKMIntTIEmaxEFoneFifteenDrop}{0.5}
\resdef{BKMIntTIEmaxEFtwoTwenty}{2.4}
\resdef{BKMIntTIEmaxEFtwoFifteen}{0.2}
\resdef{BKMIntTIEmaxEFtwoTwentyDrop}{2.9}
\resdef{BKMIntTIEmaxEFtwoFifteenDrop}{0.5}
\resdef{BKMIntTIEmaxIFoneTwenty}{2.0}
\resdef{BKMIntTIEmaxIFoneFifteen}{0.2}
\resdef{BKMIntTIEmaxIFoneTwentyDrop}{3.5}
\resdef{BKMIntTIEmaxIFoneFifteenDrop}{0.4}
\resdef{BKMIntTIEmaxIFtwoTwenty}{2.4}
\resdef{BKMIntTIEmaxIFtwoFifteen}{0.2}
\resdef{BKMIntTIEmaxIFtwoTwentyDrop}{3.0}
\resdef{BKMIntTIEmaxIFtwoFifteenDrop}{0.5}
\resdef{BKMIntTIEmaxAll}{2.4}
\resdef{BKMIntTIEmaxAllDrop}{3.5}
\resdef{InteriorNScen}{36}
\resdef{InteriorNSim}{10,000}
\resdef{IfBKMPowEFone}{76.6}
\resdef{IfBKMPETzeroEFone}{23.5}
\resdef{IfBKMENzeroEFone}{36.3}
\resdef{IfBKMDurzeroEFone}{13.7}
\resdef{IfBKMTIEmaxEFone}{10.3}
\resdef{IfBKMikPowEFone}{71.5}
\resdef{IfBKMikPETzeroEFone}{33.8}
\resdef{IfBKMikENzeroEFone}{33.9}
\resdef{IfBKMikDurzeroEFone}{12.4}
\resdef{IfBKMikTIEmaxEFone}{9.6}
\resdef{IfKMWPowEFone}{72.0}
\resdef{IfKMWPETzeroEFone}{27.9}
\resdef{IfKMWENzeroEFone}{34.9}
\resdef{IfKMWDurzeroEFone}{13.0}
\resdef{IfKMWTIEmaxEFone}{9.7}
\resdef{IfKMWibPowEFone}{72.0}
\resdef{IfKMWibPETzeroEFone}{27.1}
\resdef{IfKMWibENzeroEFone}{35.0}
\resdef{IfKMWibDurzeroEFone}{13.1}
\resdef{IfKMWibTIEmaxEFone}{9.7}
\resdef{IfBKMPowEFtwo}{71.2}
\resdef{IfBKMPETzeroEFtwo}{28.0}
\resdef{IfBKMENzeroEFtwo}{35.6}
\resdef{IfBKMDurzeroEFtwo}{11.0}
\resdef{IfBKMTIEmaxEFtwo}{10.7}
\resdef{IfBKMikPowEFtwo}{68.4}
\resdef{IfBKMikPETzeroEFtwo}{34.6}
\resdef{IfBKMikENzeroEFtwo}{33.8}
\resdef{IfBKMikDurzeroEFtwo}{10.4}
\resdef{IfBKMikTIEmaxEFtwo}{10.7}
\resdef{IfKMWPowEFtwo}{68.4}
\resdef{IfKMWPETzeroEFtwo}{30.9}
\resdef{IfKMWENzeroEFtwo}{34.5}
\resdef{IfKMWDurzeroEFtwo}{10.7}
\resdef{IfKMWTIEmaxEFtwo}{10.5}
\resdef{IfKMWibPowEFtwo}{68.3}
\resdef{IfKMWibPETzeroEFtwo}{31.1}
\resdef{IfKMWibENzeroEFtwo}{34.5}
\resdef{IfKMWibDurzeroEFtwo}{10.7}
\resdef{IfKMWibTIEmaxEFtwo}{10.5}
\resdef{IfBKMPowIFone}{77.0}
\resdef{IfBKMPETzeroIFone}{61.7}
\resdef{IfBKMENzeroIFone}{37.1}
\resdef{IfBKMDurzeroIFone}{11.9}
\resdef{IfBKMTIEmaxIFone}{10.3}
\resdef{IfBKMikPowIFone}{77.1}
\resdef{IfBKMikPETzeroIFone}{61.8}
\resdef{IfBKMikENzeroIFone}{37.1}
\resdef{IfBKMikDurzeroIFone}{11.8}
\resdef{IfBKMikTIEmaxIFone}{10.3}
\resdef{IfKMWPowIFone}{77.4}
\resdef{IfKMWPETzeroIFone}{59.7}
\resdef{IfKMWENzeroIFone}{37.4}
\resdef{IfKMWDurzeroIFone}{12.1}
\resdef{IfKMWTIEmaxIFone}{10.4}
\resdef{IfKMWibPowIFone}{77.3}
\resdef{IfKMWibPETzeroIFone}{59.5}
\resdef{IfKMWibENzeroIFone}{37.5}
\resdef{IfKMWibDurzeroIFone}{12.1}
\resdef{IfKMWibTIEmaxIFone}{10.5}
\resdef{IfBKMPowIFtwo}{71.7}
\resdef{IfBKMPETzeroIFtwo}{68.3}
\resdef{IfBKMENzeroIFtwo}{36.4}
\resdef{IfBKMDurzeroIFtwo}{10.3}
\resdef{IfBKMTIEmaxIFtwo}{10.6}
\resdef{IfBKMikPowIFtwo}{71.8}
\resdef{IfBKMikPETzeroIFtwo}{68.4}
\resdef{IfBKMikENzeroIFtwo}{36.3}
\resdef{IfBKMikDurzeroIFtwo}{10.3}
\resdef{IfBKMikTIEmaxIFtwo}{10.6}
\resdef{IfKMWPowIFtwo}{71.9}
\resdef{IfKMWPETzeroIFtwo}{65.2}
\resdef{IfKMWENzeroIFtwo}{36.8}
\resdef{IfKMWDurzeroIFtwo}{10.5}
\resdef{IfKMWTIEmaxIFtwo}{10.5}
\resdef{IfKMWibPowIFtwo}{71.9}
\resdef{IfKMWibPETzeroIFtwo}{65.4}
\resdef{IfKMWibENzeroIFtwo}{36.9}
\resdef{IfKMWibDurzeroIFtwo}{10.5}
\resdef{IfKMWibTIEmaxIFtwo}{10.5}
\resdef{IfBKMvKMWibdPowEFone}{4.7}
\resdef{IfBKMvKMWibdPowSEEFone}{0.22}
\resdef{IfBKMvKMWibdPowCfgMinEFone}{1.2}
\resdef{IfBKMvKMWibdPowCfgMaxEFone}{5.7}
\resdef{IfBKMvKMWibNCfgEFone}{7}
\resdef{IfBKMvKMWdPowEFone}{4.7}
\resdef{IfBKMvKMWdPowSEEFone}{0.22}
\resdef{IfBKMvKMWdPowCfgMinEFone}{0.8}
\resdef{IfBKMvKMWdPowCfgMaxEFone}{5.7}
\resdef{IfBKMvKMWNCfgEFone}{7}
\resdef{IfBKMvBKMikdPowEFone}{5.1}
\resdef{IfBKMvBKMikdPowSEEFone}{0.22}
\resdef{IfBKMvBKMikdPowCfgMinEFone}{0.0}
\resdef{IfBKMvBKMikdPowCfgMaxEFone}{6.2}
\resdef{IfBKMvBKMikNCfgEFone}{7}
\resdef{IfBKMvKMWibdPowEFtwo}{2.9}
\resdef{IfBKMvKMWibdPowSEEFtwo}{0.23}
\resdef{IfBKMvKMWibdPowCfgMinEFtwo}{1.8}
\resdef{IfBKMvKMWibdPowCfgMaxEFtwo}{4.5}
\resdef{IfBKMvKMWibNCfgEFtwo}{7}
\resdef{IfBKMvKMWdPowEFtwo}{2.9}
\resdef{IfBKMvKMWdPowSEEFtwo}{0.23}
\resdef{IfBKMvKMWdPowCfgMinEFtwo}{1.8}
\resdef{IfBKMvKMWdPowCfgMaxEFtwo}{4.7}
\resdef{IfBKMvKMWNCfgEFtwo}{7}
\resdef{IfBKMvBKMikdPowEFtwo}{2.8}
\resdef{IfBKMvBKMikdPowSEEFtwo}{0.24}
\resdef{IfBKMvBKMikdPowCfgMinEFtwo}{1.9}
\resdef{IfBKMvBKMikdPowCfgMaxEFtwo}{4.4}
\resdef{IfBKMvBKMikNCfgEFtwo}{7}
\resdef{IfBKMvKMWibdPowIFone}{$-$0.4}
\resdef{IfBKMvKMWibdPowSEIFone}{0.06}
\resdef{IfBKMvKMWibdPowCfgMinIFone}{$-$0.5}
\resdef{IfBKMvKMWibdPowCfgMaxIFone}{0.3}
\resdef{IfBKMvKMWibNCfgIFone}{7}
\resdef{IfBKMvKMWdPowIFone}{$-$0.4}
\resdef{IfBKMvKMWdPowSEIFone}{0.06}
\resdef{IfBKMvKMWdPowCfgMinIFone}{$-$0.6}
\resdef{IfBKMvKMWdPowCfgMaxIFone}{0.3}
\resdef{IfBKMvKMWNCfgIFone}{7}
\resdef{IfBKMvBKMikdPowIFone}{$-$0.2}
\resdef{IfBKMvBKMikdPowSEIFone}{0.05}
\resdef{IfBKMvBKMikdPowCfgMinIFone}{$-$0.2}
\resdef{IfBKMvBKMikdPowCfgMaxIFone}{0.2}
\resdef{IfBKMvBKMikNCfgIFone}{7}
\resdef{IfBKMvKMWibdPowIFtwo}{$-$0.2}
\resdef{IfBKMvKMWibdPowSEIFtwo}{0.09}
\resdef{IfBKMvKMWibdPowCfgMinIFtwo}{$-$0.2}
\resdef{IfBKMvKMWibdPowCfgMaxIFtwo}{1.3}
\resdef{IfBKMvKMWibNCfgIFtwo}{7}
\resdef{IfBKMvKMWdPowIFtwo}{$-$0.2}
\resdef{IfBKMvKMWdPowSEIFtwo}{0.10}
\resdef{IfBKMvKMWdPowCfgMinIFtwo}{$-$0.2}
\resdef{IfBKMvKMWdPowCfgMaxIFtwo}{0.9}
\resdef{IfBKMvKMWNCfgIFtwo}{7}
\resdef{IfBKMvBKMikdPowIFtwo}{$-$0.1}
\resdef{IfBKMvBKMikdPowSEIFtwo}{0.05}
\resdef{IfBKMvBKMikdPowCfgMinIFtwo}{$-$1.2}
\resdef{IfBKMvBKMikdPowCfgMaxIFtwo}{0.1}
\resdef{IfBKMvBKMikNCfgIFtwo}{7}
\resdef{WaitLam}{0.845}
\resdef{WaitGam}{1.00}
\resdef{WaitTIEmin}{9.0}
\resdef{WaitTIEmax}{10.1}
\resdef{WaitPow}{76.5}
\resdef{WaitPETzero}{56.9}
\resdef{WaitENzero}{27.8}
\resdef{WaitDurzero}{18.3}
\resdef{WaitENone}{38.0}
\resdef{WaitDurone}{25.7}
\resdef{WaitDurMaxone}{25.8}
\resdef{WaitDurMinone}{25.5}
\resdef{WaitNCal}{50,000}
\resdef{WaitNSim}{10,000}
\resdef{BKMENoneEFone}{39.2}
\resdef{BKMDuroneEFone}{15.5}
\resdef{BKMENoneEFtwo}{39.0}
\resdef{BKMDuroneEFtwo}{12.6}
\resdef{BKMENoneIFone}{39.6}
\resdef{BKMDuroneIFone}{15.4}
\resdef{BKMENoneIFtwo}{39.4}
\resdef{BKMDuroneIFtwo}{12.6}
\resdef{BKMRobustPETzeroEFone}{25.2}
\resdef{BKMRobustENzeroEFone}{36.1}
\resdef{BKMRobustDurzeroEFone}{13.5}
\resdef{BKMRobustPETzeroIFone}{65.8}
\resdef{BKMRobustENzeroIFone}{36.9}
\resdef{BKMRobustDurzeroIFone}{11.6}
\resdef{TimCalOneEFone}{3.2}
\resdef{TimCalTwoEFone}{6.5}
\resdef{TimNOneEFone}{13.0}
\resdef{TimNTwoEFone}{26.0}
\resdef{TimNeffZeroOneEFone}{4.2}
\resdef{TimStopAfterAccEFone}{0.0}
\resdef{TimSavedEFone}{15.5}
\resdef{TimPerformedTwoEFone}{97.2}
\resdef{TimAvailableTwoEFone}{100.0}
\resdef{TimStopAfterAccTwoEFone}{0.0}
\resdef{TimStopOneEFone}{2.8}
\resdef{TimCalOneEFtwo}{3.2}
\resdef{TimCalTwoEFtwo}{6.5}
\resdef{TimNOneEFtwo}{13.0}
\resdef{TimNTwoEFtwo}{26.0}
\resdef{TimNeffZeroOneEFtwo}{4.2}
\resdef{TimStopAfterAccEFtwo}{0.0}
\resdef{TimSavedEFtwo}{15.9}
\resdef{TimPerformedTwoEFtwo}{96.0}
\resdef{TimAvailableTwoEFtwo}{100.0}
\resdef{TimStopAfterAccTwoEFtwo}{0.0}
\resdef{TimStopOneEFtwo}{4.0}
\resdef{TimCalOneIFone}{7.5}
\resdef{TimCalTwoIFone}{10.5}
\resdef{TimNOneIFone}{29.9}
\resdef{TimNTwoIFone}{39.1}
\resdef{TimNeffZeroOneIFone}{0.0}
\resdef{TimStopAfterAccIFone}{41.8}
\resdef{TimSavedIFone}{4.6}
\resdef{TimPerformedTwoIFone}{69.7}
\resdef{TimAvailableTwoIFone}{100.0}
\resdef{TimStopAfterAccTwoIFone}{74.6}
\resdef{TimStopOneIFone}{30.3}
\resdef{TimCalOneIFtwo}{7.5}
\resdef{TimCalTwoIFtwo}{10.5}
\resdef{TimNOneIFtwo}{29.9}
\resdef{TimNTwoIFtwo}{39.0}
\resdef{TimNeffZeroOneIFtwo}{0.0}
\resdef{TimStopAfterAccIFtwo}{36.3}
\resdef{TimSavedIFtwo}{5.2}
\resdef{TimPerformedTwoIFtwo}{61.1}
\resdef{TimAvailableTwoIFtwo}{97.2}
\resdef{TimStopAfterAccTwoIFtwo}{73.1}
\resdef{TimStopOneIFtwo}{38.2}
\resdef{TimNeffZeroOneEFoneMin}{0.2}
\resdef{TimNeffZeroOneEFoneMax}{28.9}
\resdef{TimNeffZeroOneEFoneMaxShape}{Weibull 2}
\resdef{TimSameTimeMax}{0.0}
\resdef{NeffAnyNegMin}{66.3}
\resdef{NeffAnyNegMax}{99.8}
\resdef{NeffWeeksNegMin}{2.9}
\resdef{NeffWeeksNegMax}{14.3}
\resdef{NeffDecreaseMin}{100.0}
\resdef{NeffFallBackMin}{9.7}
\resdef{NeffFallBackMax}{15.6}
\resdef{NeffMaxDropMax}{2.2}
\resdef{NeffEoneZeroExp}{4.1}
\resdef{NeffEoneZeroMax}{43.0}
\resdef{NeffSameWeekMax}{0.1}
\resdef{NeffNSim}{2,000}
\resdef{IntFoneCovNull}{93.0}
\resdef{IntFoneCovAlt}{94.6}
\resdef{IntFoneMissHighNull}{4.3}
\resdef{IntFoneMissLowNull}{2.6}
\resdef{IntFtwoBetaCovMin}{93.2}
\resdef{IntFtwoBetaCovMax}{95.3}
\resdef{IntFtwoExactCovMin}{93.4}
\resdef{IntFtwoExactCovMax}{95.3}
\resdef{IntFtwoMaxAbsDiff}{0.2}
\resdef{IntNSim}{2,000}
\resdef{IntM}{20,000}
\resdef{IntPairDiffMax}{0.25}
\resdef{IntPairSEMax}{0.18}
\resdef{IntDiscordMax}{13}
\resdef{IntDiscordTotal}{67}
\resdef{IntNTotal}{18,000}
\resdef{PathDifferMax}{4.2}
\resdef{PathDifferMeanNull}{1.6}
\resdef{PathDifferMeanAlt}{0.5}
\resdef{PathNSim}{500}
\resdef{PathPRNdiffMax}{0.4}
\resdef{PathPETdiffMax}{3.0}
\resdef{PathPRNdiffMaxSE}{0.28}
\resdef{PathPETdiffMaxSE}{0.76}
\resdef{PathPETdiffMaxShape}{Weibull 0.5}
\resdef{PathPETdiffMaxTiming}{E-F2}
\resdef{PathPETdiffMaxHyp}{$H_0$}
\resdef{PathPETdiffExpMax}{2.0}
\resdef{PathPRNdiffMaxN}{2}
\resdef{PathDifferMaxN}{21}
\resdef{PathDifferMaxSE}{0.90}
\resdef{PathPRNBetaOnly}{15}
\resdef{PathPRNExactOnly}{33}
\resdef{PathPETBetaOnly}{239}
\resdef{PathPETExactOnly}{0}
\resdef{PathUnresolvedN}{119}
\resdef{PathUnresolvedDifferN}{45}
\resdef{PathTrialTimings}{36,000}
\resdef{PathMzero}{20,000}
\resdef{PathMone}{200,000}
\resdef{PathMtwo}{2,000,000}
\resdef{PathLookStates}{90,000}
\resdef{PathLookDiscord}{405}
\resdef{PathLookDiscordCons}{389}
\resdef{PathLookNear}{6,610}
\resdef{PathLookRefOne}{2,452}
\resdef{PathLookRefTwo}{736}
\resdef{PathLookUnres}{124}
\resdef{PathLookDiscordUnres}{44}
\resdef{ExAtEntryEone}{1}
\resdef{ExAtEntryEtwo}{1}
\resdef{ExCalEone}{3.8}
\resdef{ExNEone}{13}
\resdef{ExEventsEone}{4}
\resdef{ExFollowedEone}{0}
\resdef{ExCensEone}{8}
\resdef{ExKEone}{8}
\resdef{ExMeanEone}{0.343}
\resdef{ExNeffEone}{1.25}
\resdef{ExTEone}{0.031}
\resdef{ExPEone}{0.449}
\resdef{ExCutEone}{0.974}
\resdef{ExCutRobustEone}{0.972}
\resdef{ExCalEtwo}{6.6}
\resdef{ExNEtwo}{26}
\resdef{ExEventsEtwo}{12}
\resdef{ExFollowedEtwo}{2}
\resdef{ExCensEtwo}{11}
\resdef{ExKEtwo}{11}
\resdef{ExMeanEtwo}{0.286}
\resdef{ExNeffEtwo}{12.69}
\resdef{ExTEtwo}{0.317}
\resdef{ExPEtwo}{0.415}
\resdef{ExCutEtwo}{0.732}
\resdef{ExCutRobustEtwo}{0.710}
\resdef{ExCalFone}{14.4}
\resdef{ExNFone}{40}
\resdef{ExEventsFone}{30}
\resdef{ExFollowedFone}{10}
\resdef{ExCensFone}{0}
\resdef{ExKFone}{0}
\resdef{ExMeanFone}{0.250}
\resdef{ExNeffFone}{40.00}
\resdef{ExTFone}{1.000}
\resdef{ExPFone}{0.524}
\resdef{ExCutFone}{0.155}
\resdef{ExCutRobustFone}{0.085}
\resdef{PEAccDefaultMax}{0.016}
\resdef{PEAccDefaultTol}{0.02}
\resdef{PEAccMomentMax}{0.053}
\resdef{PEAccDiffuseMax}{0.48}
\resdef{PEAccDiffuseExposedMax}{0.003}
\resdef{PEAccConstructedSP}{0.000}
\resdef{PEAccConstructedMC}{0.486}
\resdef{PEAccNStates}{36}
\resdef{PEAccM}{1,000,000}
\resdef{PEtwoTIEminEFone}{2.4}
\resdef{PEtwoTIEmaxEFone}{17.2}
\resdef{PEtwoPowMinEFone}{48.9}
\resdef{PEtwoPowMaxEFone}{83.8}
\resdef{PEtwoPowExpEFone}{72.6}
\resdef{PEtwoTIEminShapeEFone}{Weibull 0.5}
\resdef{PEtwoTIEmaxShapeEFone}{Weibull 2}
\resdef{PEfourTIEminEFone}{4.8}
\resdef{PEfourTIEmaxEFone}{13.1}
\resdef{PEfourPowMinEFone}{60.5}
\resdef{PEfourPowMaxEFone}{78.2}
\resdef{PEfourPowExpEFone}{72.6}
\resdef{PEfourTIEminShapeEFone}{Weibull 0.5}
\resdef{PEfourTIEmaxShapeEFone}{Weibull 2}
\resdef{PEeightTIEminEFone}{6.5}
\resdef{PEeightTIEmaxEFone}{12.6}
\resdef{PEeightPowMinEFone}{65.9}
\resdef{PEeightPowMaxEFone}{77.4}
\resdef{PEeightPowExpEFone}{72.6}
\resdef{PEeightTIEminShapeEFone}{Weibull 0.5}
\resdef{PEeightTIEmaxShapeEFone}{Weibull 2}
\resdef{PEfourDTIEminEFone}{5.8}
\resdef{PEfourDTIEmaxEFone}{11.3}
\resdef{PEfourDPowMinEFone}{65.1}
\resdef{PEfourDPowMaxEFone}{72.8}
\resdef{PEfourDPowExpEFone}{70.7}
\resdef{PEfourDTIEminShapeEFone}{Weibull 0.5}
\resdef{PEfourDTIEmaxShapeEFone}{Weibull 2}
\resdef{PEfourIkTIEminEFone}{4.9}
\resdef{PEfourIkTIEmaxEFone}{12.1}
\resdef{PEfourIkPowMinEFone}{68.4}
\resdef{PEfourIkPowMaxEFone}{81.6}
\resdef{PEfourIkPowExpEFone}{78.0}
\resdef{PEfourIkTIEminShapeEFone}{Weibull 0.5}
\resdef{PEfourIkTIEmaxShapeEFone}{Weibull 2}
\resdef{PEtwoTIEminEFtwo}{2.2}
\resdef{PEtwoTIEmaxEFtwo}{19.1}
\resdef{PEtwoPowMinEFtwo}{46.4}
\resdef{PEtwoPowMaxEFtwo}{82.3}
\resdef{PEtwoPowExpEFtwo}{70.1}
\resdef{PEtwoTIEminShapeEFtwo}{Weibull 0.5}
\resdef{PEtwoTIEmaxShapeEFtwo}{Weibull 2}
\resdef{PEfourTIEminEFtwo}{4.5}
\resdef{PEfourTIEmaxEFtwo}{13.4}
\resdef{PEfourPowMinEFtwo}{56.6}
\resdef{PEfourPowMaxEFtwo}{74.1}
\resdef{PEfourPowExpEFtwo}{68.9}
\resdef{PEfourTIEminShapeEFtwo}{Weibull 0.5}
\resdef{PEfourTIEmaxShapeEFtwo}{Weibull 2}
\resdef{PEeightTIEminEFtwo}{5.8}
\resdef{PEeightTIEmaxEFtwo}{12.2}
\resdef{PEeightPowMinEFtwo}{61.5}
\resdef{PEeightPowMaxEFtwo}{71.7}
\resdef{PEeightPowExpEFtwo}{68.4}
\resdef{PEeightTIEminShapeEFtwo}{Weibull 0.5}
\resdef{PEeightTIEmaxShapeEFtwo}{Weibull 2}
\resdef{PEfourDTIEminEFtwo}{5.5}
\resdef{PEfourDTIEmaxEFtwo}{11.3}
\resdef{PEfourDPowMinEFtwo}{61.6}
\resdef{PEfourDPowMaxEFtwo}{69.6}
\resdef{PEfourDPowExpEFtwo}{67.0}
\resdef{PEfourDTIEminShapeEFtwo}{Weibull 0.5}
\resdef{PEfourDTIEmaxShapeEFtwo}{Weibull 1.5}
\resdef{PEfourIkTIEminEFtwo}{4.7}
\resdef{PEfourIkTIEmaxEFtwo}{12.7}
\resdef{PEfourIkPowMinEFtwo}{64.4}
\resdef{PEfourIkPowMaxEFtwo}{77.0}
\resdef{PEfourIkPowExpEFtwo}{73.2}
\resdef{PEfourIkTIEminShapeEFtwo}{Weibull 0.5}
\resdef{PEfourIkTIEmaxShapeEFtwo}{Weibull 1.5}
\resdef{PEtwoTIEminIFone}{3.0}
\resdef{PEtwoTIEmaxIFone}{17.6}
\resdef{PEtwoPowMinIFone}{52.9}
\resdef{PEtwoPowMaxIFone}{82.4}
\resdef{PEtwoPowExpIFone}{72.0}
\resdef{PEtwoTIEminShapeIFone}{Weibull 0.5}
\resdef{PEtwoTIEmaxShapeIFone}{Weibull 2}
\resdef{PEfourTIEminIFone}{5.3}
\resdef{PEfourTIEmaxIFone}{11.5}
\resdef{PEfourPowMinIFone}{62.2}
\resdef{PEfourPowMaxIFone}{73.4}
\resdef{PEfourPowExpIFone}{71.0}
\resdef{PEfourTIEminShapeIFone}{Weibull 0.5}
\resdef{PEfourTIEmaxShapeIFone}{Weibull 2}
\resdef{PEeightTIEminIFone}{6.3}
\resdef{PEeightTIEmaxIFone}{10.4}
\resdef{PEeightPowMinIFone}{65.8}
\resdef{PEeightPowMaxIFone}{70.8}
\resdef{PEeightPowExpIFone}{70.2}
\resdef{PEeightTIEminShapeIFone}{Weibull 0.5}
\resdef{PEeightTIEmaxShapeIFone}{Weibull 1.5}
\resdef{PEfourDTIEminIFone}{6.0}
\resdef{PEfourDTIEmaxIFone}{11.1}
\resdef{PEfourDPowMinIFone}{64.8}
\resdef{PEfourDPowMaxIFone}{73.0}
\resdef{PEfourDPowExpIFone}{69.8}
\resdef{PEfourDTIEminShapeIFone}{Weibull 0.5}
\resdef{PEfourDTIEmaxShapeIFone}{Early high}
\resdef{PEfourIkTIEminIFone}{4.8}
\resdef{PEfourIkTIEmaxIFone}{11.8}
\resdef{PEfourIkPowMinIFone}{68.2}
\resdef{PEfourIkPowMaxIFone}{80.9}
\resdef{PEfourIkPowExpIFone}{77.5}
\resdef{PEfourIkTIEminShapeIFone}{Weibull 0.5}
\resdef{PEfourIkTIEmaxShapeIFone}{Weibull 2}
\resdef{PEtwoTIEminIFtwo}{2.9}
\resdef{PEtwoTIEmaxIFtwo}{18.9}
\resdef{PEtwoPowMinIFtwo}{51.8}
\resdef{PEtwoPowMaxIFtwo}{82.0}
\resdef{PEtwoPowExpIFtwo}{70.9}
\resdef{PEtwoTIEminShapeIFtwo}{Weibull 0.5}
\resdef{PEtwoTIEmaxShapeIFtwo}{Weibull 2}
\resdef{PEfourTIEminIFtwo}{5.0}
\resdef{PEfourTIEmaxIFtwo}{12.8}
\resdef{PEfourPowMinIFtwo}{60.6}
\resdef{PEfourPowMaxIFtwo}{72.5}
\resdef{PEfourPowExpIFtwo}{69.4}
\resdef{PEfourTIEminShapeIFtwo}{Weibull 0.5}
\resdef{PEfourTIEmaxShapeIFtwo}{Weibull 2}
\resdef{PEeightTIEminIFtwo}{6.6}
\resdef{PEeightTIEmaxIFtwo}{11.5}
\resdef{PEeightPowMinIFtwo}{64.9}
\resdef{PEeightPowMaxIFtwo}{70.3}
\resdef{PEeightPowExpIFtwo}{69.0}
\resdef{PEeightTIEminShapeIFtwo}{Weibull 0.5}
\resdef{PEeightTIEmaxShapeIFtwo}{Weibull 2}
\resdef{PEfourDTIEminIFtwo}{6.0}
\resdef{PEfourDTIEmaxIFtwo}{11.3}
\resdef{PEfourDPowMinIFtwo}{62.9}
\resdef{PEfourDPowMaxIFtwo}{71.5}
\resdef{PEfourDPowExpIFtwo}{68.0}
\resdef{PEfourDTIEminShapeIFtwo}{Weibull 0.5}
\resdef{PEfourDTIEmaxShapeIFtwo}{Weibull 1.5}
\resdef{PEfourIkTIEminIFtwo}{4.7}
\resdef{PEfourIkTIEmaxIFtwo}{12.5}
\resdef{PEfourIkPowMinIFtwo}{64.9}
\resdef{PEfourIkPowMaxIFtwo}{76.9}
\resdef{PEfourIkPowExpIFtwo}{73.1}
\resdef{PEfourIkTIEminShapeIFtwo}{Weibull 0.5}
\resdef{PEfourIkTIEmaxShapeIFtwo}{Weibull 2}
\resdef{PEPriorMeanS}{0.383}
\resdef{PEPriorSdS}{0.268}
\resdef{BKMPriorSdS}{0.306}
\resdef{PEallTIEmin}{2.2}
\resdef{PEallTIEmax}{19.1}
\resdef{PENSim}{10,000}
\resdef{PEfourTIEminEFoneDropTen}{4.9}
\resdef{PEfourTIEmaxEFoneDropTen}{13.4}
\resdef{PEtwoTIEminEFoneDropTen}{2.5}
\resdef{PEtwoTIEmaxEFoneDropTen}{17.8}
\resdef{PEfourTIEminEFtwoDropTen}{4.7}
\resdef{PEfourTIEmaxEFtwoDropTen}{14.1}
\resdef{PEtwoTIEminEFtwoDropTen}{2.5}
\resdef{PEtwoTIEmaxEFtwoDropTen}{19.9}
\resdef{PEfourTIEminEFoneDropTwenty}{4.5}
\resdef{PEfourTIEmaxEFoneDropTwenty}{13.4}
\resdef{PEtwoTIEminEFoneDropTwenty}{2.2}
\resdef{PEtwoTIEmaxEFoneDropTwenty}{18.3}
\resdef{PEfourTIEminEFtwoDropTwenty}{4.3}
\resdef{PEfourTIEmaxEFtwoDropTwenty}{14.0}
\resdef{PEtwoTIEminEFtwoDropTwenty}{1.9}
\resdef{PEtwoTIEmaxEFtwoDropTwenty}{20.5}
\resdef{CaseSFoneTIEexpNFortySeven}{3.8}
\resdef{CaseSFoneTIEminNFortySeven}{3.5}
\resdef{CaseSFoneTIEmaxNFortySeven}{3.9}
\resdef{CaseSFonePowExpNFortySeven}{81.6}
\resdef{CaseSFonePowMinNFortySeven}{81.1}
\resdef{CaseSFonePowMaxNFortySeven}{83.0}
\resdef{CaseSFonePETzeroNFortySeven}{38.2}
\resdef{CaseSFoneENzeroNFortySeven}{38.2}
\resdef{CaseSFoneDurzeroNFortySeven}{16.2}
\resdef{CaseSFoneENoneNFortySeven}{45.2}
\resdef{CaseSFoneDuroneNFortySeven}{20.3}
\resdef{CaseSFonePEToneNFortySeven}{7.6}
\resdef{CaseSFoneTIEexpNFortyEight}{4.3}
\resdef{CaseSFoneTIEminNFortyEight}{3.9}
\resdef{CaseSFoneTIEmaxNFortyEight}{4.4}
\resdef{CaseSFonePowExpNFortyEight}{83.3}
\resdef{CaseSFonePowMinNFortyEight}{82.8}
\resdef{CaseSFonePowMaxNFortyEight}{84.3}
\resdef{CaseSFonePETzeroNFortyEight}{38.3}
\resdef{CaseSFoneENzeroNFortyEight}{38.8}
\resdef{CaseSFoneDurzeroNFortyEight}{16.4}
\resdef{CaseSFoneENoneNFortyEight}{46.3}
\resdef{CaseSFoneDuroneNFortyEight}{20.7}
\resdef{CaseSFonePEToneNFortyEight}{7.1}
\resdef{CaseSFoneTIEexpNFifty}{5.1}
\resdef{CaseSFoneTIEminNFifty}{4.8}
\resdef{CaseSFoneTIEmaxNFifty}{5.2}
\resdef{CaseSFonePowExpNFifty}{84.2}
\resdef{CaseSFonePowMinNFifty}{83.6}
\resdef{CaseSFonePowMaxNFifty}{85.3}
\resdef{CaseSFonePETzeroNFifty}{40.8}
\resdef{CaseSFoneENzeroNFifty}{39.4}
\resdef{CaseSFoneDurzeroNFifty}{16.5}
\resdef{CaseSFoneENoneNFifty}{47.8}
\resdef{CaseSFoneDuroneNFifty}{21.1}
\resdef{CaseSFonePEToneNFifty}{8.6}
\resdef{CaseEFoneTIEexpNFortySeven}{3.6}
\resdef{CaseEFoneTIEminNFortySeven}{3.5}
\resdef{CaseEFoneTIEmaxNFortySeven}{3.8}
\resdef{CaseEFonePowExpNFortySeven}{80.8}
\resdef{CaseEFonePowMinNFortySeven}{80.1}
\resdef{CaseEFonePowMaxNFortySeven}{81.9}
\resdef{CaseEFonePETzeroNFortySeven}{55.0}
\resdef{CaseEFoneENzeroNFortySeven}{34.9}
\resdef{CaseEFoneDurzeroNFortySeven}{14.1}
\resdef{CaseEFoneENoneNFortySeven}{44.7}
\resdef{CaseEFoneDuroneNFortySeven}{20.0}
\resdef{CaseEFonePEToneNFortySeven}{9.5}
\resdef{CaseEFoneTIEexpNFortyEight}{4.1}
\resdef{CaseEFoneTIEminNFortyEight}{3.8}
\resdef{CaseEFoneTIEmaxNFortyEight}{4.1}
\resdef{CaseEFonePowExpNFortyEight}{82.1}
\resdef{CaseEFonePowMinNFortyEight}{81.2}
\resdef{CaseEFonePowMaxNFortyEight}{83.1}
\resdef{CaseEFonePETzeroNFortyEight}{56.5}
\resdef{CaseEFoneENzeroNFortyEight}{35.2}
\resdef{CaseEFoneDurzeroNFortyEight}{14.2}
\resdef{CaseEFoneENoneNFortyEight}{45.6}
\resdef{CaseEFoneDuroneNFortyEight}{20.4}
\resdef{CaseEFonePEToneNFortyEight}{9.2}
\resdef{CaseEFoneTIEexpNFifty}{5.0}
\resdef{CaseEFoneTIEminNFifty}{4.5}
\resdef{CaseEFoneTIEmaxNFifty}{5.2}
\resdef{CaseEFonePowExpNFifty}{84.6}
\resdef{CaseEFonePowMinNFifty}{83.5}
\resdef{CaseEFonePowMaxNFifty}{85.7}
\resdef{CaseEFonePETzeroNFifty}{55.0}
\resdef{CaseEFoneENzeroNFifty}{36.9}
\resdef{CaseEFoneDurzeroNFifty}{14.8}
\resdef{CaseEFoneENoneNFifty}{47.7}
\resdef{CaseEFoneDuroneNFifty}{21.1}
\resdef{CaseEFonePEToneNFifty}{8.6}
\resdef{CaseIFoneTIEexpNFortySeven}{4.0}
\resdef{CaseIFoneTIEminNFortySeven}{3.7}
\resdef{CaseIFoneTIEmaxNFortySeven}{4.0}
\resdef{CaseIFonePowExpNFortySeven}{84.4}
\resdef{CaseIFonePowMinNFortySeven}{84.1}
\resdef{CaseIFonePowMaxNFortySeven}{85.2}
\resdef{CaseIFonePETzeroNFortySeven}{70.7}
\resdef{CaseIFoneENzeroNFortySeven}{37.6}
\resdef{CaseIFoneDurzeroNFortySeven}{14.1}
\resdef{CaseIFoneENoneNFortySeven}{46.1}
\resdef{CaseIFoneDuroneNFortySeven}{20.7}
\resdef{CaseIFonePEToneNFortySeven}{6.7}
\resdef{CaseIFoneTIEexpNFortyEight}{4.4}
\resdef{CaseIFoneTIEminNFortyEight}{4.0}
\resdef{CaseIFoneTIEmaxNFortyEight}{4.5}
\resdef{CaseIFonePowExpNFortyEight}{85.9}
\resdef{CaseIFonePowMinNFortyEight}{85.4}
\resdef{CaseIFonePowMaxNFortyEight}{86.5}
\resdef{CaseIFonePETzeroNFortyEight}{70.9}
\resdef{CaseIFoneENzeroNFortyEight}{38.3}
\resdef{CaseIFoneDurzeroNFortyEight}{14.4}
\resdef{CaseIFoneENoneNFortyEight}{47.2}
\resdef{CaseIFoneDuroneNFortyEight}{21.0}
\resdef{CaseIFonePEToneNFortyEight}{6.3}
\resdef{CaseIFoneTIEexpNFifty}{5.1}
\resdef{CaseIFoneTIEminNFifty}{4.8}
\resdef{CaseIFoneTIEmaxNFifty}{5.2}
\resdef{CaseIFonePowExpNFifty}{87.1}
\resdef{CaseIFonePowMinNFifty}{87.1}
\resdef{CaseIFonePowMaxNFifty}{88.0}
\resdef{CaseIFonePETzeroNFifty}{77.6}
\resdef{CaseIFoneENzeroNFifty}{38.6}
\resdef{CaseIFoneDurzeroNFifty}{14.0}
\resdef{CaseIFoneENoneNFifty}{49.0}
\resdef{CaseIFoneDuroneNFifty}{21.5}
\resdef{CaseIFonePEToneNFifty}{7.9}
\resdef{CaseSFtwoTIEexpNFortySeven}{5.0}
\resdef{CaseSFtwoTIEminNFortySeven}{4.7}
\resdef{CaseSFtwoTIEmaxNFortySeven}{5.0}
\resdef{CaseSFtwoPowExpNFortySeven}{80.7}
\resdef{CaseSFtwoPowMinNFortySeven}{79.0}
\resdef{CaseSFtwoPowMaxNFortySeven}{82.7}
\resdef{CaseSFtwoPETzeroNFortySeven}{38.7}
\resdef{CaseSFtwoENzeroNFortySeven}{38.1}
\resdef{CaseSFtwoDurzeroNFortySeven}{14.3}
\resdef{CaseSFtwoENoneNFortySeven}{45.2}
\resdef{CaseSFtwoDuroneNFortySeven}{17.6}
\resdef{CaseSFtwoPEToneNFortySeven}{7.7}
\resdef{CaseSFtwoTIEexpNFortyEight}{5.0}
\resdef{CaseSFtwoTIEminNFortyEight}{4.6}
\resdef{CaseSFtwoTIEmaxNFortyEight}{5.3}
\resdef{CaseSFtwoPowExpNFortyEight}{81.2}
\resdef{CaseSFtwoPowMinNFortyEight}{79.9}
\resdef{CaseSFtwoPowMaxNFortyEight}{83.4}
\resdef{CaseSFtwoPETzeroNFortyEight}{38.7}
\resdef{CaseSFtwoENzeroNFortyEight}{38.7}
\resdef{CaseSFtwoDurzeroNFortyEight}{14.6}
\resdef{CaseSFtwoENoneNFortyEight}{46.3}
\resdef{CaseSFtwoDuroneNFortyEight}{17.9}
\resdef{CaseSFtwoPEToneNFortyEight}{7.2}
\resdef{CaseSFtwoTIEexpNFifty}{4.9}
\resdef{CaseSFtwoTIEminNFifty}{4.8}
\resdef{CaseSFtwoTIEmaxNFifty}{5.1}
\resdef{CaseSFtwoPowExpNFifty}{82.3}
\resdef{CaseSFtwoPowMinNFifty}{81.0}
\resdef{CaseSFtwoPowMaxNFifty}{83.9}
\resdef{CaseSFtwoPETzeroNFifty}{37.1}
\resdef{CaseSFtwoENzeroNFifty}{40.4}
\resdef{CaseSFtwoDurzeroNFifty}{15.1}
\resdef{CaseSFtwoENoneNFifty}{48.2}
\resdef{CaseSFtwoDuroneNFifty}{18.6}
\resdef{CaseSFtwoPEToneNFifty}{7.1}
\resdef{CaseEFtwoTIEexpNFortySeven}{5.0}
\resdef{CaseEFtwoTIEminNFortySeven}{4.4}
\resdef{CaseEFtwoTIEmaxNFortySeven}{5.4}
\resdef{CaseEFtwoPowExpNFortySeven}{80.3}
\resdef{CaseEFtwoPowMinNFortySeven}{80.1}
\resdef{CaseEFtwoPowMaxNFortySeven}{80.8}
\resdef{CaseEFtwoPETzeroNFortySeven}{55.4}
\resdef{CaseEFtwoENzeroNFortySeven}{34.9}
\resdef{CaseEFtwoDurzeroNFortySeven}{12.8}
\resdef{CaseEFtwoENoneNFortySeven}{44.6}
\resdef{CaseEFtwoDuroneNFortySeven}{17.4}
\resdef{CaseEFtwoPEToneNFortySeven}{9.6}
\resdef{CaseEFtwoTIEexpNFortyEight}{5.1}
\resdef{CaseEFtwoTIEminNFortyEight}{4.7}
\resdef{CaseEFtwoTIEmaxNFortyEight}{5.2}
\resdef{CaseEFtwoPowExpNFortyEight}{81.0}
\resdef{CaseEFtwoPowMinNFortyEight}{80.2}
\resdef{CaseEFtwoPowMaxNFortyEight}{81.2}
\resdef{CaseEFtwoPETzeroNFortyEight}{57.0}
\resdef{CaseEFtwoENzeroNFortyEight}{35.1}
\resdef{CaseEFtwoDurzeroNFortyEight}{12.8}
\resdef{CaseEFtwoENoneNFortyEight}{45.6}
\resdef{CaseEFtwoDuroneNFortyEight}{17.7}
\resdef{CaseEFtwoPEToneNFortyEight}{9.4}
\resdef{CaseEFtwoTIEexpNFifty}{4.6}
\resdef{CaseEFtwoTIEminNFifty}{4.5}
\resdef{CaseEFtwoTIEmaxNFifty}{4.9}
\resdef{CaseEFtwoPowExpNFifty}{81.5}
\resdef{CaseEFtwoPowMinNFifty}{81.3}
\resdef{CaseEFtwoPowMaxNFifty}{81.9}
\resdef{CaseEFtwoPETzeroNFifty}{56.7}
\resdef{CaseEFtwoENzeroNFifty}{36.5}
\resdef{CaseEFtwoDurzeroNFifty}{13.3}
\resdef{CaseEFtwoENoneNFifty}{47.5}
\resdef{CaseEFtwoDuroneNFifty}{18.3}
\resdef{CaseEFtwoPEToneNFifty}{8.9}
\resdef{CaseIFtwoTIEexpNFortySeven}{5.3}
\resdef{CaseIFtwoTIEminNFortySeven}{4.8}
\resdef{CaseIFtwoTIEmaxNFortySeven}{5.3}
\resdef{CaseIFtwoPowExpNFortySeven}{83.5}
\resdef{CaseIFtwoPowMinNFortySeven}{82.1}
\resdef{CaseIFtwoPowMaxNFortySeven}{84.8}
\resdef{CaseIFtwoPETzeroNFortySeven}{72.6}
\resdef{CaseIFtwoENzeroNFortySeven}{37.3}
\resdef{CaseIFtwoDurzeroNFortySeven}{13.1}
\resdef{CaseIFtwoENoneNFortySeven}{46.1}
\resdef{CaseIFtwoDuroneNFortySeven}{17.9}
\resdef{CaseIFtwoPEToneNFortySeven}{7.3}
\resdef{CaseIFtwoTIEexpNFortyEight}{5.1}
\resdef{CaseIFtwoTIEminNFortyEight}{4.8}
\resdef{CaseIFtwoTIEmaxNFortyEight}{5.3}
\resdef{CaseIFtwoPowExpNFortyEight}{83.8}
\resdef{CaseIFtwoPowMinNFortyEight}{82.7}
\resdef{CaseIFtwoPowMaxNFortyEight}{85.6}
\resdef{CaseIFtwoPETzeroNFortyEight}{74.6}
\resdef{CaseIFtwoENzeroNFortyEight}{37.7}
\resdef{CaseIFtwoDurzeroNFortyEight}{13.2}
\resdef{CaseIFtwoENoneNFortyEight}{47.1}
\resdef{CaseIFtwoDuroneNFortyEight}{18.2}
\resdef{CaseIFtwoPEToneNFortyEight}{7.3}
\resdef{CaseIFtwoTIEexpNFifty}{4.7}
\resdef{CaseIFtwoTIEminNFifty}{4.5}
\resdef{CaseIFtwoTIEmaxNFifty}{4.8}
\resdef{CaseIFtwoPowExpNFifty}{84.5}
\resdef{CaseIFtwoPowMinNFifty}{83.8}
\resdef{CaseIFtwoPowMaxNFifty}{85.8}
\resdef{CaseIFtwoPETzeroNFifty}{72.8}
\resdef{CaseIFtwoENzeroNFifty}{39.4}
\resdef{CaseIFtwoDurzeroNFifty}{13.8}
\resdef{CaseIFtwoENoneNFifty}{49.1}
\resdef{CaseIFtwoDuroneNFifty}{18.9}
\resdef{CaseIFtwoPEToneNFifty}{6.2}
\resdef{CaseWaitTIEexpNFortySeven}{4.0}
\resdef{CaseWaitTIEminNFortySeven}{3.8}
\resdef{CaseWaitTIEmaxNFortySeven}{4.1}
\resdef{CaseWaitPowExpNFortySeven}{85.5}
\resdef{CaseWaitPowMinNFortySeven}{85.1}
\resdef{CaseWaitPowMaxNFortySeven}{85.9}
\resdef{CaseWaitPETzeroNFortySeven}{56.0}
\resdef{CaseWaitENzeroNFortySeven}{34.1}
\resdef{CaseWaitDurzeroNFortySeven}{17.6}
\resdef{CaseWaitENoneNFortySeven}{46.1}
\resdef{CaseWaitDuroneNFortySeven}{25.3}
\resdef{CaseWaitPEToneNFortySeven}{4.0}
\resdef{CaseWaitTIEexpNFortyEight}{4.6}
\resdef{CaseWaitTIEminNFortyEight}{4.1}
\resdef{CaseWaitTIEmaxNFortyEight}{4.6}
\resdef{CaseWaitPowExpNFortyEight}{86.8}
\resdef{CaseWaitPowMinNFortyEight}{86.3}
\resdef{CaseWaitPowMaxNFortyEight}{87.3}
\resdef{CaseWaitPETzeroNFortyEight}{56.7}
\resdef{CaseWaitENzeroNFortyEight}{34.4}
\resdef{CaseWaitDurzeroNFortyEight}{17.7}
\resdef{CaseWaitENoneNFortyEight}{47.0}
\resdef{CaseWaitDuroneNFortyEight}{25.6}
\resdef{CaseWaitPEToneNFortyEight}{4.0}
\resdef{CaseWaitTIEexpNFifty}{4.6}
\resdef{CaseWaitTIEminNFifty}{4.3}
\resdef{CaseWaitTIEmaxNFifty}{4.7}
\resdef{CaseWaitPowExpNFifty}{83.7}
\resdef{CaseWaitPowMinNFifty}{83.7}
\resdef{CaseWaitPowMaxNFifty}{84.7}
\resdef{CaseWaitPETzeroNFifty}{78.9}
\resdef{CaseWaitENzeroNFifty}{29.5}
\resdef{CaseWaitDurzeroNFifty}{15.1}
\resdef{CaseWaitENoneNFifty}{46.9}
\resdef{CaseWaitDuroneNFifty}{25.2}
\resdef{CaseWaitPEToneNFifty}{11.9}
\resdef{CaseSimonCTIEexpNFortySeven}{4.0}
\resdef{CaseSimonCTIEminNFortySeven}{3.8}
\resdef{CaseSimonCTIEmaxNFortySeven}{4.1}
\resdef{CaseSimonCPowExpNFortySeven}{85.5}
\resdef{CaseSimonCPowMinNFortySeven}{85.1}
\resdef{CaseSimonCPowMaxNFortySeven}{85.9}
\resdef{CaseSimonCPETzeroNFortySeven}{56.0}
\resdef{CaseSimonCENzeroNFortySeven}{34.1}
\resdef{CaseSimonCDurzeroNFortySeven}{15.0}
\resdef{CaseSimonCENoneNFortySeven}{46.1}
\resdef{CaseSimonCDuroneNFortySeven}{18.5}
\resdef{CaseSimonCPEToneNFortySeven}{4.0}
\resdef{CaseSimonCTIEexpNFortyEight}{4.1}
\resdef{CaseSimonCTIEminNFortyEight}{3.7}
\resdef{CaseSimonCTIEmaxNFortyEight}{4.1}
\resdef{CaseSimonCPowExpNFortyEight}{85.3}
\resdef{CaseSimonCPowMinNFortyEight}{84.9}
\resdef{CaseSimonCPowMaxNFortyEight}{85.9}
\resdef{CaseSimonCPETzeroNFortyEight}{56.7}
\resdef{CaseSimonCENzeroNFortyEight}{34.0}
\resdef{CaseSimonCDurzeroNFortyEight}{15.0}
\resdef{CaseSimonCENoneNFortyEight}{46.1}
\resdef{CaseSimonCDuroneNFortyEight}{18.5}
\resdef{CaseSimonCPEToneNFortyEight}{4.0}
\resdef{CaseSimonCTIEexpNFifty}{4.1}
\resdef{CaseSimonCTIEminNFifty}{3.8}
\resdef{CaseSimonCTIEmaxNFifty}{4.1}
\resdef{CaseSimonCPowExpNFifty}{85.1}
\resdef{CaseSimonCPowMinNFifty}{85.0}
\resdef{CaseSimonCPowMaxNFifty}{85.7}
\resdef{CaseSimonCPETzeroNFifty}{56.3}
\resdef{CaseSimonCENzeroNFifty}{34.1}
\resdef{CaseSimonCDurzeroNFifty}{15.1}
\resdef{CaseSimonCENoneNFifty}{46.1}
\resdef{CaseSimonCDuroneNFifty}{18.5}
\resdef{CaseSimonCPEToneNFifty}{4.1}
\resdef{CaseSimonWTIEexpNFortySeven}{4.0}
\resdef{CaseSimonWTIEminNFortySeven}{3.8}
\resdef{CaseSimonWTIEmaxNFortySeven}{4.1}
\resdef{CaseSimonWPowExpNFortySeven}{85.5}
\resdef{CaseSimonWPowMinNFortySeven}{85.1}
\resdef{CaseSimonWPowMaxNFortySeven}{85.9}
\resdef{CaseSimonWPETzeroNFortySeven}{56.0}
\resdef{CaseSimonWENzeroNFortySeven}{34.1}
\resdef{CaseSimonWDurzeroNFortySeven}{17.6}
\resdef{CaseSimonWENoneNFortySeven}{46.1}
\resdef{CaseSimonWDuroneNFortySeven}{25.3}
\resdef{CaseSimonWPEToneNFortySeven}{4.0}
\resdef{CaseSimonWTIEexpNFortyEight}{4.1}
\resdef{CaseSimonWTIEminNFortyEight}{3.7}
\resdef{CaseSimonWTIEmaxNFortyEight}{4.1}
\resdef{CaseSimonWPowExpNFortyEight}{85.3}
\resdef{CaseSimonWPowMinNFortyEight}{84.9}
\resdef{CaseSimonWPowMaxNFortyEight}{85.9}
\resdef{CaseSimonWPETzeroNFortyEight}{56.7}
\resdef{CaseSimonWENzeroNFortyEight}{34.0}
\resdef{CaseSimonWDurzeroNFortyEight}{17.5}
\resdef{CaseSimonWENoneNFortyEight}{46.1}
\resdef{CaseSimonWDuroneNFortyEight}{25.3}
\resdef{CaseSimonWPEToneNFortyEight}{4.0}
\resdef{CaseSimonWTIEexpNFifty}{4.1}
\resdef{CaseSimonWTIEminNFifty}{3.8}
\resdef{CaseSimonWTIEmaxNFifty}{4.1}
\resdef{CaseSimonWPowExpNFifty}{85.1}
\resdef{CaseSimonWPowMinNFifty}{85.0}
\resdef{CaseSimonWPowMaxNFifty}{85.7}
\resdef{CaseSimonWPETzeroNFifty}{56.3}
\resdef{CaseSimonWENzeroNFifty}{34.1}
\resdef{CaseSimonWDurzeroNFifty}{17.6}
\resdef{CaseSimonWENoneNFifty}{46.1}
\resdef{CaseSimonWDuroneNFifty}{25.3}
\resdef{CaseSimonWPEToneNFifty}{4.1}
\resdef{CaseSimonOptCTIEexpNFifty}{4.9}
\resdef{CaseSimonOptCTIEminNFifty}{4.6}
\resdef{CaseSimonOptCTIEmaxNFifty}{5.0}
\resdef{CaseSimonOptCPowExpNFifty}{85.2}
\resdef{CaseSimonOptCPowMinNFifty}{85.1}
\resdef{CaseSimonOptCPowMaxNFifty}{85.8}
\resdef{CaseSimonOptCPETzeroNFifty}{67.7}
\resdef{CaseSimonOptCENzeroNFifty}{29.7}
\resdef{CaseSimonOptCDurzeroNFifty}{13.6}
\resdef{CaseSimonOptCENoneNFifty}{47.2}
\resdef{CaseSimonOptCDuroneNFifty}{18.9}
\resdef{CaseSimonOptCPEToneNFifty}{9.3}
\resdef{CaseSimonOptWTIEexpNFifty}{4.9}
\resdef{CaseSimonOptWTIEminNFifty}{4.6}
\resdef{CaseSimonOptWTIEmaxNFifty}{5.0}
\resdef{CaseSimonOptWPowExpNFifty}{85.2}
\resdef{CaseSimonOptWPowMinNFifty}{85.1}
\resdef{CaseSimonOptWPowMaxNFifty}{85.8}
\resdef{CaseSimonOptWPETzeroNFifty}{67.7}
\resdef{CaseSimonOptWENzeroNFifty}{29.7}
\resdef{CaseSimonOptWDurzeroNFifty}{15.7}
\resdef{CaseSimonOptWENoneNFifty}{47.2}
\resdef{CaseSimonOptWDuroneNFifty}{25.4}
\resdef{CaseSimonOptWPEToneNFifty}{9.3}
\resdef{CaseSFoneLamNFortySeven}{0.915}
\resdef{CaseSFoneGamNFortySeven}{1.00}
\resdef{CaseSFoneTIEcalNFortySeven}{3.66}
\resdef{CaseSFonePowCalNFortySeven}{81.5}
\resdef{CaseSFoneBoundNFortySeven}{4.1}
\resdef{CaseEFoneLamNFortySeven}{0.915}
\resdef{CaseEFoneGamNFortySeven}{1.00}
\resdef{CaseEFoneTIEcalNFortySeven}{3.52}
\resdef{CaseEFonePowCalNFortySeven}{80.5}
\resdef{CaseEFoneBoundNFortySeven}{4.1}
\resdef{CaseIFoneLamNFortySeven}{0.915}
\resdef{CaseIFoneGamNFortySeven}{1.00}
\resdef{CaseIFoneTIEcalNFortySeven}{3.77}
\resdef{CaseIFonePowCalNFortySeven}{84.1}
\resdef{CaseIFoneBoundNFortySeven}{4.1}
\resdef{CaseSFtwoLamNFortySeven}{0.930}
\resdef{CaseSFtwoGamNFortySeven}{1.00}
\resdef{CaseSFtwoTIEcalNFortySeven}{4.91}
\resdef{CaseSFtwoPowCalNFortySeven}{80.4}
\resdef{CaseSFtwoBoundNFortySeven}{--}
\resdef{CaseEFtwoLamNFortySeven}{0.925}
\resdef{CaseEFtwoGamNFortySeven}{1.00}
\resdef{CaseEFtwoTIEcalNFortySeven}{4.90}
\resdef{CaseEFtwoPowCalNFortySeven}{80.0}
\resdef{CaseEFtwoBoundNFortySeven}{--}
\resdef{CaseIFtwoLamNFortySeven}{0.930}
\resdef{CaseIFtwoGamNFortySeven}{0.95}
\resdef{CaseIFtwoTIEcalNFortySeven}{5.00}
\resdef{CaseIFtwoPowCalNFortySeven}{83.1}
\resdef{CaseIFtwoBoundNFortySeven}{--}
\resdef{CaseWaitLamNFortySeven}{0.915}
\resdef{CaseWaitGamNFortySeven}{0.70}
\resdef{CaseWaitTIEcalNFortySeven}{3.88}
\resdef{CaseWaitPowCalNFortySeven}{85.1}
\resdef{CaseWaitBoundNFortySeven}{4.1}
\resdef{CaseSFoneLamNFortyEight}{0.910}
\resdef{CaseSFoneGamNFortyEight}{1.00}
\resdef{CaseSFoneTIEcalNFortyEight}{4.04}
\resdef{CaseSFonePowCalNFortyEight}{83.2}
\resdef{CaseSFoneBoundNFortyEight}{4.6}
\resdef{CaseEFoneLamNFortyEight}{0.910}
\resdef{CaseEFoneGamNFortyEight}{1.00}
\resdef{CaseEFoneTIEcalNFortyEight}{3.89}
\resdef{CaseEFonePowCalNFortyEight}{82.0}
\resdef{CaseEFoneBoundNFortyEight}{4.6}
\resdef{CaseIFoneLamNFortyEight}{0.910}
\resdef{CaseIFoneGamNFortyEight}{1.00}
\resdef{CaseIFoneTIEcalNFortyEight}{4.17}
\resdef{CaseIFonePowCalNFortyEight}{85.9}
\resdef{CaseIFoneBoundNFortyEight}{4.6}
\resdef{CaseSFtwoLamNFortyEight}{0.930}
\resdef{CaseSFtwoGamNFortyEight}{1.00}
\resdef{CaseSFtwoTIEcalNFortyEight}{4.85}
\resdef{CaseSFtwoPowCalNFortyEight}{81.3}
\resdef{CaseSFtwoBoundNFortyEight}{--}
\resdef{CaseEFtwoLamNFortyEight}{0.925}
\resdef{CaseEFtwoGamNFortyEight}{1.00}
\resdef{CaseEFtwoTIEcalNFortyEight}{4.95}
\resdef{CaseEFtwoPowCalNFortyEight}{80.8}
\resdef{CaseEFtwoBoundNFortyEight}{--}
\resdef{CaseIFtwoLamNFortyEight}{0.930}
\resdef{CaseIFtwoGamNFortyEight}{0.90}
\resdef{CaseIFtwoTIEcalNFortyEight}{4.97}
\resdef{CaseIFtwoPowCalNFortyEight}{83.9}
\resdef{CaseIFtwoBoundNFortyEight}{--}
\resdef{CaseWaitLamNFortyEight}{0.910}
\resdef{CaseWaitGamNFortyEight}{0.65}
\resdef{CaseWaitTIEcalNFortyEight}{4.29}
\resdef{CaseWaitPowCalNFortyEight}{86.8}
\resdef{CaseWaitBoundNFortyEight}{4.6}
\resdef{CaseSFoneLamNFifty}{0.890}
\resdef{CaseSFoneGamNFifty}{0.85}
\resdef{CaseSFoneTIEcalNFifty}{4.99}
\resdef{CaseSFonePowCalNFifty}{84.2}
\resdef{CaseSFoneBoundNFifty}{5.8}
\resdef{CaseEFoneLamNFifty}{0.890}
\resdef{CaseEFoneGamNFifty}{1.00}
\resdef{CaseEFoneTIEcalNFifty}{4.92}
\resdef{CaseEFonePowCalNFifty}{84.4}
\resdef{CaseEFoneBoundNFifty}{5.8}
\resdef{CaseIFoneLamNFifty}{0.925}
\resdef{CaseIFoneGamNFifty}{0.75}
\resdef{CaseIFoneTIEcalNFifty}{5.00}
\resdef{CaseIFonePowCalNFifty}{87.4}
\resdef{CaseIFoneBoundNFifty}{5.8}
\resdef{CaseSFtwoLamNFifty}{0.930}
\resdef{CaseSFtwoGamNFifty}{1.00}
\resdef{CaseSFtwoTIEcalNFifty}{4.94}
\resdef{CaseSFtwoPowCalNFifty}{82.5}
\resdef{CaseSFtwoBoundNFifty}{--}
\resdef{CaseEFtwoLamNFifty}{0.930}
\resdef{CaseEFtwoGamNFifty}{1.00}
\resdef{CaseEFtwoTIEcalNFifty}{4.74}
\resdef{CaseEFtwoPowCalNFifty}{81.4}
\resdef{CaseEFtwoBoundNFifty}{--}
\resdef{CaseIFtwoLamNFifty}{0.935}
\resdef{CaseIFtwoGamNFifty}{1.00}
\resdef{CaseIFtwoTIEcalNFifty}{4.75}
\resdef{CaseIFtwoPowCalNFifty}{84.8}
\resdef{CaseIFtwoBoundNFifty}{--}
\resdef{CaseWaitLamNFifty}{0.890}
\resdef{CaseWaitGamNFifty}{0.15}
\resdef{CaseWaitTIEcalNFifty}{4.48}
\resdef{CaseWaitPowCalNFifty}{83.9}
\resdef{CaseWaitBoundNFifty}{5.8}
\resdef{CaseEFoneNstar}{none}
\resdef{CaseEFonePowMaxScan}{84.5}
\resdef{CaseEFtwoNstar}{none}
\resdef{CaseEFtwoPowMaxScan}{81.8}
\resdef{CaseIFoneNstar}{48}
\resdef{CaseIFonePowMaxScan}{87.7}
\resdef{CaseIFtwoNstar}{none}
\resdef{CaseIFtwoPowMaxScan}{84.9}
\resdef{CaseSFoneNstar}{50}
\resdef{CaseSFonePowMaxScan}{85.3}
\resdef{CaseSFtwoNstar}{none}
\resdef{CaseSFtwoPowMaxScan}{82.2}
\resdef{CaseMCSEFive}{0.15}
\resdef{CaseNScan}{20,000}
\resdef{CaseNCal}{50,000}
\resdef{CaseNSim}{20,000}
\resdef{CaseAccPerMonth}{3.04}
\resdef{CaseTau}{5.91}
\resdef{SimonMMNone}{24}
\resdef{SimonMMRone}{2}
\resdef{SimonMMN}{47}
\resdef{SimonMMR}{8}
\resdef{SimonMMPETzero}{56.4}
\resdef{SimonMMENzero}{34.0}
\resdef{SimonMMTIE}{3.9}
\resdef{SimonMMPow}{85.3}
\resdef{SimonOptNone}{20}
\resdef{SimonOptRone}{2}
\resdef{SimonOptN}{50}
\resdef{SimonOptR}{8}
\resdef{SimonOptPETzero}{67.7}
\resdef{SimonOptENzero}{29.7}
\resdef{SimonOptTIE}{4.8}
\resdef{SimonOptPow}{85.3}
\resdef{CaseIFoneTIEmaxDropTen}{6.0}
\resdef{CaseIFonePowMinDropTen}{85.4}
\resdef{CaseIFonePowMaxDropTen}{86.4}
\resdef{CaseIFoneWCTIEmaxDropTen}{2.3}
\resdef{CaseIFoneWCPowMinDropTen}{74.5}
\resdef{CaseIFoneWCPowMaxDropTen}{75.1}
\resdef{CaseEFoneTIEmaxDropTen}{5.8}
\resdef{CaseEFonePowMinDropTen}{80.2}
\resdef{CaseEFonePowMaxDropTen}{82.7}
\resdef{CaseEFoneWCTIEmaxDropTen}{2.2}
\resdef{CaseEFoneWCPowMinDropTen}{70.0}
\resdef{CaseEFoneWCPowMaxDropTen}{72.7}
\resdef{CaseIFoneTIEmaxDropTwenty}{6.2}
\resdef{CaseIFonePowMinDropTwenty}{83.3}
\resdef{CaseIFonePowMaxDropTwenty}{85.1}
\resdef{CaseIFoneWCTIEmaxDropTwenty}{1.3}
\resdef{CaseIFoneWCPowMinDropTwenty}{60.6}
\resdef{CaseIFoneWCPowMaxDropTwenty}{61.6}
\resdef{CaseEFoneTIEmaxDropTwenty}{5.8}
\resdef{CaseEFonePowMinDropTwenty}{78.7}
\resdef{CaseEFonePowMaxDropTwenty}{80.3}
\resdef{CaseEFoneWCTIEmaxDropTwenty}{1.2}
\resdef{CaseEFoneWCPowMinDropTwenty}{57.5}
\resdef{CaseEFoneWCPowMaxDropTwenty}{59.2}
\resdef{ZhaoOptDurzeroMin}{14}
\resdef{ZhaoOptDurzeroMax}{15}
\resdef{ZhaoOptDuroneMin}{24}
\resdef{ZhaoOptDuroneMax}{24}
\resdef{ZhaoBayesDurzeroMin}{16}
\resdef{ZhaoBayesDurzeroMax}{19}
\resdef{ZhaoBayesDuroneMin}{21}
\resdef{ZhaoBayesDuroneMax}{21}
\resdef{OurOptCDurzeroMin}{12.6}
\resdef{OurOptCDurzeroMax}{14.0}
\resdef{OurOptCDuroneMin}{18.9}
\resdef{OurOptCDuroneMax}{19.0}
\resdef{OurOptWDurzeroMin}{15.2}
\resdef{OurOptWDurzeroMax}{15.8}
\resdef{OurOptWDuroneMin}{25.3}
\resdef{OurOptWDuroneMax}{25.6}
\resdef{OurBKMDurzeroMin}{13.4}
\resdef{OurBKMDurzeroMax}{14.4}
\resdef{OurBKMDuroneMin}{20.7}
\resdef{OurBKMDuroneMax}{20.7}
\resdef{ZhaoWHalfOptPETzero}{68}
\resdef{ZhaoWHalfOptENzero}{30}
\resdef{ZhaoWHalfOptDurzero}{14}
\resdef{ZhaoWHalfOptDurone}{24}
\resdef{ZhaoWHalfBayesDurzero}{16}
\resdef{ZhaoWHalfBayesDurone}{21}
\resdef{ZhaoWHalfOurOptPETzero}{67}
\resdef{ZhaoWHalfOurOptENzero}{30}
\resdef{ZhaoWHalfOurOptDurzero}{12.6}
\resdef{ZhaoWHalfOurOptDurone}{18.9}
\resdef{ZhaoWHalfOurOptWDurzero}{15.2}
\resdef{ZhaoWHalfOurOptWDurone}{25.3}
\resdef{ZhaoWHalfBKMDurzero}{13.4}
\resdef{ZhaoWHalfBKMDurone}{20.7}
\resdef{ZhaoWOneHalfOptPETzero}{68}
\resdef{ZhaoWOneHalfOptENzero}{30}
\resdef{ZhaoWOneHalfOptDurzero}{15}
\resdef{ZhaoWOneHalfOptDurone}{24}
\resdef{ZhaoWOneHalfBayesDurzero}{19}
\resdef{ZhaoWOneHalfBayesDurone}{21}
\resdef{ZhaoWOneHalfOurOptPETzero}{68}
\resdef{ZhaoWOneHalfOurOptENzero}{30}
\resdef{ZhaoWOneHalfOurOptDurzero}{14.0}
\resdef{ZhaoWOneHalfOurOptDurone}{19.0}
\resdef{ZhaoWOneHalfOurOptWDurzero}{15.8}
\resdef{ZhaoWOneHalfOurOptWDurone}{25.6}
\resdef{ZhaoWOneHalfBKMDurzero}{14.4}
\resdef{ZhaoWOneHalfBKMDurone}{20.7}
\resdef{ZhaoLogNOptPETzero}{67}
\resdef{ZhaoLogNOptENzero}{30}
\resdef{ZhaoLogNOptDurzero}{15}
\resdef{ZhaoLogNOptDurone}{24}
\resdef{ZhaoLogNBayesDurzero}{18}
\resdef{ZhaoLogNBayesDurone}{21}
\resdef{ZhaoLogNOurOptPETzero}{68}
\resdef{ZhaoLogNOurOptENzero}{30}
\resdef{ZhaoLogNOurOptDurzero}{13.3}
\resdef{ZhaoLogNOurOptDurone}{18.9}
\resdef{ZhaoLogNOurOptWDurzero}{15.4}
\resdef{ZhaoLogNOurOptWDurone}{25.4}
\resdef{ZhaoLogNBKMDurzero}{13.9}
\resdef{ZhaoLogNBKMDurone}{20.7}
\resdef{ReplayPexactOne}{0.019}
\resdef{ReplayPexactTwo}{0.014}
\resdef{ReplayNone}{24}
\resdef{ReplayEventsOne}{13}
\resdef{ReplayKnownOne}{2}
\resdef{ReplayNeffOne}{16.1}
\resdef{ReplayTOne}{0.34}
\resdef{ReplayMeanOne}{0.30}
\resdef{ReplayLoOne}{0.11}
\resdef{ReplayHiOne}{0.53}
\resdef{ReplayKMOne}{0.31}
\resdef{ReplayPOne}{0.015}
\resdef{ReplayCutOne}{0.69}
\resdef{ReplayNtwo}{47}
\resdef{ReplayEventsTwo}{39}
\resdef{ReplayKnownTwo}{9}
\resdef{ReplayNeffTwo}{41.7}
\resdef{ReplayMeanTwo}{0.22}
\resdef{ReplayLoTwo}{0.11}
\resdef{ReplayHiTwo}{0.35}
\resdef{ReplayKMTwo}{0.22}
\resdef{ReplayPTwo}{0.013}
\resdef{ReplayFinalCut}{0.085}
\resdef{ReplaySuccOne}{2}
\resdef{ReplayFailOne}{13}
\resdef{ReplayPendOne}{9}
\resdef{ReplayThirdDays}{47}
\resdef{ReplayKnownDatesOne}{11}
\resdef{ReplaySdayMid}{21}
\resdef{ReplaySdayEarliest}{31}
\resdef{ReplaySdayLatest}{11}
\resdef{ReplaySneffMid}{15.2}
\resdef{ReplaySneffMin}{9.9}
\resdef{ReplaySneffMax}{15.3}
\resdef{ReplaySPMid}{0.020}
\resdef{ReplaySPMin}{0.015}
\resdef{ReplaySPMax}{0.206}
\resdef{ReplayScutMid}{0.70}
\resdef{ReplayScutMin}{0.70}
\resdef{ReplayScutMax}{0.81}
\resdef{ReplaySContinuePct}{100}
\resdef{ReplayEdayMid}{133}
\resdef{ReplayEneffMid}{0.0}
\resdef{ReplayEContinuePct}{100}
\resdef{ReplayIdayMid}{-7}
\resdef{ReplayIdayEarliest}{-13}
\resdef{ReplayIdayLatest}{5}
\resdef{ReplayIdayLo}{-17}
\resdef{ReplayIdayHi}{4}
\resdef{ReplayIdayMin}{-20}
\resdef{ReplayIdayMax}{7}
\resdef{ReplayIdayLoAbs}{17}
\resdef{ReplayIdayHiAbs}{4}
\resdef{ReplayIdayLoRel}{17 days before $A_1$}
\resdef{ReplayIdayHiRel}{4 days after $A_1$}
\resdef{ReplayIdayEarliestRel}{13 days before $A_1$}
\resdef{ReplayIdayLatestRel}{5 days after $A_1$}
\resdef{ReplayIdayMidRel}{7 days before $A_1$}
\resdef{ReplayIreachedPct}{100}
\resdef{ReplayNRecSched}{2,000}
\resdef{ReplayNeffZeroWeeks}{15}
\resdef{ReplayNeffZeroMaxN}{15}
\resdef{ReplayNeffDayTwentyEight}{13.5}
\resdef{ReplayNeffDayZero}{16.1}
\resdef{ReplayNRec}{2,000}
\resdef{CfStopNullMin}{39.2}
\resdef{CfStopNullMax}{43.7}
\resdef{CfStopAltMin}{6.4}
\resdef{CfStopAltMax}{10.1}
\resdef{CfStopNullExp}{39.5}
\resdef{CfStopAltExp}{8.4}
\resdef{CfStopNullMinSnap}{39.7}
\resdef{CfStopNullMaxSnap}{45.8}
\resdef{CfStopAltMinSnap}{6.2}
\resdef{CfStopAltMaxSnap}{7.8}
\resdef{CfStopNullExpSnap}{42.0}
\resdef{CfStopAltExpSnap}{6.9}
\resdef{CfStopNullMinE}{2.6}
\resdef{CfStopNullMaxE}{23.2}
\resdef{CfNSim}{5,000}
\resdef{CfSday}{21}
\resdef{BndFinalMeanEFone}{0.324}
\resdef{BndFinalMeanEFoneRobust}{0.349}
\resdef{BndFinalMeanCase}{0.167}
\resdef{BndCrossEFone}{22.2}
\resdef{BndCrossCase}{22.5}
\resdef{BndMeanEFoneNeffEight}{0.146}
\resdef{BndMeanEFoneNeffTwenty}{0.240}
\resdef{BndCutEFoneNeffEight}{0.831}
\resdef{BndCutEFoneNeffTwenty}{0.578}
\resdef{KMWCiExcludedMax}{9}
\resdef{KMWCiExcludedTotal}{35}
\resdef{AccSpaNegN}{53}
\resdef{AccSpaOutN}{53}
\resdef{MCSECovNinetyFive}{0.22}
\resdef{SeedMain}{20261005}
\resdef{SeedAcc}{20261007}
}

\makeatletter
\newcommand{\suppdef}[2]{\expandafter\gdef\csname supp@#1\endcsname{#2}}
\newcommand{\suppref}[1]{\ifcsname supp@#1\endcsname\csname supp@#1\endcsname
  \else\textbf{??#1}\PackageWarning{results}{Supplement label `#1' unknown -- run make paper}\fi}
\makeatother
\suppdef{sec:s-spec}{S1}
\suppdef{tab:s-lit}{S1}
\suppdef{fig:s-shapes}{S1}
\suppdef{tab:s-example}{S2}
\suppdef{tab:s-examplefactors}{S3}
\suppdef{tab:s-boundary}{S4}
\suppdef{sec:s-oc}{S2}
\suppdef{tab:s-typeici}{S5}
\suppdef{tab:s-infocommon}{S6}
\suppdef{fig:s-typeI}{S2}
\suppdef{fig:s-power}{S3}
\suppdef{tab:s-cfgEFone}{S7}
\suppdef{tab:s-cfgEFtwo}{S8}
\suppdef{tab:s-cfgIFone}{S9}
\suppdef{tab:s-cfgIFtwo}{S10}
\suppdef{tab:s-gu3}{S11}
\suppdef{tab:s-oracle}{S12}
\suppdef{tab:s-pe}{S13}
\suppdef{tab:s-median}{S14}
\suppdef{tab:s-robust}{S15}
\suppdef{tab:s-pertEFone}{S16}
\suppdef{tab:s-pertEFtwo}{S17}
\suppdef{tab:s-pertIFone}{S18}
\suppdef{tab:s-pertIFtwo}{S19}
\suppdef{tab:s-interior}{S20}
\suppdef{tab:s-estimation}{S21}
\suppdef{tab:s-prior}{S22}
\suppdef{tab:s-neff}{S23}
\suppdef{tab:s-timing}{S24}
\suppdef{tab:s-wait}{S25}
\suppdef{tab:s-infofrac}{S26}
\suppdef{sec:s-accuracy}{S3}
\suppdef{tab:s-accuracy}{S27}
\suppdef{tab:s-accband}{S28}
\suppdef{sec:s-paths}{S3.1}
\suppdef{tab:s-paths}{S29}
\suppdef{sec:s-interval}{S3.2}
\suppdef{tab:s-interval}{S30}
\suppdef{sec:s-case}{S4}
\suppdef{tab:s-casefull}{S31}
\suppdef{tab:s-casezhao}{S32}
\suppdef{tab:s-casedrop}{S33}
\suppdef{tab:s-casecf}{S34}
\suppdef{tab:s-casereplay}{S35}
\suppdef{sec:s-computing}{S5}
}

\makeatletter
\RequirePackage{pdftexcmds}
\newcommand{\resrng}[2]{\ifnum\pdf@strcmp{\res{#1}}{\res{#2}}=0 \res{#1}\else\res{#1}--\res{#2}\fi}
\makeatother

\RequirePackage{xcolor}
\newif\ifrevmarks \revmarkstrue

\newtheorem{proposition}{Proposition}
\newcommand{\Beta}{\mathrm{Beta}}
\newcommand{\Sbar}{\bar S}
\newcommand{\neff}{n_{\mathrm{eff}}}
\newcommand{\neffp}{n_{\mathrm{eff}}^{+}}
\newcommand{\data}{\mathcal{D}}
\newcommand{\pct}{\%}
\newcolumntype{L}[1]{>{\raggedright\arraybackslash}p{#1}}

\title{BOP2-KM: Bayesian optimal phase II monitoring of a landmark survival probability with partial
follow-up}
\author[1,*]{Kentaro Takeda}
\author[2]{Jun Takeda}
\author[2]{Gosuke Homma}
\author[3]{Atsuki Hashimoto}
\affil[1]{Quantitative Sciences and Evidence Generation, Astellas Pharma Global Development Inc., Northbrook, Illinois, U.S.A.}
\affil[2]{Quantitative Sciences and Evidence Generation, Astellas Pharma Inc., Tokyo, Japan}
\affil[3]{Quantitative Sciences and Evidence Generation, Astellas Pharma Europe Ltd, Addlestone, U.K.}
\affil[*]{Corresponding author; email: kentaro.takeda@astellas.com}
\date{}

\begin{document}
\maketitle

\begin{abstract}
Single-arm phase II oncology trials often take a landmark survival probability as the primary
endpoint. Treated as binary, it forces an interim analysis
either to wait, usually with accrual suspended, or to ignore the partial follow-up of patients at risk;
monitoring a median or a hazard ratio instead changes the estimand. We propose BOP2-KM, a Bayesian
optimal phase II (BOP2) design that monitors the landmark probability. Under a
Dirichlet-process prior centered on a smooth survival curve, the posterior of the landmark probability
is a finite product of beta variables with explicit moments, giving a moment-matched decision statistic
and information fraction; the design reduces to binary BOP2 once all patients have reached the
landmark. In a redesign of a published sarcoma trial (10\pct\ versus 25\pct\ six-month progression-free
survival), BOP2-KM matched the Simon design's power with one
more patient and no accrual suspension; replayed on the published data with reconstructed
enrollment dates, it continued at its scheduled interim analysis in every reconstruction, where the
Simon design had to wait for the data to mature. Across
nine simulated hazard shapes its type I error rate stayed near the nominal 10\pct\
(\resrng{BKMTIEminEFtwo}{BKMTIEmaxEFtwo}\pct), whereas adapted designs monitoring a median or
a hazard ratio reached \res{ZhouTIEmaxEFtwo}\pct\ and one monitoring the landmark under a constant hazard
\res{WCRTIEmaxEFtwo}\pct. With a final analysis after complete follow-up and no dropout, the
type I error rate has a binomial bound whatever the hazard shape; with dropout, calibration under the
anticipated dropout rate is an effective remedy.
\end{abstract}

\noindent\textbf{Keywords:} Bayesian optimal phase II design; Dirichlet process; interim monitoring;
landmark survival probability; nonparametric Bayes; single-arm trial.

\section{Introduction}\label{sec:intro}

A phase II trial of oral cyclophosphamide and sirolimus in advanced sarcoma took the six-month
progression-free survival rate as its primary endpoint, with 10\pct\ deemed uninteresting and 25\pct\
worth further study, and used Simon's MiniMax design \citep{simon1989}: 24 patients in the first stage,
continuation if at least three of them were progression-free at six months, and 47 patients in all
\citep{zhao2012decision}. Because the endpoint was treated as binary, the first-stage decision could not
be made until enough patients had been followed for six months, and accrual was suspended for about two
months while the data matured. The patients enrolled earlier, some of them already progression-free for
four or five months, carried information about the six-month rate that the design could not use. We
propose a design that uses it, and that becomes the ordinary binary design once every patient has
reached six months.

The landmark survival probability $\theta=S(\tau)$ is a standard primary endpoint of single-arm
phase II oncology trials (six-month progression-free survival in recurrent glioblastoma is another
example \citep{wong1999glioma,lamborn2008pfs,ballman2007pfs6}): interpretable, model-free and
comparable with historical rates. The difficulty is operational: a patient contributes to a binary
analysis only after the event or after $\tau$ of follow-up, so an interim analysis must either wait or
ignore the partial follow-up of patients still at risk.

The Bayesian optimal phase II (BOP2) design \citep{zhou2017bop2} stops for futility when the posterior
probability that the treatment is not promising exceeds a boundary that tightens as information accrues,
with two boundary parameters calibrated by simulation to control the type I error rate while maximizing
power. Its extensions to time-to-event endpoints monitor a median under an exponential model
\citep{zhou2020bop2tte} or a piecewise exponential model \citep{qing2023pe}, or a hazard ratio under
proportional hazards with event-driven analyses \citep{li2025bop2e}; the designs of
\citet{wu2020twostage,wu2021bayes} are likewise parametric. The time-to-event BOP2 (TOP) design
\citep{lin2020top} and the safety monitoring of \citet{martens2026titesafety} weight pending patients by
their follow-up in an approximate binomial likelihood, and \citet{pan2026wcr} monitor $S(\tau)$ through an
exponential working likelihood restricted to $[0,\tau]$. In all of these the posterior probability that
drives the decisions is a model-based quantity or a landmark probability computed under a working model.
Under nonconstant hazards a median or a hazard ratio is no longer equivalent to the landmark probability,
and a design calibrated under the working model can have a type I error rate well above its nominal level
on the landmark scale.

Nonparametric Bayesian monitoring of survival endpoints has a long history (Supplementary
Table~\suppref{tab:s-lit}): Dirichlet-process priors fitted by data augmentation or Gibbs sampling
\citep{follmann1999,rosner2005}, a beta-mixture approximation to the posterior of a landmark
probability \citep{cheung2002monitoring}, and the two-stage design of \citet{zhao2012decision} for
$S(t_0)$ with a gamma-process prior on the cumulative hazard \citep{kalbfleisch1978}, Gibbs sampling
and decision-theoretic stopping rules, of which the sarcoma trial above is the example. Frequentist
two-stage and group sequential designs for survival at a fixed time
\citep{case2003design,wu2014groupseq,zhou2023singlearm} target the landmark probability but provide
neither a posterior probability nor a BOP2-type boundary. The posterior results on which BOP2-KM rests
are classical: a Dirichlet-process prior on the survival function \citep{ferguson1973} is neutral to
the right \citep{doksum1974}, its posterior under right censoring is explicit
\citep{susarla1976,ferguson1979}, and it is a special case of the beta process \citep{hjort1990} and
the beta-Stacy process \citep{walker1997}. Our contribution is the design built on them, which
differs from the designs above in four respects: the posterior of $S(\tau)$ under right censoring is
a finite product of beta variables, computable without Markov chain Monte Carlo or a time grid; it
reduces exactly to the binary BOP2 posterior when follow-up is complete; the boundary is the
calibrated multi-look BOP2 boundary with an information fraction derived from the posterior; and, when
the final analysis waits for complete follow-up without dropout, the type I error rate has a
shape-free binomial bound, although the bound may exceed the nominal level. We evaluate the design
against adaptations of parametric, Kaplan--Meier and TOP-type designs over nine hazard shapes, with
dropout and misspecified accrual, and illustrate it by redesigning the sarcoma trial and replaying its
monitoring on the published patient-level data. Section~\ref{sec:methods} presents the design,
Section~\ref{sec:simulation} the simulation study, Section~\ref{sec:case} the sarcoma redesign and
Section~\ref{sec:discussion} practical recommendations and limitations; proofs are in \ref{app:proofs} at the end of this article and
additional results in the Supplementary Material.

\section{Methods}\label{sec:methods}

\subsection{Setting, estimand and prior}\label{sec:setting}

A single-arm trial enrolls at most $N$ patients at calendar times $e_1\le\cdots\le e_N$, independent of
the event times. Patient $i$ has event time $T_i$, measured from enrollment, with survival function
$S(t)=\Pr(T_i>t)$, independently across patients, and dropout time $G_i$ independent of $T_i$; we assume
$\Pr(T_i=0)=0$. At calendar time $w$ each enrolled patient ($e_i\le w$) has potential censoring time
$C_i=\min(G_i,w-e_i)$ and contributes $X_i=\min(T_i,C_i)$ and $\delta_i=1\{T_i\le C_i\}$; the data at
$w$ are $\data=\{(X_i,\delta_i):e_i\le w\}$. The estimand is $\theta=S(\tau)$, and the trial tests
$H_0:\theta\le s_0$ against $H_1:\theta>s_0$, with the design alternative $\theta=s_1>s_0$ used for
calibration. The shape of $S$ is a nuisance.

Let $\Sbar$ be a continuous survival function with $\Sbar(0)=1$, strictly decreasing on $[0,\tau]$, with
$0<\Sbar(\tau)<1$, and let $\nu>0$. We place a Dirichlet-process prior \citep{ferguson1973} with
precision $\nu$ and base distribution $1-\Sbar$ on $1-S$. For any grid $0=u_0<u_1<\cdots<u_M\le\tau$ the
conditional survival probabilities $\pi_m=S(u_m)/S(u_{m-1})$ are then independent with
\begin{equation}\label{eq:prior}
  \pi_m\sim\Beta\bigl(\nu\Sbar(u_m),\ \nu\{\Sbar(u_{m-1})-\Sbar(u_m)\}\bigr),\qquad m=1,\dots,M,
\end{equation}
which expresses the neutrality to the right of the Dirichlet process \citep{doksum1974}; in the notation
of \citet{hjort1990} it is the beta process with mean cumulative hazard $-\log\Sbar$ and concentration
$\nu\Sbar$. The Dirichlet-process formulation \eqref{eq:prior} and the beta-process formulation are two
descriptions of one prior; everything below uses only \eqref{eq:prior}, which follows from the defining property of the
Dirichlet process that the probabilities of any finite partition of the time axis are jointly
Dirichlet \citep{ferguson1973}. The prior has two interpretable inputs, the prior guess $\Sbar$ and the precision $\nu$, a prior
sample size. A raw historical Kaplan--Meier curve cannot serve as $\Sbar$ (where it is flat the second
beta parameter in \eqref{eq:prior} is zero); historical information enters through a smooth, strictly
decreasing curve fitted to it, fixed before the calibration (Section~\ref{sec:rule}).

Applied to the partition $\{[0,\tau],(\tau,\infty)\}$, the definition of the Dirichlet process
gives the prior of the landmark probability,
\begin{equation}\label{eq:landmarkprior}
  \theta=S(\tau)\sim\Beta\bigl(\nu\bar s,\ \nu(1-\bar s)\bigr),\qquad \bar s=\Sbar(\tau),
\end{equation}
whatever the shape of $\Sbar$ on $[0,\tau]$ (it is \eqref{eq:prior} with the single grid point
$u_1=\tau$; Appendix~A).
By default we take $\nu=1$ and $\Sbar(t)=s_0^{t/\tau}$, that is, exponential survival with hazard
$-\log s_0/\tau>0$ and $\Sbar(\tau)=s_0$, so that $\theta\sim\Beta(s_0,1-s_0)$ a priori: the
prior mean is the null value and the prior carries the information of one patient. Sensitivity to $\nu$
and $\Sbar$ is reported in Supplementary Section~\suppref{sec:s-oc}.

\subsection{Posterior}\label{sec:posterior}

Patients enrolled at the time of the analysis ($X_i=0$) carry no information and are excluded. Let
$0=c_0<c_1<\cdots<c_K<c_{K+1}=\tau$, where $c_1,\dots,c_K$ are the distinct censoring times in
$(0,\tau)$ ($K=0$ if there are none). For $k=0,\dots,K$ let $R_k=\#\{i:X_i>c_k\}$ be the number of
patients known to be event-free at $c_k$ and $d_k=\#\{i:\delta_i=1,\ c_k<X_i\le c_{k+1}\}$ the number of
events in $(c_k,c_{k+1}]$; events tied with a censoring time precede it.

\begin{proposition}[Reduction to binary BOP2]\label{prop:binary}
If no patient is censored before $\tau$, that is, every patient in $\data$ has had the event by $\tau$
or has been followed to $\tau$, then $\theta\mid\data\sim\Beta\bigl(\nu\bar s+y,\ \nu(1-\bar s)+x\bigr)$,
where $x$ is the number of patients with an event at or before $\tau$ and $y=n-x$ the number known to be
event-free at $\tau$. This is the posterior of the binary BOP2 design with response ``event-free at
$\tau$'' and prior $\Beta(\nu\bar s,\nu(1-\bar s))$.
\end{proposition}

\begin{proposition}[Finite-product posterior]\label{prop:post}
Suppose that the potential censoring times $C_i$ are independent of the event times and of $S$. Then
\begin{equation}\label{eq:post}
  \theta\mid\data \overset{d}{=} \prod_{k=0}^{K} Z_k,\qquad Z_k\sim\Beta(a_k,b_k)\ \text{independent},
\end{equation}
with $a_k=\nu\Sbar(c_{k+1})+R_k-d_k$ and $b_k=\nu\{\Sbar(c_k)-\Sbar(c_{k+1})\}+d_k$; hence
$E(\theta\mid\data)=\prod_k a_k/(a_k+b_k)$ and
$E(\theta^2\mid\data)=\prod_k a_k(a_k+1)/\{(a_k+b_k)(a_k+b_k+1)\}$.
\end{proposition}

The cut points $c_k$ and the counts $R_k$ and $d_k$ are computed from the observed data $\data$;
they are not unknown quantities. Proposition~\ref{prop:binary} is the case $K=0$: without censoring before $\tau$ the data inform $S$
only through the numbers event-free and not event-free at $\tau$, a binomial likelihood for
$\theta$, to which the beta prior \eqref{eq:landmarkprior} is conjugate. With censoring the
posterior factorizes over the intervals between consecutive censoring times, and each factor is the
beta distribution of the conditional survival probability over that interval, updated by the number
at risk and the number of events in it (Appendix~A). Conditioning on the censoring times needs only
the independence of the potential censoring times from the event times and from $S$, under which the
censoring mechanism factors out of the likelihood, exactly as for the Kaplan--Meier estimator;
informative censoring is outside the scope of the design. Only the numbers of events between
consecutive censoring times enter \eqref{eq:post}, not the exact event times, and nothing is lost
thereby: given the censoring times, $(c_k,R_k,d_k)_k$ is a sufficient summary for $S(\tau)$ (Appendix~A,
Step~2), just as the Kaplan--Meier estimate of $S(\tau)$ depends only on the order of the events and
censorings; the exact times are informative about $S(t)$ at other $t$, which the design does not
monitor. With information-driven analyses the analysis time
depends on the data observed before it, but the decision to analyze is a function of the observed
history, which factors out of the likelihood, so the posterior given $\data$ is again \eqref{eq:post}
(Appendix~A). The posterior mean is the estimator of \citet{susarla1976}; as $\nu\to0$ it converges to the
Kaplan--Meier estimate \citep{kaplan1958} of $S(\tau)$ whenever some patient remains under observation
after the last censoring time before $\tau$ ($R_K>0$), which gives the design its name. If $R_K=0$, as at
early interim analyses when no patient has reached $\tau$, the last factor $Z_K$ has $a_K=\nu\Sbar(\tau)$
and $d_K=0$ and is not updated by the data: beyond the longest follow-up the posterior is a prior
extrapolation with the shape of $\Sbar$. The posterior is an explicit finite product with
explicit moments, but the exact posterior probability $P_{\mathrm{exact}}=\Pr(\theta\le s_0\mid\data)$
has no closed form and is approximated as follows; BOP2-KM is thus the exact counterpart of the
approximate posterior of \citet{cheung2002monitoring}, with an approximate statistic.

\subsection{Decision statistic and effective sample size}\label{sec:stat}

The decision statistic approximates $P_{\mathrm{exact}}$ by the beta distribution with the exact
posterior mean $\mu$ and variance $V$ of Proposition~\ref{prop:post}:
\begin{equation}\label{eq:stat}
  P=F_{\Beta}\bigl(s_0;\ \mu\eta,\ (1-\mu)\eta\bigr),\qquad \eta=\frac{\mu(1-\mu)}{V}-1,
\end{equation}
where $F_{\Beta}(\cdot\,;a,b)$ is the distribution function of $\Beta(a,b)$. The design is defined by
\eqref{eq:stat}, and because calibration and evaluation use the same statistic, its operating
characteristics are those of the design as defined, however accurately $P$ approximates
$P_{\mathrm{exact}}$. By Proposition~\ref{prop:binary}, $P=P_{\mathrm{exact}}$ whenever no patient is
censored before $\tau$, in particular at a final analysis after complete follow-up. Across \res{AccNStates} simulated posterior states at interim and final analyses, the mean
absolute difference from a Monte Carlo estimate of $P_{\mathrm{exact}}$ was \res{AccBetaMean}, with a
maximum of \res{AccBetaMax} at an interim analysis with $\neff=\res{AccBetaMaxNeff}$; the larger
discrepancies tended toward futility. Replacing $P$ by a Monte Carlo estimate of $P_{\mathrm{exact}}$
under the same boundaries changed the trial outcome in at most \res{PathDifferMax}\pct\ of trials
(Supplementary Section~\suppref{sec:s-accuracy}). We recommend reporting $P_{\mathrm{exact}}$, estimated by sampling
from \eqref{eq:post}, alongside $P$ at an actual interim analysis.

\begin{proposition}[Effective sample size]\label{prop:neff}
Define $\neff=\eta-\nu$ with $\eta$ as in \eqref{eq:stat}. Under the condition of
Proposition~\ref{prop:binary}, $\neff=n=x+y$, the number of patients with known status at $\tau$.
\end{proposition}

Outside that condition $\neff$ is a design quantity, the precision of the moment-matched beta
distribution minus the prior precision, not a number of patients, and it has no general
interpretation as a prior effective sample size \citep{morita2008ess}. It can be negative (with the
default prior, a single patient censored event-free at $\tau/2$ gives $\neff=-1/23$, because the factor
beyond the follow-up is U-shaped), it is not guaranteed to be at most the number of patients, and it
need not increase with calendar time: followed weekly in simulated trials, it was negative at some
week in \resrng{NeffAnyNegMin}{NeffAnyNegMax}\pct\ of trials and, after first reaching $N/3$, fell
below $N/3$ again in \resrng{NeffFallBackMin}{NeffFallBackMax}\pct\ (Supplementary
Section~\suppref{sec:s-oc}). Unlike the weighted sample size of TOP \citep{lin2020top}, which is
monotone, it therefore requires a rule, specified in advance, for how it defines an analysis
(Section~\ref{sec:rule}); the design uses $\neffp=\max(\neff,0)$.

\subsection{Decision rule, calibration and timing}\label{sec:rule}

Interim analyses $j=1,\dots,J-1$ and the final analysis $J$ take place at calendar times defined below.
With information fraction $t_j=\min(n^{+}_{\mathrm{eff},j}/N,1)$ at analysis $j$, the trial stops for
futility at interim analysis $j$ if $P_j>1-\lambda t_j^{\gamma}$, and at the final analysis declares the
treatment promising if $P_J<1-\lambda$. This is the BOP2 boundary \citep{zhou2017bop2} with the binomial
information fraction $n/N$ replaced by $\neffp/N$; when $t_j=0$ and $\gamma>0$ the cutoff is $1$ and the
trial cannot stop; for $\gamma=0$ we set $0^0=1$, so the cutoff is $1-\lambda$ at every analysis. There is no stopping for efficacy, and the futility rule is
binding. The parameters $(\lambda,\gamma)$ are chosen on the grid $\lambda\in\{0.500,0.505,\dots,0.995\}$,
$\gamma\in\{0,0.05,\dots,\gamma_u\}$ with $\gamma_u=1$ ($\gamma_u=3$ as a sensitivity analysis): among
the pairs whose type I error rate under the calibration scenario does not exceed $\alpha$, the one with
the largest power under the design alternative, with ties broken by the smaller expected sample size
under $H_0$, then the smaller $\lambda$ and $\gamma$. The calibration scenario assumes the design accrual
rate, no dropout and exponential survival, and uses simulated trials independent of those used for
evaluation. The design is optimal only within this boundary family and grid.

\begin{figure}[t]
\centering
\includegraphics[width=\textwidth]{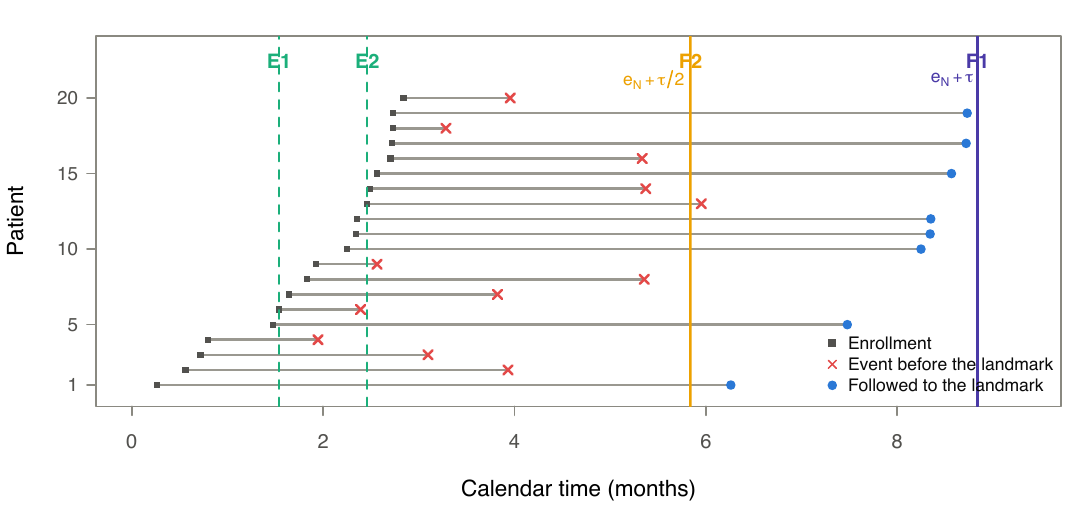}
\caption{Schematic of the analysis times in one trial (illustrative data, $N=20$). Each line is a
patient from enrollment to the event or to the landmark $\tau$. E1 and E2: enrollment-driven interim
analyses; F2 and F1: final analyses at $e_N+\tau/2$ and $e_N+\tau$. Patients still under observation at
an analysis contribute their partial follow-up through Proposition~\ref{prop:post}.}
\label{fig:timeline}
\end{figure}

We consider two interim schedules with two interim analyses each, and two final analyses
(Figure~\ref{fig:timeline}): enrollment-driven interim analyses (E) when $\lfloor N/3\rfloor$ and
$\lfloor 2N/3\rfloor$ patients have been enrolled; information-driven interim analyses (I) at the first
weekly monitoring time at which $\neffp$ of BOP2-KM with the default prior reaches $N/3$ and the first at
which it reaches $2N/3$ (a later decrease does not cancel an analysis, so the schedule is uniquely
defined); a final analysis F1 at $e_N+\tau$, when every patient has been followed to $\tau$; and a final
analysis F2 at $e_N+\tau/2$, before the last patients reach the landmark. Accrual is never suspended.
An interim analysis not triggered before the final analysis is skipped. In the sarcoma redesign we also
use a single interim analysis at the first-stage size of the Simon design (S).

\begin{figure}[t]
\centering
\includegraphics[width=\textwidth]{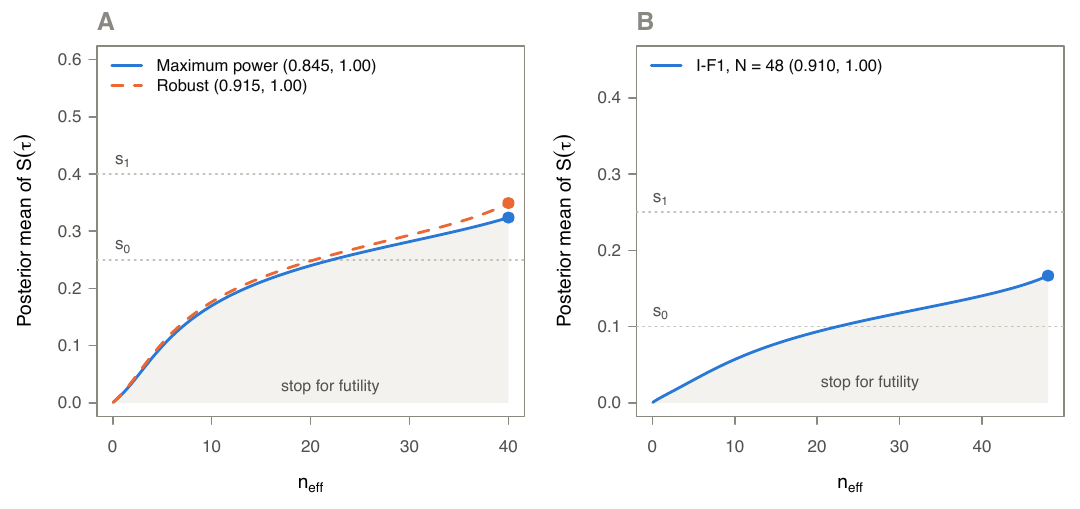}
\caption{Decision boundary on the scale of the posterior mean of $S(\tau)$, shown for
$\neff\ge0$: the trial stops at an interim analysis if the point $(\neff,\text{posterior mean})$ lies
below the curve, and the treatment is promising at a final analysis with complete follow-up if the
posterior mean is above the dot at $\neff=N$. A: base configuration ($s_0=0.25$, $s_1=0.40$, $N=40$),
E-F1 with the maximum-power and the robust calibration ($\lambda$, $\gamma$ in parentheses). B:
sarcoma redesign ($s_0=0.10$, $s_1=0.25$, $N=48$), I-F1. At $\neff\le0$ the trial cannot stop
($\gamma>0$).}
\label{fig:boundary}
\end{figure}

The rule can be displayed on the scale of the estimand. The matched distribution is
$\Beta(\mu\eta,(1-\mu)\eta)$ with $\eta=\neff+\nu$ ($\neff$ untruncated), and for fixed $\eta$ the
statistic $P$ is strictly decreasing in the posterior mean $\mu$, so a cutoff $c\in(0,1)$ corresponds
to a threshold $m^*(\eta,c)$ solving $F_{\Beta}\{s_0;m^*\eta,(1-m^*)\eta\}=c$: the interim rule
$P_j>c_j$, $c_j=1-\lambda t_j^{\gamma}$, is equivalent to $\mu_j<m^*(\eta_j,c_j)$, and the final rule
$P_J<1-\lambda$ to $\mu_J>m^*(\eta_J,1-\lambda)$; when $c_j=1$ ($n_{\mathrm{eff},j}\le0$, $\gamma>0$) the
trial cannot stop. Figure~\ref{fig:boundary} shows the interim threshold for $\neff\ge0$ in the base
configuration and the sarcoma redesign, with the final threshold at $\eta=N+\nu$ (complete follow-up;
with incomplete follow-up it is computed from the realized $\eta_J$), and Supplementary
Table~\suppref{tab:s-boundary} tabulates it. Because $\neff$ at an analysis is not fixed in advance,
the curve takes the place of the decision table of binary BOP2. With the maximum-power calibration of
the base configuration (E-F1), stopping requires a posterior mean below \res{BndMeanEFoneNeffEight} at
$\neff=8$ and below \res{BndMeanEFoneNeffTwenty} at $\neff=20$, and the threshold exceeds $s_0$ only
from $\neff=\res{BndCrossEFone}$ onwards: with little information, only a posterior mean well below the
null value stops the trial. The treatment is promising at the final analysis if
$\mu_J>\res{BndFinalMeanEFone}$, which with complete follow-up is ``at least $y^*=\res{BKMYstarEFone}$
of $N=40$ patients event-free at $\tau$''.

\subsection{A shape-free bound on the type I error rate}\label{sec:bound}

\begin{proposition}[Binomial bound]\label{prop:bound}
Suppose that a trial that is not stopped for futility enrolls all $N$ patients, and that the final
analysis is performed when each of them has had the event by $\tau$ or has been followed to $\tau$, so
that no patient is censored before $\tau$ (in particular, no patient has dropped out). Let
$y^*=\min\{y\in\{0,\dots,N\}: F_{\Beta}(s_0;\,\nu\bar s+y,\,\nu(1-\bar s)+N-y)<1-\lambda\}$, with
$y^*=N+1$ if the set is empty. Then, for every survival function with $S(\tau)\le s_0$, every accrual
process independent of the event times and every interim schedule and futility rule that uses only
data observed up to the interim analysis,
\[
  \Pr(\text{declare promising})\ \le\ B(\lambda)=\sum_{y=y^*}^{N}\binom{N}{y}s_0^{\,y}(1-s_0)^{N-y}.
\]
\end{proposition}

The bound holds because the final decision depends on the data only through the number $y$ of
patients event-free at $\tau$ (Proposition~\ref{prop:binary}), $y$ is binomial whatever the shape of
$S$, and futility stopping can only lower the probability of declaring the treatment promising. It
applies to every design whose final rule is the binary rule, including TOP with the F1 final analysis
and the Simon design. Two caveats are essential. First, the calibration controls the type I error
rate of the whole design, which futility stopping makes smaller than $B(\lambda)$, so the
maximum-power $\lambda$ may have $B(\lambda)>\alpha$ (\res{BKMBoundEFone}\pct\ in the base
configuration; above $\alpha=10\pct$ in \res{BKMBoundOverAlphaN} of \res{BKMBoundN} F1 designs), and
because $y^*$ is an integer the next attainable value can be far below $\alpha$. A \emph{robust}
calibration restricts the grid to $B(\lambda)\le\alpha$ and guarantees the level under any shape
when the conditions of the proposition hold, at a cost in power
(\res{BKMPowExpEvalEFoneRobust}\pct\ instead of \res{BKMPowExpEFone}\pct). Second, the bound is lost
as soon as a patient is censored before $\tau$ at the final analysis (dropout, or an earlier final
analysis): the final statistic then varies continuously and trials with $y^*-1$ event-free patients
can cross the cutoff. Counting patients censored before $\tau$ as events at the final analysis
restores the bound at a large cost in power; calibrating under the anticipated dropout is the
practical remedy (Section~\ref{sec:res-dropout}).

\subsection{Designing a trial with BOP2-KM}\label{sec:workflow}

The inputs are $\tau$, $s_0$, $s_1$, the one-sided level $\alpha$ and the target power, the
expected accrual rate and dropout, the interim schedule (E, I or S) and the final analysis (F1 or
F2). (1) For each candidate $N$, simulate trials under $S(\tau)=s_0$ and $s_1$ with exponential
survival and the anticipated dropout, compute $P$ and $\neffp$ at every analysis, and search the
$(\lambda,\gamma)$ grid for the maximum-power pair at level $\alpha$; the whole $\lambda$ grid is
evaluated by sorting the per-trial statistics once (Supplementary Section~\suppref{sec:s-spec}), so a
scan of eleven sample sizes with \res{CaseNScan} trials per hypothesis is quick. (2) Take the smallest
$N$ whose calibrated power reaches the target and recalibrate it with more trials (\res{CaseNCal} in
our examples). (3) Evaluate the design under plausible hazard shapes, dropout and accrual rates, and
report $B(\lambda)$ if F1 is used. The sarcoma example gives $N=\res{CaseIFoneNstar}$ with
information-driven interim analyses and F1 (Section~\ref{sec:case}).

\paragraph{Algorithm 1 (analysis at calendar time $w$).}
\begin{enumerate}[nosep,leftmargin=*]
\item For each patient enrolled before $w$, record $X_i=\min(T_i,G_i,w-e_i)$ and $\delta_i=1$ if the
  event was observed at $X_i$, else $0$; patients with $X_i=0$ are excluded, and a patient with
  $X_i\ge\tau$ and no event by $\tau$ is event-free at $\tau$.
\item Let $c_1<\cdots<c_K$ be the distinct $X_i$ of patients censored before $\tau$, $c_0=0$,
  $c_{K+1}=\tau$; for $k=0,\dots,K$ count $R_k=\#\{X_i>c_k\}$ and $d_k$, the events in $(c_k,c_{k+1}]$.
\item Compute $a_k$, $b_k$, $\mu$ and $V$ from Proposition~\ref{prop:post}, then $\eta$, $P$
  \eqref{eq:stat} and $\neffp=\max(\eta-\nu,0)$.
\item Stop for futility if $P>1-\lambda\{\min(\neffp/N,1)\}^{\gamma}$ at an interim analysis; declare
  the treatment promising if $P<1-\lambda$ at the final analysis. Report $\mu$, the 95\pct\ interval of
  $\Beta(\mu\eta,(1-\mu)\eta)$, $\neffp$, $P$ and, if desired, $P_{\mathrm{exact}}$ from draws of
  \eqref{eq:post}.
\end{enumerate}
A worked example is in Supplementary Tables~\suppref{tab:s-example}
and~\suppref{tab:s-examplefactors}. The protocol
should state the schedule rule (for I, the weekly computation of $\neffp$ and the first-crossing
rule), these reported quantities and the handling of dropout. The R package \texttt{bop2km}
implements the design (\texttt{bop2km\_calibrate}, \texttt{bop2km\_oc}) and the analysis
(\texttt{bop2km\_posterior}, \texttt{bop2km\_decide}), with helpers for the prior, the boundary of
Figure~\ref{fig:boundary} and $B(\lambda)$, and reproduces the simulated trials of this article for a
given seed (data availability statement). Which variant to use in which situation is summarized in
Table~\ref{tab:guide} (Section~\ref{sec:discussion}).

\section{Simulation study}\label{sec:simulation}

\subsection{Configurations, scenarios and comparators}\label{sec:comparators}

The base configuration has $s_0=0.25$, $s_1=0.40$, $\tau=6$ months, $N=40$, a design accrual rate of
four patients per month and $\alpha=0.10$; six other configurations change one feature each
($s_0=0.40$ or $0.20$ with $s_1=s_0+0.15$; $\tau=3$ or $12$; $N=30$ or $60$). Each scenario fixes
$S(\tau)$ at $s_0$ or $s_1$ and varies the shape of $S$ among nine families (Supplementary Figure~\suppref{fig:s-shapes}):
Weibull with shape $\kappa\in\{0.5,0.75,1,1.5,2\}$, log-normal ($\sigma=1$), a cure mixture with cure
fraction $S(\tau)/2$, a piecewise-constant hazard that triples at $\tau/2$ (late increase) and one that
falls to one third at $\tau/2$ (early high). Accrual is a Poisson process. In the base configuration we
also evaluate accrual at two or eight patients per month and exponential dropout with probability
$0.10$ or $0.20$ before $\tau$, none of which is used for calibration, and three median-matched
scenarios in which the median equals the null median of the exponential model.

All designs use the boundary $1-\lambda t^{\gamma}$, the same grid and calibration criterion, and are
evaluated on the same simulated patients at the same analysis times (Table~\ref{tab:comparators}); they
are adaptations of the published designs to this common framework, not reproductions, and differ in the
decision statistic and the information fraction $t$. The piecewise exponential designs ask whether a
more flexible parametric working model for the landmark reduces the dependence on the shape; they are
particular implementations, with equal intervals, conjugate priors and our calibration, and not the
original design of \citet{qing2023pe}. The hazard is constant on each of $K$ equal intervals of
$[0,\tau]$ with independent gamma priors whose means equal the null hazard and whose total prior exposure
equals $\nu\tau$; this matches the prior mean of the hazard, not of the landmark, whose prior mean is
$\res{PEPriorMeanS}$ rather than $s_0$ (Supplementary Section~\suppref{sec:s-spec}). The statistic is
$\Pr\{H(\tau)\ge-\log s_0\mid\data\}$, where $H(\tau)=-\log S(\tau)$ is a sum of independent gamma
variables a posteriori; its tail probability is computed by a saddlepoint approximation whose accuracy
under these priors was checked against Monte Carlo evaluation, including states with little or no
exposure in the later intervals (maximum absolute error \res{PEAccDefaultMax}; Supplementary
Section~\suppref{sec:s-spec}). A variant with diffuse $\mathrm{Gamma}(0.01,0.01)$ priors is reported in the supplement
only, as a reference implementation: in states with an interval without exposure the same
approximation failed, so its operating characteristics are not used in the comparison.

\begin{table}[t]
\centering
\caption{Designs compared. All use the boundary $1-\lambda t^{\gamma}$ with the maximum-power
calibration; $P$ is the futility probability that is compared with the boundary and $t$ the
information fraction. The comparators are adaptations of published designs to this common framework.}
\label{tab:comparators}
\footnotesize
\setlength{\tabcolsep}{4pt}
\begin{tabular}{L{2.4cm}L{7.8cm}L{1.8cm}L{2.2cm}}
\toprule
Design & Statistic $P$ & $t$ & Reference \\
\midrule
BOP2-KM & \eqref{eq:stat}, Dirichlet-process posterior of $S(\tau)$ & $\neffp/N$ & this paper \\
KM Wald & $\Phi\{(g(\hat S)-g(s_0))/\mathrm{se}_g\}$, Kaplan--Meier $\hat S$, Greenwood standard
  error on the $g(s)=\log(-\log s)$ scale & Kaplan--Meier effective size$/N$ & \citet{zhou2023singlearm} \\
Exp-median & $\Pr(\text{median}\le\phi\mid\data)$, exponential model, inverse-gamma prior & $n/N$ &
  \citet{zhou2020bop2tte} \\
PH-HR & $\Pr(\psi\ge1\mid\data)$, $S=S_0^{\psi}$ with exponential $S_0(\tau)=s_0$, gamma prior; also
  its native event-driven schedule (D) & $n/N$; $d/d_{\max}$ & \citet{li2025bop2e} \\
Exp-landmark & $\Pr\{H(\tau)\ge-\log s_0\mid\data\}$, exponential likelihood restricted to $[0,\tau]$,
  gamma prior & $n/N$ & \citet{pan2026wcr} \\
Piecewise exp. & as Exp-landmark with $K=2$, 4 or 8 constant-hazard intervals, gamma priors (null
  mean, prior exposure $\nu\tau$) & $n/N$ (also $\neffp/N$) & \citet{qing2023pe} \\
TOP-type & beta posterior with pending patients weighted by follow-up$/\tau$ & $n/N$ &
  \citet{lin2020top} \\
Complete case & binary BOP2 on patients with known status at $\tau$ & known$/N$ & --- \\
Binary BOP2, accrual suspended & binary BOP2; accrual suspended at each interim analysis until all
  enrolled patients have known status & $n/N$ & \citet{zhou2017bop2} \\
\bottomrule
\end{tabular}
\end{table}

\subsection{Calibration, evaluation and Monte Carlo error}\label{sec:mc}

Each design was calibrated in each configuration on \res{NSimCalib} simulated trials per hypothesis
and evaluated on \res{NSimMain} independent trials per scenario (\res{PENSim} for the piecewise
exponential designs, which use the same patients); every scenario and replicate has its own
random-number stream, so differences between designs are paired. The Monte Carlo standard error of a
probability of declaring the treatment promising is \res{MCSETen} percentage points near 10\pct\ and
\res{MCSEEighty} near 80\pct. Differences between designs quoted in the text are computed from
unrounded values and can differ by $0.1$ point from the difference of the rounded entries in the
tables. We report this probability (type I error rate under $H_0$, power under
$H_1$), the probability of early termination (PET), the expected sample size (EN) and the expected
duration from the start of accrual to the decision. Additional analyses (calibration under dropout, a
midpoint final cutoff, the interior of $H_0$, estimation of $S(\tau)$, the weekly behavior of $\neff$,
the accuracy of $P$, and the full prior sensitivity) are described in Supplementary Sections~\suppref{sec:s-spec}--\suppref{sec:s-accuracy}.

\subsection{Robustness to the hazard shape}\label{sec:res-base}

\begin{figure}[p]
\centering
\includegraphics[width=\textwidth]{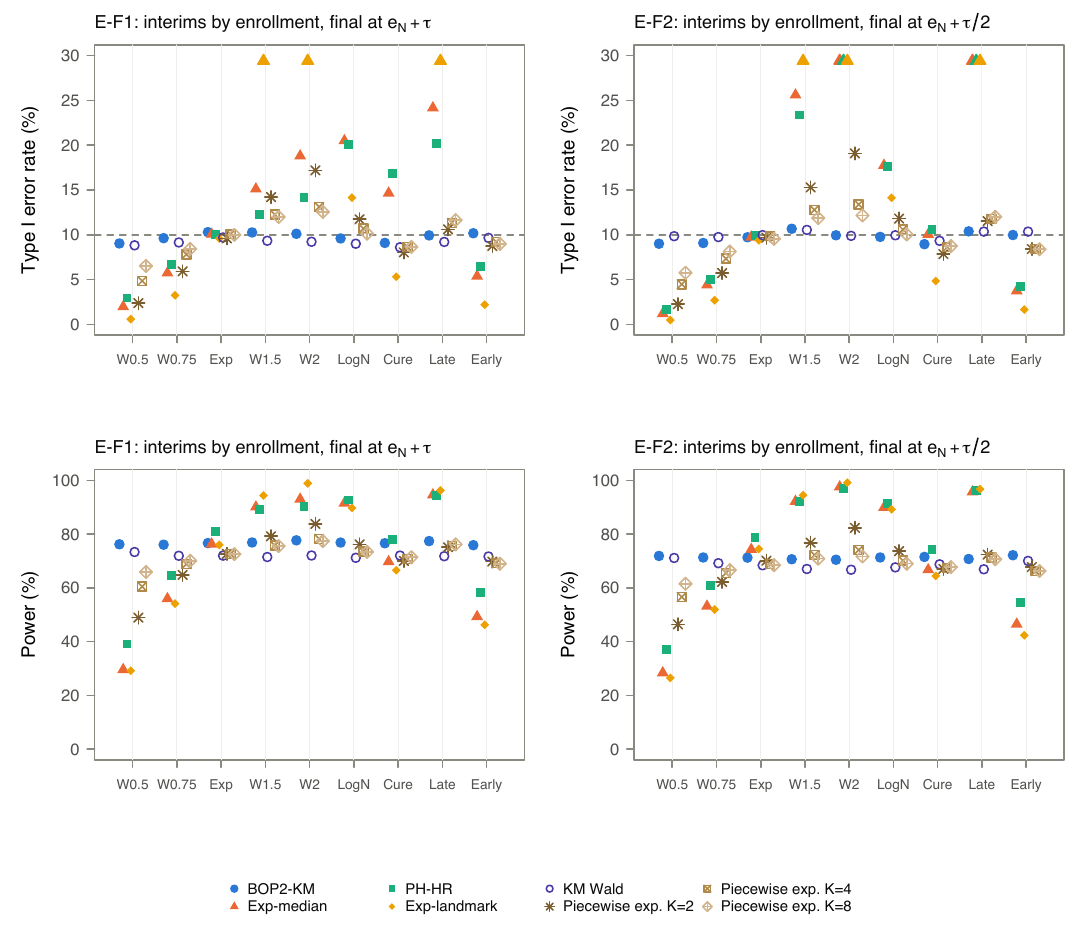}
\caption{Type I error rate (top; $S(\tau)=s_0=0.25$; dashed line at the nominal 10\%) and power
(bottom; $S(\tau)=s_1=0.40$) by survival shape in the base configuration with enrollment-driven interim
analyses and the final analysis at $e_N+\tau$ (left) or $e_N+\tau/2$ (right). Triangles at the top of
the upper panels mark type I error rates above 30\%. Shapes: Weibull with $\kappa=0.5,0.75$ (W0.5,
W0.75), exponential (Exp), Weibull with $\kappa=1.5,2$ (W1.5, W2), log-normal (LogN), cure mixture
(Cure), late hazard increase (Late) and early high hazard (Early). Because the type I error rates differ
under the same shapes, the lower panels are not a comparison of efficiency. The piecewise exponential
design with the information fraction of BOP2-KM, and the diffuse-prior reference implementation, are
in Supplementary Table~\suppref{tab:s-pe}.}\label{fig:ocpe}
\end{figure}

Table~\ref{tab:base} and Figure~\ref{fig:ocpe} summarize the base configuration. Across the nine
shapes the type I error rate of BOP2-KM ranged from \res{BKMTIEminEFone}\pct\ to
\res{BKMTIEmaxEFone}\pct\ with E-F1 and from \res{BKMTIEminEFtwo}\pct\ to \res{BKMTIEmaxEFtwo}\pct\
with E-F2 (I-F1: \resrng{BKMTIEminIFone}{BKMTIEmaxIFone}\pct; Monte Carlo standard error about
\res{MCSETen} points), with the 95\pct\ Monte Carlo interval entirely above 10\pct\ in
\res{BKMTIEciAboveN} of the \res{BKMTIEcellsN} combinations of shape and timing (Supplementary Table~\suppref{tab:s-typeici}):
near-nominal control under every shape studied, not control at 10\pct\ exactly. KM Wald was similarly
stable (\resrng{KMWTIEminEFtwo}{KMWTIEmaxEFtwo}\pct\ with E-F2). Over all seven configurations the
type I error rate of BOP2-KM stayed between \res{BKMTIEminCfgEFone}\pct\ and \res{BKMTIEmaxCfgEFtwo}\pct\
(Supplementary Tables~\suppref{tab:s-cfgEFone}--\suppref{tab:s-cfgIFtwo}), and the prior variants ($\nu\in\{0.1,0.5,2,5\}$, Weibull prior guesses,
$\Sbar(\tau)=(s_0+s_1)/2$) between \res{PriorTIEminEFone}\pct\ and \res{PriorTIEmaxEFone}\pct\ (E-F1;
Supplementary Table~\suppref{tab:s-prior}).

\begin{table}[t]
\centering
\caption{Operating characteristics in the base configuration ($\gamma_u=1$, maximum-power calibration
under exponential survival). TIE: type I error rate (\%); ``exp.'' is the exponential null scenario
evaluated on independent trials, and ``range'' is over the nine shapes. Power (\%) is under the
exponential alternative. PET$_0$ (\%), EN$_0$ and Duration$_0$ (months) are under the exponential
null. D (PH-HR): the native event-driven version of PH-HR. The piecewise exponential designs are in
Figure~\ref{fig:ocpe} and Supplementary Table~\suppref{tab:s-pe}.}\label{tab:base}
\small
\resizebox{\textwidth}{!}{
\begin{tabular}{llrrrrrrrr}
\toprule
Timing & Design & $\lambda$ & $\gamma$ & TIE (exp.) & TIE range & Power (exp.) & PET$_0$ & EN$_0$ & Duration$_0$ \\
\midrule
E-F1 & BOP2-KM & 0.845 & 1.00 & 10.3 & 9.0--10.3 & 76.6 & 23.5 & 36.3 & 13.7 \\
 & Exp-median & 0.810 & 1.00 & 10.1 & 2.0--24.2 & 76.3 & 65.8 & 26.7 & 8.7 \\
 & PH-HR & 0.875 & 1.00 & 10.0 & 2.9--20.2 & 81.0 & 56.7 & 29.7 & 10.0 \\
 & Exp-landmark & 0.890 & 1.00 & 9.6 & 0.6--56.5 & 76.0 & 58.0 & 28.9 & 9.7 \\
 & TOP-type & 0.845 & 1.00 & 9.7 & 6.1--10.5 & 76.3 & 38.0 & 33.7 & 12.1 \\
 & Complete case & 0.500 & 1.00 & 3.8 & 0.9--13.3 & 23.9 & 94.7 & 20.6 & 5.5 \\
 & KM Wald & 0.850 & 1.00 & 9.7 & 8.6--9.7 & 72.0 & 27.9 & 34.9 & 13.0 \\ \addlinespace
E-F2 & BOP2-KM & 0.885 & 0.90 & 9.7 & 8.9--10.7 & 71.2 & 28.0 & 35.6 & 11.0 \\
 & Exp-median & 0.820 & 1.00 & 9.7 & 1.2--45.2 & 74.3 & 66.4 & 26.6 & 7.6 \\
 & PH-HR & 0.880 & 1.00 & 9.9 & 1.7--40.2 & 78.8 & 57.0 & 29.7 & 8.7 \\
 & Exp-landmark & 0.895 & 1.00 & 9.4 & 0.5--66.7 & 74.5 & 58.2 & 28.9 & 8.5 \\
 & TOP-type & 0.900 & 0.90 & 9.7 & 4.4--21.0 & 74.7 & 45.3 & 32.3 & 9.7 \\
 & Complete case & 0.500 & 1.00 & 2.5 & 0.6--8.2 & 22.3 & 94.7 & 20.6 & 5.3 \\
 & KM Wald & 0.880 & 0.85 & 10.0 & 9.3--10.5 & 68.4 & 30.9 & 34.5 & 10.7 \\ \addlinespace
I-F1 & BOP2-KM & 0.845 & 1.00 & 10.3 & 9.2--10.3 & 77.0 & 61.7 & 37.1 & 11.9 \\
 & Exp-median & 0.785 & 1.00 & 10.0 & 1.6--26.6 & 79.9 & 85.5 & 33.6 & 9.4 \\
 & PH-HR & 0.840 & 1.00 & 10.2 & 1.9--25.2 & 81.2 & 84.6 & 34.2 & 9.6 \\
 & Exp-landmark & 0.870 & 1.00 & 9.8 & 0.6--59.9 & 76.9 & 85.8 & 34.1 & 9.5 \\
 & TOP-type & 0.845 & 1.00 & 9.0 & 5.6--10.3 & 74.9 & 77.8 & 35.6 & 10.5 \\
 & Complete case & 0.500 & 1.00 & 3.9 & 0.9--13.4 & 35.4 & 95.8 & 31.1 & 8.1 \\
 & KM Wald & 0.870 & 1.00 & 10.4 & 9.3--10.4 & 77.4 & 59.7 & 37.4 & 12.1 \\ \addlinespace
I-F2 & BOP2-KM & 0.885 & 0.80 & 9.9 & 9.1--10.6 & 71.7 & 68.3 & 36.4 & 10.3 \\
 & Exp-median & 0.805 & 1.00 & 9.8 & 1.3--46.5 & 77.9 & 86.7 & 33.5 & 8.9 \\
 & PH-HR & 0.855 & 0.95 & 9.8 & 1.4--44.9 & 79.2 & 85.9 & 34.0 & 9.1 \\
 & Exp-landmark & 0.875 & 0.90 & 9.8 & 0.5--69.0 & 75.6 & 86.5 & 33.8 & 9.0 \\
 & TOP-type & 0.885 & 1.00 & 10.0 & 4.8--21.7 & 74.9 & 82.1 & 35.3 & 9.6 \\
 & Complete case & 0.500 & 1.00 & 3.4 & 0.8--11.1 & 34.4 & 95.7 & 31.1 & 7.9 \\
 & KM Wald & 0.890 & 0.80 & 10.0 & 9.2--10.5 & 71.9 & 65.2 & 36.8 & 10.5 \\ \addlinespace
D (PH-HR) & PH-HR & 0.885 & 1.00 & 9.7 & 1.5--55.6 & 78.8 & 62.7 & 30.7 & 8.2 \\
\bottomrule
\end{tabular}
}
\end{table}

The designs built on a parametric working model were not stable: with E-F2 their type I error
rates ranged over shapes from \res{ZhouTIEminEFtwo}\pct\ to \res{ZhouTIEmaxEFtwo}\pct\ (Exp-median),
\res{LiWuTIEminEFtwo}\pct\ to \res{LiWuTIEmaxEFtwo}\pct\ (PH-HR; \res{LiWuTIEmaxD}\pct\ for the native
event-driven version) and \res{WCRTIEminEFtwo}\pct\ to \res{WCRTIEmaxEFtwo}\pct\ (Exp-landmark). The
direction follows from the working model: a constant hazard fitted to a decreasing hazard
underestimates $S(\tau)$, and to an increasing hazard overestimates it. Recalibrating each design
under the true shape, an oracle not available in practice, removed the excess type I error rate but
not the dependence of power on the shape (Supplementary Table~\suppref{tab:s-oracle}). TOP-type was
stable with F1, where it reduces to binary BOP2, but not with F2 (up to \res{TOPTIEmaxEFtwo}\pct), where
pending patients are weighted linearly in follow-up. These values refer to our adaptations of the
published designs.

Under the exponential alternative BOP2-KM had power \res{BKMPowExpEFone}\pct\ (E-F1) and
\res{BKMPowExpEFtwo}\pct\ (E-F2), varying little across shapes
(\resrng{BKMPowMinEFone}{BKMPowMaxEFone}\pct\ with E-F1). When its working model is correct, PH-HR was
more powerful (paired difference \res{BKMvLiWudPowEFone} points with E-F1, standard error
\res{BKMvLiWudPowSEEFone}): this is the price of not assuming a hazard shape. Compared with KM Wald on
the same trials, BOP2-KM had higher power with enrollment-driven interim analyses
(\res{BKMvKMWdPowEFone} points, standard error \res{BKMvKMWdPowSEEFone}, with E-F1) and practically the
same power with information-driven ones (\res{BKMvKMWdPowIFone} points with I-F1; Supplementary
Table~\suppref{tab:s-infocommon}), but with less early stopping under the null (PET$_0$
\res{BKMPETzeroEFone}\pct\ versus \res{KMWPETzeroEFone}\pct) and a longer trial, so it is not a uniform
gain in efficiency; with $\gamma_u=3$ the comparators gained power at the cost of less early
stopping (Supplementary Table~\suppref{tab:s-gu3}). Misspecified accrual mattered only with F2, where
fast accrual raised the type I error rate to \res{BKMTIEmaxAccFastEFtwo}\pct\ (E-F2, eight patients per
month) because fewer patients have reached $\tau$ at each analysis (Supplementary
Tables~\suppref{tab:s-pertEFone}--\suppref{tab:s-pertIFtwo}). At the final analyses the posterior mean
of $S(\tau)$ had absolute bias at most \res{BKMBiasMaxFtwo} percentage points and the 95\pct\ interval
had coverage between \res{BKMCovMinFone}\pct\ and \res{BKMCovMaxFtwo}\pct\ over the nine shapes, both
hypotheses and both final analysis times, whereas the model-based estimates were biased by up to
\res{WCRBiasMaxFtwo} points (Exp-landmark, F2; Supplementary Tables~\suppref{tab:s-estimation}
and~\suppref{tab:s-interval}).

\subsection{Landmark versus median, and flexible parametric models}\label{sec:res-estimand}

The median-matched scenarios show what happens when the median and the landmark probability disagree
(Supplementary Table~\suppref{tab:s-median}). Under a Weibull shape with $\kappa=0.5$ and the null median,
$S(\tau)=\res{MedStauWHalf}$ exceeds $s_0$: the treatment is promising on the landmark scale, and BOP2-KM
declared it so with probability \res{BKMMedWHalf}\pct\ (E-F2), whereas Exp-median did so with
probability \res{ZhouMedWHalf}\pct\ and PH-HR with probability \res{LiWuMedWHalf}\pct. When clinical
benefit is defined by $S(\tau)$, a design calibrated for the median under an exponential model answers a
different question.

The piecewise exponential implementations considered here did not remove the dependence on the shape
(Figure~\ref{fig:ocpe}; Supplementary Table~\suppref{tab:s-pe}). With E-F1 the design with $K=2$ intervals had type I
error rates from \res{PEtwoTIEminEFone}\pct\ (\res{PEtwoTIEminShapeEFone}) to
\res{PEtwoTIEmaxEFone}\pct\ (\res{PEtwoTIEmaxShapeEFone}), with $K=4$ from \res{PEfourTIEminEFone}\pct\
to \res{PEfourTIEmaxEFone}\pct, with $K=8$ from \res{PEeightTIEminEFone}\pct\ to
\res{PEeightTIEmaxEFone}\pct; the ranges with E-F2 were similar. Their power varied accordingly
(\resrng{PEtwoPowMinEFone}{PEtwoPowMaxEFone}\pct\ for $K=2$). A plausible mechanism, which we have
not isolated experimentally, is that under partial follow-up the later intervals carry little exposure,
so their hazards are pulled toward the prior, and because the boundary is calibrated under exponential survival the distribution of the statistic moves
with the shape. Giving the $K=4$ design the information fraction of BOP2-KM changed little
(\resrng{PEfourIkTIEminEFone}{PEfourIkTIEmaxEFone}\pct), so the difference from BOP2-KM lies in the
statistic rather than in the timing. These results concern the implementations evaluated; other
interval placements, priors or calibrations, including the original design of \citet{qing2023pe}, may
behave differently. BOP2-KM needs no choice of intervals and no prior for each of them, and it reduces
exactly to the binary design; the daily-grid beta process of \citet{pan2026bayeskm}, which has neither
property, behaved like BOP2-KM after calibration (Supplementary Table~\suppref{tab:s-prior}), so the lesson concerns the
estimand and the nonparametric treatment of the hazard, not the Dirichlet process as such.

\subsection{The bound, dropout and its remedies}\label{sec:res-dropout}

At the maximum-power $\lambda=\res{BKMLamCalEFone}$ for E-F1, the final analysis declares the treatment
promising when at least $y^*=\res{BKMYstarEFone}$ of the $N=\res{ConfigN}$ patients are event-free at
$\tau$, and $B(\lambda)=\res{BKMBoundEFone}\pct$; the simulated maximum over shapes,
\res{BKMTIEmaxEvalEFone}\pct, attains it. The robust calibration chose $\lambda=\res{BKMLamCalEFoneRobust}$
($y^*=\res{BKMYstarEFoneRobust}$, $B(\lambda)=\res{BKMBoundEFoneRobust}\pct$) with power
\res{BKMPowExpEvalEFoneRobust}\pct: with $N=\res{ConfigN}$ no value of $B(\lambda)$ between
\res{BKMBoundEFoneRobust}\pct\ and \res{BKMBoundEFone}\pct\ is attainable (Supplementary Table~\suppref{tab:s-robust}
gives $y^*$ and $B(\lambda)$ for both calibrations).

Dropout before $\tau$ raised the type I error rate of the F1 designs to \res{BKMTIEmaxDropTenEFone}\pct\
with 10\pct\ dropout and \res{BKMTIEmaxDropTwentyEFone}\pct\ with 20\pct\ (E-F1; KM Wald
\res{KMWTIEmaxDropTwentyEFone}\pct), but not that of the F2 designs
(\res{BKMTIEmaxDropTwentyEFtwo}\pct\ with E-F2). The increase arises at the final analysis: without
dropout the final statistic takes only $N+1$ values, and the calibrated cutoff
$1-\lambda=\res{BKMFinalCutEFone}$ lies just below \res{BKMFinalStatYmEFone}, the final statistic when
$y=\res{BKMYstarMinusOneEFone}$ patients are event-free; under dropout a trial with
\res{BKMYstarMinusOneEFone} known successes and some partial follow-up can fall below the cutoff and be
declared promising.
TOP-type reached \res{TOPTIEmaxDropTwentyEFone}\pct\ with 20\pct\ dropout (E-F1). Table~\ref{tab:dropout}
evaluates the remedies. Calibrating under the anticipated dropout kept the maximum type I error rate at
\res{BKMCalTenTIEmaxEFoneDropTen}\pct\ (10\pct\ assumed and observed) and
\res{BKMCalTwentyTIEmaxEFoneDropTwenty}\pct\ (20\pct), with power \res{BKMCalTenPowEFoneDropTen}\pct\
and \res{BKMCalTwentyPowEFoneDropTwenty}\pct, and misspecifying the dropout rate in either direction had
little effect; moving the final cutoff to the midpoint between the final statistics for $y^*-1$ and
$y^*$ changes nothing without dropout and kept the rate at \res{BKMMidTIEmaxEFoneDropTwenty}\pct\ with
20\pct\ dropout; the robust calibration limited it to \res{BKMRobustTIEmaxDropTwentyEFone}\pct. None of
these restores a guarantee under arbitrary shapes once patients are censored before $\tau$ at the
final analysis. In the interior of $H_0$ ($S(\tau)=0.20$ and $0.15$) the maximum type I error rate was
\res{BKMIntTIEmaxAll}\pct\ without and \res{BKMIntTIEmaxAllDrop}\pct\ with 20\pct\ dropout
(Supplementary Table~\suppref{tab:s-interior}).

\begin{table}[t]
\centering
\caption{BOP2-KM under dropout (base configuration, $\gamma_u=1$): maximum type I error rate over the
nine shapes and power under the exponential alternative (\%), by the dropout assumed in the
calibration and the dropout in the evaluation (exponential, probability of dropping out before
$\tau$). Midpoint final cutoff: the final cutoff placed between the final statistics for $y^*-1$ and
$y^*$ event-free patients, with the interim boundaries unchanged. For E-F2 the calibration under
20\pct\ dropout selected the same $(\lambda,\gamma)=(\res{BKMCalTwentyLamEFtwo},\res{BKMCalTwentyGamEFtwo})$ as
the calibration without dropout, so the two E-F2 rows coincide.}\label{tab:dropout}
\small
\resizebox{\textwidth}{!}{
\begin{tabular}{lllrrrrrr}
\toprule
& & & \multicolumn{2}{c}{No dropout} & \multicolumn{2}{c}{Dropout 10\%} & \multicolumn{2}{c}{Dropout 20\%} \\
\cmidrule(lr){4-5}\cmidrule(lr){6-7}\cmidrule(lr){8-9}
Timing & Calibration & Dropout assumed & max TIE & Power & max TIE & Power & max TIE & Power \\
\midrule
E-F1 & Maximum power & none & 10.3 & 76.6 & 13.1 & 79.0 & 13.6 & 78.1 \\
E-F1 & Maximum power, midpoint final cutoff & none & 10.3 & 76.6 & 10.5 & 75.6 & 10.8 & 74.1 \\
E-F1 & Maximum power & 10\% & 10.2 & 76.6 & 10.2 & 75.0 & 10.5 & 73.7 \\
E-F1 & Maximum power & 20\% & 10.1 & 76.0 & 9.9 & 74.3 & 10.4 & 73.0 \\
E-F1 & Robust & none & 5.6 & 66.6 & 7.2 & 69.1 & 7.3 & 67.3 \\
E-F1 & Robust, midpoint final cutoff & none & 5.6 & 66.6 & 5.9 & 65.7 & 5.9 & 63.2 \\
I-F1 & Maximum power & none & 10.3 & 77.0 & 13.0 & 79.5 & 13.6 & 78.9 \\
I-F1 & Maximum power & 20\% & 10.2 & 76.6 & 10.0 & 75.1 & 10.2 & 73.9 \\
E-F2 & Maximum power & none & 10.7 & 71.2 & 10.8 & 69.7 & 10.6 & 67.4 \\
E-F2 & Maximum power & 20\% & 10.7 & 71.2 & 10.8 & 69.7 & 10.6 & 67.4 \\
\bottomrule
\end{tabular}
}
\end{table}

\subsection{Waiting for complete follow-up}\label{sec:res-wait}

Binary BOP2 that suspends accrual at each interim analysis until all enrolled patients have known
status at $\tau$ is the trialist's alternative. Calibrated in the same way, its type I error rate does
not depend on the shape, and its power under the exponential alternative was \res{WaitPow}\pct, similar
to that of BOP2-KM with E-F1. Because each of its interim analyses uses complete information, it stopped
more often under the null (PET$_0$ \res{WaitPETzero}\pct) and enrolled fewer patients (EN$_0$
\res{WaitENzero} versus \res{BKMENzeroEFone}), but the pauses made it longer: \res{WaitDurzero} versus
\res{BKMDurzeroEFone} months under the null and \res{WaitDurone} versus \res{BKMDuroneEFone} months under
the alternative (Supplementary Table~\suppref{tab:s-wait}). BOP2-KM exchanges a larger expected sample size under the
null for a shorter trial, particularly when the treatment works; neither design dominates.

\subsection{Effective sample size and information-driven interim analyses}\label{sec:res-timing}

Information-driven interim analyses shortened the trial but did not reduce the expected sample size.
With I-F1 the probability of early termination under the exponential null was \res{BKMPETzeroIFone}\pct\
against \res{BKMPETzeroEFone}\pct\ with E-F1 and the expected duration \res{BKMDurzeroIFone} against
\res{BKMDurzeroEFone} months, but EN$_0$ was \res{BKMENzeroIFone} against \res{BKMENzeroEFone}: the first
information-driven interim analysis took place at month \res{TimCalOneIFone} on average, when
\res{TimNOneIFone} patients had been enrolled, and \res{TimStopAfterAccIFone}\pct\ of the futility stops
occurred after accrual was complete (Supplementary Table~\suppref{tab:s-timing}). With the enrollment-driven schedule,
$\neffp$ was zero at the first interim analysis in \res{TimNeffZeroOneEFone}\pct\ of trials under the
exponential null and in up to \res{TimNeffZeroOneEFoneMax}\pct\ under other shapes
(\res{TimNeffZeroOneEFoneMaxShape}; not tabulated), so that analysis could not stop the trial. The information fraction trades power for early stopping: with $t=n/N$
instead of $\neffp/N$, BOP2-KM stopped more often under the null (PET$_0$ \res{BKMtnPETzeroEFone}\pct)
but its power fell to \res{BKMtnPowExpEFone}\pct\ (E-F1).

\section{Sarcoma trial redesign and illustrative replay}\label{sec:case}

\subsection{Design inputs and the chosen design}\label{sec:case-design}

We redesigned the trial of the Introduction with the published design inputs \citep{zhao2012decision}:
six-month progression-free survival ($\tau=180$ days), $s_0=0.10$, $s_1=0.25$, one-sided $\alpha=0.05$,
target power $0.85$, and Poisson accrual of one patient per 10 days, as in their simulations. This is a
hypothetical redesign: nothing below bears on the conclusion of the trial. Exact enumeration reproduces
the published Simon MiniMax design (24 of 47; continue if at least 3 of 24 are progression-free,
promising if at least 9 of 47; type I error rate \res{SimonMMTIE}\pct, power \res{SimonMMPow}\pct). The
Simon design is simulated in two forms: with the first stage completed before any decision (accrual
suspended until all 24 patients have known status), and curtailed as in \citet{zhao2012decision},
continuing as soon as three successes are known and stopping as soon as 22 failures are known.

Following Section~\ref{sec:workflow}, the sample-size scan (\res{CaseNScan} trials per hypothesis and
sample size) gave $N=\res{CaseIFoneNstar}$ for information-driven interim analyses with F1 and
$N=\res{CaseSFoneNstar}$ for a single interim analysis at 24 patients; the enrollment-driven schedule
and the F2 designs did not reach power $0.85$ by $N=50$ (Supplementary Table~\suppref{tab:s-casefull}).
The first reason is discreteness: with F1 and $s_0=0.10$ the final rule is ``at least 9 of 47
event-free'', the same as Simon's, so the type I error rate is at most
$B(\lambda)=\res{CaseIFoneBoundNFortySeven}\pct$ rather than 5\pct\ (\res{CaseIFoneTIEexpNFortySeven}\pct\
under the exponential null, Table~\ref{tab:case}).
The second is that interim analyses based on partial information cost some power relative to a design
that waits for complete information.

\subsection{Comparison with the Simon design}\label{sec:case-simon}

The chosen design and the Simon design are compared in Table~\ref{tab:case}. At $N=47$, BOP2-KM
with information-driven interim analyses (I-F1) had power \res{CaseIFonePowExpNFortySeven}\pct\
(\res{CaseIFonePowMinNFortySeven} to \res{CaseIFonePowMaxNFortySeven}\pct\ over shapes) and a type I
error rate of \res{CaseIFoneTIEminNFortySeven} to \res{CaseIFoneTIEmaxNFortySeven}\pct, against
\res{CaseSimonCPowExpNFortySeven}\pct\ and \res{CaseSimonCTIEexpNFortySeven}\pct\ for the Simon design;
with $N=48$ its power was \res{CaseIFonePowExpNFortyEight}\pct. The $N=48$ design has an expected
duration under the null of \res{CaseIFoneDurzeroNFortyEight} months, against
\res{CaseSimonWDurzeroNFortySeven} months for the Simon design with the first stage completed and
\res{CaseSimonCDurzeroNFortySeven} months curtailed; under the alternative,
\res{CaseIFoneDuroneNFortyEight} months against \res{CaseSimonWDuroneNFortySeven} and
\res{CaseSimonCDuroneNFortySeven}, so BOP2-KM is longer than the curtailed Simon design when the
treatment works, because it enrolls one more patient and follows every patient to $\tau$; its expected
sample size under the null is larger (EN$_0$ \res{CaseIFoneENzeroNFortyEight} against
\res{CaseSimonCENzeroNFortySeven}). In this setting BOP2-KM therefore offers the power of the Simon
design with one more patient, no accrual suspension and a posterior probability at every analysis, not
a gain in power or sample size. In the $N=47$ design, 10\pct\ and 20\pct\ dropout raised the maximum
type I error rate to \res{CaseIFoneTIEmaxDropTen}\pct\ and \res{CaseIFoneTIEmaxDropTwenty}\pct;
counting every patient censored before $\tau$ as an event at the final analysis restored the bound
but reduced power to \resrng{CaseIFoneWCPowMinDropTwenty}{CaseIFoneWCPowMaxDropTwenty}\pct\ with
20\pct\ dropout (Supplementary Table~\suppref{tab:s-casedrop}). The other schedules, the Simon optimal
design and a contrast with the values reported by \citet{zhao2012decision} are in Supplementary
Section~\suppref{sec:s-case}.

\begin{table}[t]
\centering
\caption{Redesign of the sarcoma trial ($s_0=0.10$, $s_1=0.25$, $\tau=180$ days, $\alpha=0.05$, one
patient per 10 days; \res{CaseNSim} trials per scenario). I-F1: information-driven interim analyses
with the final analysis at $e_N+\tau$. TIE (\%) under the exponential null (exp.)
and its range over the nine shapes; power (\%) under the exponential alternative; EN$_0$ and
Duration$_0$ (months) under the exponential null, Duration$_1$ under the alternative. Stage I
completed: accrual suspended until all 24 first-stage patients have known status; curtailed: stage
decisions made as soon as they are determined \citep{zhao2012decision}. The exact type I error rate
and power of the Simon design are \res{SimonMMTIE}\% and \res{SimonMMPow}\%; the Monte Carlo standard
error near 5\% is \res{CaseMCSEFive} points, and all designs share the same simulated patients. All
designs evaluated are in Supplementary Table~\suppref{tab:s-casefull}.}\label{tab:case}
\footnotesize
\begin{tabular}{lrrrrrrr}
\toprule
Design & $N$ & TIE (exp.) & TIE range & Power & EN$_0$ & Duration$_0$ & Duration$_1$ \\
\midrule
BOP2-KM, I-F1 (recommended) & 48 & 4.4 & 4.0--4.5 & 85.9 & 38.3 & 14.4 & 21.0 \\
BOP2-KM, I-F1 & 47 & 4.0 & 3.7--4.0 & 84.4 & 37.6 & 14.1 & 20.7 \\
Simon MiniMax, stage I completed & 47 & 4.0 & 3.8--4.1 & 85.5 & 34.1 & 17.6 & 25.3 \\
Simon MiniMax, curtailed & 47 & 4.0 & 3.8--4.1 & 85.5 & 34.1 & 15.0 & 18.5 \\
\bottomrule
\end{tabular}

\end{table}

\subsection{Replay on the published data}\label{sec:case-replay}

\begin{figure}[!htbp]
\centering
\includegraphics[width=\textwidth]{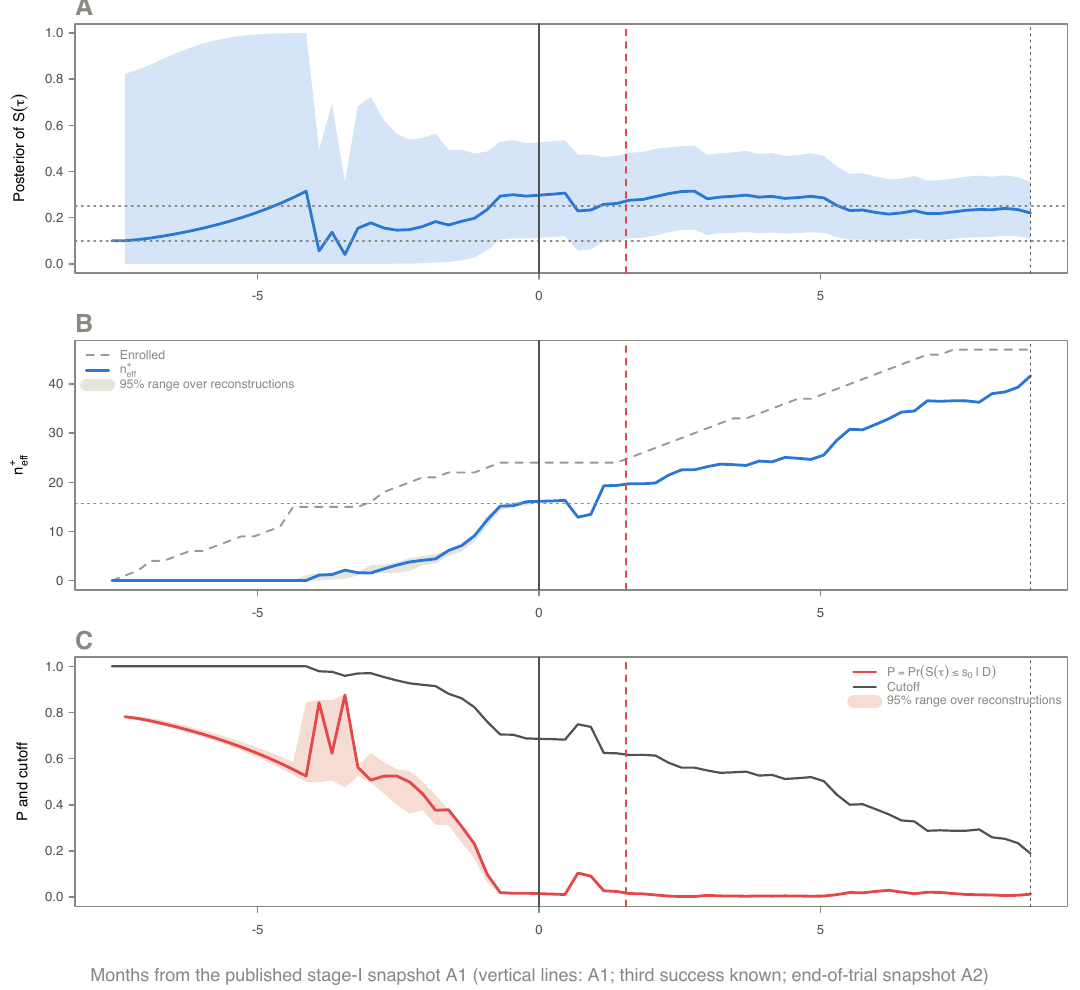}
\caption{BOP2-KM computed weekly on the published data of the sarcoma trial
\citep{zhao2012decision}, with enrollment dates reconstructed as described in the text (reference
placement). This is a diagnostic trajectory on a weekly grid anchored at the published stage-I
snapshot $A_1$, not a rule applied weekly. (A) Posterior mean of $S(\tau)$; the shaded band is the
posterior 95\% interval under the reference placement; dotted lines at $s_0=0.10$ and $s_1=0.25$. (B)
$\neffp$ and the number enrolled; the shaded band is the pointwise 95\% range of $\neffp$ over
\res{ReplayNRec} randomized placements; dotted line at $N/3$. (C) $P$ and the cutoff $1-\lambda t^{\gamma}$
of the calibrated design with one interim analysis at 24 patients ($N=47$), applied at every week for
illustration; the shaded band is the pointwise 95\% range of $P$ over the randomized placements. Vertical
lines: $A_1$ (solid); the day the third success became known (dashed); the end-of-trial snapshot
$A_2$ (dotted).}\label{fig:case}
\end{figure}

We also applied BOP2-KM to the published patient-level data (Table~IX of
\citet{zhao2012decision}; Figure~\ref{fig:case}; Supplementary Table~\suppref{tab:s-casereplay}), given
at the stage-I snapshot ($A_1$; 24 patients) and the end-of-trial snapshot ($A_2$; 47 patients). Three
uses of these data must be kept apart. First, the posterior at a snapshot uses only the published
times. At $A_1$, with \res{ReplayEventsOne} events and \res{ReplayKnownOne} patients followed to
$\tau$ among \res{ReplayNone}, the posterior mean of $S(\tau)$ was \res{ReplayMeanOne} (95\pct\
interval \resrng{ReplayLoOne}{ReplayHiOne}; Kaplan--Meier \res{ReplayKMOne}), with
$\neffp=\res{ReplayNeffOne}$ and $P=\res{ReplayPOne}$ ($P_{\mathrm{exact}}=\res{ReplayPexactOne}$); the
Simon design had \res{ReplaySuccOne} successes and \res{ReplayPendOne} pending patients, reached its
third success \res{ReplayThirdDays} days later, and accrual was suspended for about two months. At
$A_2$ the posterior mean was \res{ReplayMeanTwo} (\resrng{ReplayLoTwo}{ReplayHiTwo}; Kaplan--Meier
\res{ReplayKMTwo}) and $P=\res{ReplayPTwo}$, below the final cutoff of \res{ReplayFinalCut}; $A_2$
precedes the F1 final analysis, so this is not the formal conclusion of the design.

Second, replaying the calibrated designs at their scheduled analysis times requires the enrollment
dates, which are not published. We reconstructed them from the censoring times and from the order of
the published list, with an equally spaced reference placement and \res{ReplayNRecSched} randomized
placements (Supplementary Section~\suppref{sec:s-case}); ranges over placements are sensitivity ranges
conditional on this scheme. At the 24th enrollment (\res{ReplaySdayMid} days before $A_1$ under the
reference placement) the design with one interim analysis at 24 patients had
$\neffp=\res{ReplaySneffMid}$ and $P=\res{ReplaySPMid}$ against a cutoff of \res{ReplayScutMid}, and it
continued in \res{ReplaySContinuePct}\pct\ of the placements: the trial continues without waiting. The
information-driven first interim analysis fell \res{ReplayIdayMidRel} under the reference placement
(central 95\pct\ range \res{ReplayIdayLoRel} to \res{ReplayIdayHiRel} over placements).

Third, continuing is not a foregone conclusion: on data simulated with the reference enrollment dates
the design stopped at its scheduled interim analysis in \resrng{CfStopNullMin}{CfStopNullMax}\pct\ of
cases with $S(\tau)=0.10$ and in \resrng{CfStopAltMin}{CfStopAltMax}\pct\ with $S(\tau)=0.25$
(Supplementary Table~\suppref{tab:s-casecf}). The weekly trajectory in Figure~\ref{fig:case} is a
diagnostic of the same kind, not a rule applied weekly; it shows the behavior of $\neffp$ described in
Section~\ref{sec:stat}, which was zero in the first \res{ReplayNeffZeroWeeks} weeks and fell from
\res{ReplayNeffDayZero} at $A_1$ to \res{ReplayNeffDayTwentyEight} four weeks later as events occurred
among the pending patients.

\section{Discussion}\label{sec:discussion}

BOP2-KM monitors the landmark survival probability itself, uses the partial follow-up of patients
still at risk without suspending accrual, and reduces exactly to binary BOP2 when follow-up is
complete. Its posterior is classical; its value lies in the design and in three lessons that apply
beyond it. Table~\ref{tab:guide} summarizes which variant to use in which situation and what each
choice costs.

\begin{table}[!htbp]
\centering
\caption{Choosing a variant of BOP2-KM. One representative figure is given for each row (base
configuration of the simulation study, $s_0=0.25$, $s_1=0.40$, $N=40$, $\alpha=0.10$; sarcoma
redesign, $s_0=0.10$, $s_1=0.25$, $N=47$, $\alpha=0.05$). TIE: maximum type I error rate over nine
hazard shapes.}\label{tab:guide}
\footnotesize
\setlength{\tabcolsep}{4pt}
\begin{tabular}{L{3.8cm}L{3.0cm}L{7.4cm}}
\toprule
Situation & Recommended variant & Condition and cost \\
\midrule
A shape-free guarantee at level $\alpha$ is required; no dropout expected & F1 with the robust
  calibration & Guarantee by Proposition~\ref{prop:bound}; power \res{BKMPowExpEvalEFoneRobust}\pct\
  instead of \res{BKMPowExpEFone}\pct\ in the base configuration (in the sarcoma configuration the usual
  calibration is already below $\alpha$, bound \res{CaseIFoneBoundNFortySeven}\pct) \\
Near-nominal control suffices; no dropout expected & F1 with the maximum-power calibration & TIE
  \res{BKMTIEmaxEFone}\pct\ (base) and \res{CaseIFoneTIEmaxNFortySeven}\pct\ (sarcoma); the bound may
  exceed $\alpha$ \\
Dropout before $\tau$ expected & F1 calibrated under the anticipated dropout & TIE
  \res{BKMCalTwentyTIEmaxEFoneDropTwenty}\pct\ with 20\pct\ dropout; a loss of a few percentage points in
  power; no shape-free guarantee \\
The last patients cannot be followed to $\tau$ before the decision & F2 & TIE \res{BKMTIEmaxEFtwo}\pct\
  (base); shorter trial; no bound; sensitive to fast accrual \\
Early stopping and a short trial matter more than the expected sample size & information-driven
  interim analyses (I) & PET$_0$ \res{BKMPETzeroIFone}\pct\ against \res{BKMPETzeroEFone}\pct\ with E;
  the schedule rule must be in the protocol; no reduction in EN$_0$ in the evaluated configurations \\
Accrual can be suspended and the expected sample size matters most & binary BOP2 with accrual
  suspended, or Simon's design & EN$_0$ \res{WaitENzero} against \res{BKMENzeroEFone} for BOP2-KM (base);
  longer trial (\res{WaitDurzero} against \res{BKMDurzeroEFone} months) \\
\bottomrule
\end{tabular}
\end{table}

The first lesson is that the estimand that is monitored must be the estimand on which the trial is
judged. Our adaptations of designs that monitor a median or a hazard ratio under exponential or
proportional hazards models, or a landmark probability under a constant hazard within $[0,\tau]$, were
more powerful when their model was correct but had type I error rates far from nominal when it was
not, and the piecewise exponential implementations we evaluated left the type I error rate dependent
on the shape (\resrng{PEtwoTIEminEFtwo}{PEtwoTIEmaxEFtwo}\pct\ with two intervals, E-F2); whether
other piecewise exponential designs do better is open. The value of BOP2-KM relative to
Kaplan--Meier rules is not superior robustness: KM Wald, calibrated in the same way, was nearly as
robust, with power within a few points of BOP2-KM and similar coverage at the final analysis,
and we do not claim that BOP2-KM dominates it. Both can be embedded in the same calibrated
sequential scheme, with an information fraction and, if desired, a boundary expressed on the scale
of the estimate. What BOP2-KM adds is a posterior probability with a direct interpretation at every
analysis, an explicit prior through which historical information can enter, and exact continuity
with binary BOP2 in the posterior, the boundary family and the calibration; it also needs no
convention at a Kaplan--Meier estimate of 0 or 1 or an asymptotic variance at interim analyses with
few events, where it had more power with enrollment-driven analyses.

The second lesson concerns designs that reduce to a binary rule under complete follow-up,
including Simon's and TOP with the F1 final analysis. They inherit a shape-free bound, but the bound at
the maximum-power calibration can exceed $\alpha$, and with a small $s_0$ it can sit well below
$\alpha$, as in the sarcoma redesign, where no calibration can use the full level. Incomplete
follow-up at the final analysis removes the bound and inflated the type I error rate when a boundary
calibrated for complete follow-up was retained; calibration under the anticipated dropout removed the
inflation at a cost of a few points of power, whereas counting dropouts as events cost far more.
Informative dropout is not addressed.

The third lesson is that a moment-based effective sample size such as $\neff$ is a design
quantity, not a count of patients: it can be negative and is not monotone, unlike the weighted sample
size of TOP. Defined with a first-crossing rule it gives a workable information-driven schedule, which
shortened the trial without reducing the expected sample size, because many futility stops occurred
after accrual was complete; the rule belongs in the protocol and the quantity in every analysis
report. The sarcoma redesign shows what a trialist can expect: a slightly larger expected sample size
in exchange for no accrual suspension, a shorter trial than a design that completes its first stage,
and a posterior probability at every analysis, with the same power. The replay is hypothetical: the
snapshot posteriors are reconstruction-free, the scheduled analysis times, the trajectory and the
counterfactual rest on reconstructed enrollment dates, and nothing in it bears on the conclusion of
the trial.

The design has limitations. Its type I error rate is controlled by calibration under an assumed
shape, as in BOP2 and its extensions; the only shape-free statement is the bound of
Proposition~\ref{prop:bound} with F1 and the robust calibration that enforces it, and elsewhere
robustness rests on simulation (maximum \res{BKMTIEmaxEFone}\pct\ over nine shapes against a nominal
10\pct\ with E-F1 in the base configuration, higher with dropout or F2). This is the price of monitoring
the estimand without a hazard model; the alternatives we studied either pay it too or assume a shape.
The decision statistic is a moment-matched approximation, exact under complete follow-up and fast
enough for calibration over millions of trials, which can differ from $P_{\mathrm{exact}}$ at interim
analyses with small $\neffp$; $P_{\mathrm{exact}}$ can be reported alongside it. Beyond the longest
follow-up the posterior is a prior extrapolation with the shape of $\Sbar$, which matters at early
interim analyses and when $s_0$ is small. The landmark $\tau$ must be fixed in advance; the comparators
are adaptations of published designs to a common boundary family, so comparisons of power depend on
that family and on the grid; estimates after early stopping carry the usual selection bias. We studied
single-arm trials with futility stopping only. Information-triggered final analyses, randomized
comparisons \citep{zhao2022bop2rct} and borrowing from historical controls through a smooth fitted
curve $\Sbar$ with a precision $\nu$ reflecting its relevance, which we have not studied, are natural
extensions; a raw Kaplan--Meier curve as $\Sbar$ would require extending the prior to discrete base
distributions.

\section*{Funding}
This work received no external funding.

\section*{Conflict of interest}
The authors are employees of Astellas Pharma Global Development Inc., Astellas Pharma Inc. and Astellas
Pharma Europe Ltd; the work was conducted independently of any product and the companies had no role in it.

\section*{Data availability statement}
No patient-level clinical data were collected; the sarcoma trial data are those published by
\citet{zhao2012decision}, and all other results are from simulated data. The code that generates every
simulation result, table and figure, with the random seeds and a provenance manifest, is available
at \url{https://github.com/kentaro0927/bop2km}; the version used for this article will be archived on
Zenodo, and the R package \texttt{bop2km} will be released, at the time of publication (Zenodo DOI to be
added at proof stage).

\appendix
\renewcommand{\thesection}{Appendix \Alph{section}}
\renewcommand{\theequation}{A.\arabic{equation}}\setcounter{equation}{0}
\section{Proofs}\label{app:proofs}

The proofs use two properties of the Dirichlet process \citep{ferguson1973}: for any finite
partition of the time axis the cell probabilities are jointly Dirichlet, and the normalized
restrictions of the random distribution to the cells are independent of each other and of the cell
probabilities. Everything else is elementary probability. We use the following identity: if $U\sim\Beta(a,b)$ and $W\sim\Beta(a+b,b')$ are independent, then
\begin{equation}\label{eq:betaprod}
  UW\sim\Beta(a,b+b').
\end{equation}

\paragraph{The landmark prior \eqref{eq:landmarkprior}.} By definition of the Dirichlet
process, the probabilities of
$[0,\tau]$ and $(\tau,\infty)$ under $1-S$ are Dirichlet with parameters $\nu\{1-\Sbar(\tau)\}$ and
$\nu\Sbar(\tau)$ \citep{ferguson1973}, so $\theta=S(\tau)\sim\Beta(\nu\bar s,\nu(1-\bar s))$. The
grid representation \eqref{eq:prior} is consistent with this: it gives the same result for any grid with $u_M=\tau$:
$\theta=\prod_{m=1}^{M}\pi_m$ with independent $\pi_m\sim\Beta(g_m,h_m)$, where $g_m=\nu\Sbar(u_m)$,
$g_m+h_m=\nu\Sbar(u_{m-1})=g_{m-1}$ and $g_0=\nu\Sbar(0)=\nu$. Applying \eqref{eq:betaprod} to
$\pi_M\pi_{M-1}$, then to the product and $\pi_{M-2}$, and so on, gives
$\theta\sim\Beta(g_M,g_0-g_M)=\Beta(\nu\bar s,\nu(1-\bar s))$.

\paragraph{Proposition~\ref{prop:binary}.} This is the case $K=0$ of Proposition~\ref{prop:post}, whose
proof does not use Proposition~\ref{prop:binary}: $c_0=0$, $c_1=\tau$, $R_0=n$ and $d_0=x$, so
$a_0=\nu\bar s+n-x=\nu\bar s+y$ and $b_0=\nu(1-\bar s)+x$.

\paragraph{Proposition~\ref{prop:post}.} \emph{Step 1: reduction to fixed cut points.} Let
$C=(C_1,\dots,C_n)$ be the potential censoring times, including those of patients with an event, which
are not observed. Because $C$ is independent of $(S,T_1,\dots,T_n)$, the conditional distribution of
$S$ given $\data$ and $C$ is its conditional distribution given the events $\{T_i=X_i\}$ for patients
with $\delta_i=1$ and $\{T_i>X_i\}$ for patients with $\delta_i=0$; the remaining information in
$(\data,C)$, that $T_i\le C_i$ for patients with an event, is implied by these events given $C$. This
conditional distribution does not involve the unobserved components of $C$, so it is also the
posterior given $\data$. With information-driven analyses the analysis time $w$, and hence $C_i$,
depends on the data observed before $w$; the decision to analyze at $w$ is a function of the observed
history, which does not depend on unobserved event times, so its probability factors out of the
likelihood and the argument is unchanged. In what follows the observed values $X_i$, and hence the cut
points $c_1,\dots,c_K$, are fixed numbers.

\emph{Step 2: cells.} Let $I_k=(c_k,c_{k+1}]$, $k=0,\dots,K$, and $I_{K+1}=(\tau,\infty)$, and let
$F=1-S$. Under the Dirichlet-process prior, the cell probabilities $p=(F(I_0),\dots,F(I_{K+1}))$ are
Dirichlet with parameters $\nu\{\Sbar(c_k)-\Sbar(c_{k+1})\}$, $k=0,\dots,K$, and $\nu\Sbar(\tau)$, and
the normalized restrictions $Q_0,\dots,Q_{K+1}$ of $F$ to the cells are independent of each other and
of $p$ \citep{ferguson1973}. Given $(p,Q_0,\dots,Q_{K+1})$, each $T_i$ can be written as a pair
$(L_i,\xi_i)$, where the cell index $L_i$ has distribution $p$ and the position $\xi_i\sim Q_{L_i}$ within
the cell; hence, given $L=(L_1,\dots,L_n)$, $p$ is independent of $(Q_0,\dots,Q_{K+1},\xi_1,\dots,\xi_n)$.
The events of Step~1 split into cell-level events $\mathcal A$, which involve only $L$, and within-cell
events $\mathcal B$, which involve only $(\xi_1,\dots,\xi_n)$ given $L$: an event in $I_k$ gives $\{L_i=k\}$ in
$\mathcal A$ and its exact position in $\mathcal B$; a patient censored at $c_k<\tau$ gives
$\{L_i\ge k\}$ in $\mathcal A$ and nothing in $\mathcal B$, because $\{T_i>c_k\}=\{L_i\ge k\}$ (this is
where the choice of the censoring times as cut points is used); and a patient with $X_i\ge\tau$ and no
event by $\tau$ gives $\{L_i=K+1\}$ in $\mathcal A$ and the information on its event or censoring time
beyond $\tau$ in $\mathcal B$. Conditional independence of $\mathcal B$ and $p$ given $L$ is not
enough on its own, because $\mathcal A$ leaves the cells of censored patients undetermined and
$\Pr(\mathcal B\mid L)$ could depend on them. It does not: $\mathcal B$ concerns only the positions of
patients whose cells are fixed by $\mathcal A$ (patients with an event, whose cell is $L_i=k$, and
patients event-free beyond $\tau$, whose cell is $K+1$), and censored patients contribute nothing to
$\mathcal B$. Hence $\Pr(\mathcal B\mid L,p)=\Pr(\mathcal B\mid L)$ takes the same value for every $L$
compatible with $\mathcal A$, and the posterior of $p$ given $\mathcal A$ and $\mathcal B$ equals its
posterior given $\mathcal A$. In particular the exact event times within a cell, which belong to
$\mathcal B$, do not affect the posterior of $p$ and hence of $\theta$: given the cut points $c_k$,
the cell counts $(R_k,d_k)$ are a sufficient summary for $S(\tau)$.

\emph{Step 3: likelihood.} Parametrize $p$ by the conditional survival probabilities
$\pi_k=S(c_{k+1})/S(c_k)=1-F(I_k)/\sum_{l\ge k}F(I_l)$, $k=0,\dots,K$, so that
$\theta=\prod_{k=0}^{K}\pi_k$. By the complete neutrality of the Dirichlet distribution they are
independent a priori with $\pi_k\sim\Beta(\nu\Sbar(c_{k+1}),\nu\{\Sbar(c_k)-\Sbar(c_{k+1})\})$, which
is \eqref{eq:prior} on this grid. The likelihood of $\mathcal A$ is a product over patients of
$\Pr(L_i=k)=\bigl(\prod_{l<k}\pi_l\bigr)(1-\pi_k)$ for an event in $I_k$,
$\Pr(L_i\ge k)=\prod_{l<k}\pi_l$ for a patient censored at $c_k$, and
$\Pr(L_i=K+1)=\prod_{l\le K}\pi_l$ for a patient event-free beyond $\tau$. Collecting the exponents,
$\pi_k$ appears once for every patient known to survive beyond $c_{k+1}$ and $1-\pi_k$ once for every
event in $I_k$. Of the $R_k$ patients with $X_i>c_k$, exactly $d_k$ have an event in $I_k$ and the
other $R_k-d_k$ are known to survive beyond $c_{k+1}$, because no patient is censored strictly inside
$I_k$ and a patient censored at $c_{k+1}$ is known to survive beyond it. The likelihood is therefore
$\prod_{k}\pi_k^{R_k-d_k}(1-\pi_k)^{d_k}$, the factors are conjugate and independent, and
\eqref{eq:post} follows. The moments follow from independence, and $a_k+b_k=\nu\Sbar(c_k)+R_k$ by
addition. The result agrees with the posterior of neutral-to-right processes under right censoring
\citep{doksum1974,ferguson1979}; in particular $E(\theta\mid\data)$ is the estimator of
\citet{susarla1976}.

\paragraph{Proposition~\ref{prop:neff}.} For $\theta\mid\data\sim\Beta(a,b)$, the mean $\mu$ and
variance $V$ satisfy $\mu(1-\mu)/V-1=a+b$. Under Proposition~\ref{prop:binary}, $a+b=\nu+x+y=\nu+n$, so
$\neff=n$.

\paragraph{Proposition~\ref{prop:bound}.} Consider the $N$ patients who would be enrolled if the trial
were never stopped; their event times do not depend on whether or when the trial stops, and they are
independent of the enrollment times. The treatment can be declared promising only at the final
analysis, so $\Pr(\text{declare promising})\le\Pr(P_J<1-\lambda)$, where $P_J$ is the final statistic
computed on these $N$ patients. At the final analysis no patient is censored before $\tau$, so by
Proposition~\ref{prop:binary} $P_J=F_{\Beta}(s_0;\nu\bar s+y,\nu(1-\bar s)+N-y)$, with $y$ the number
event-free at $\tau$. This is decreasing in $y$, because for $a,b>0$ the distribution
$\Beta(a+1,b)$ is stochastically larger than $\Beta(a,b+1)$, so $\{P_J<1-\lambda\}=\{y\ge y^*\}$. The
event times are independent with $\Pr(T_i>\tau)=S(\tau)$, so $y\sim\mathrm{Binomial}(N,S(\tau))$, and
$\Pr(y\ge y^*)$ is increasing in $S(\tau)$. Hence
$\Pr(\text{declare promising})\le\Pr\{\mathrm{Binomial}(N,s_0)\ge y^*\}=B(\lambda)$ for every $S$ with
$S(\tau)\le s_0$.

\bibliographystyle{plainnat}
\bibliography{refs-manual}

\end{document}